\documentclass[12pt]{article}
\usepackage[utf8]{inputenc}
\usepackage[margin=1in]{geometry}
\usepackage{setspace}
\usepackage{amsmath, amssymb, amsbsy, amsthm, mathtools}
\newtheorem{theorem}{Theorem}[section]
\newtheorem{lemma}[theorem]{Lemma}

\usepackage{graphicx}
\usepackage{epstopdf}
\usepackage{tikz}
\usetikzlibrary{arrows.meta, positioning}
\usepackage{caption}
\usepackage{subcaption}
\usepackage{cite}
\usepackage{booktabs}
\usepackage{array}
\usepackage{tabularx}
\usepackage{adjustbox}
\usepackage{makecell}
\usepackage{multicol}
\usepackage{multirow}
\usepackage{float}

\usepackage{color, soul}
\usepackage{verbatim}
\usepackage{cases}
\usepackage{enumerate}
\usepackage{times}
\usepackage{cite}
\usepackage{hyperref}

\title{\textbf{Stability, Bifurcation, and Existence of Nonconstant Steady States in a Predator–Prey Model with Volume-Filling Prey-Taxis, Group Defense, and Predator Interference}}

\author{
	Dheeraj Kumar$^{1}$ 
	\and 
	Jai Prakash Tripathi$^{2,*}$
}

\date{}

\begin{document}
	
	\maketitle
	
	\vspace{-0.8cm}
	\begin{center}
		$^{1}$Department of Mathematics, Central University of Rajasthan, Kishangarh, Rajasthan, India\\[1ex]
		$^{*}$Corresponding author: \texttt{jaiprakash\_math@curaj.ac.in}
	\end{center}
	
	\vspace{0.5cm}
	
	\begin{abstract}
		In natural ecosystems, species survival relies heavily on interspecies movement, growth, and defense. Prey group defense, predator interference, and predator crowding diminish hunting efficiency, impacting long-term persistence. This paper analyzes a combined advective-diffusive predator-prey model featuring a nonlinear non-monotone functional response to examine how prey group defense and predator crowding influence system dynamics. A nonlinear volume-filling prey-taxis term models directed predator movement toward prey gradients under spatial crowding. We establish solution existence and uniqueness to ensure model well-posedness, followed by deriving equilibrium conditions. For the non-spatial system, local stability, global stability, and bifurcation dynamics are characterized. For the spatial system, pattern formation and global stability of the constant positive steady state are evaluated. Non-constant positive steady states are established via fixed-point index theory. Finally, numerical simulations demonstrate how group defense, predator interference, and prey-taxis sensitivity govern predator persistence and spatial pattern formation.
	\end{abstract}
	
	\vspace{0.3cm}
	
	
	\vspace{0.3cm}
	
	\noindent \textbf{2020 Mathematics Subject Classification (AMS):} 35K57, 35Q92, 92D25, 92D40.

	\section{Introduction}
	Predator–prey interactions are among the most fundamental ecological processes,  that governs the structured dynamics and functioning of natural ecosystems. The continuous interactions between prey and predator populations plays a crucial role in regulating population densities, influencing species coexistence, stabilizing food-web dynamics, and contributing to the maintenance of biodiversity \cite{lotka1925elements,may2007theoretical}. Predator-prey interactions are inherently complex, involving nonlinear feedback mechanisms, environmental influences, and behavioral responses that operate across multiple temporal and spatial scales. Mathematical modeling provides a quantitative framework for understanding predator-prey interactions by translating biological processes into mathematical equations. It enables researchers to analyze population dynamics, species coexistence, stability, and pattern formation, thereby offering insights into ecological mechanisms that are often difficult to observe directly in nature \cite{murray2002mathematical}. Lotka \cite{lotka1925elements} and Volterra \cite{Volterra1926} pioneered the mathematical study of predator-prey interactions, they provided a framework to understand population oscillations and species coexistence. Subsequently, Holling \cite{holling1959some} introduced the concept of functional responses, which describe the relationship between prey density and the predator's consumption rate. Rosenzweig and MacArthur \cite{RosenzweigMacArthur1963} incorporated predator saturation, accounting for the limited feeding capacity of predators and enhancing the ecological realism of predator-prey models. 
	Andrews \cite{Andrews1968} introduced an inhibitory substrate-utilization model, which exhibits a non-monotonic response, and it later became the basis of the Monod–Haldane functional response widely used in predator-prey modeling.
	
	In such inhibitory response models, the consumption rate rises to a peak but then declines at high prey densities. One possible explanation for this decline in predation efficiency is prey group defense. Tener \cite{Tener1965} documented such defensive behavior in muskoxen populations, where individuals form protective aggregations against predators. Many prey species form aggregations to enhance predator detection through the "many eyes" effect and reduce individual predation risk through the "safety in numbers" mechanism. Such collective defensive behaviors can decrease predator efficiency and play an important role in shaping predator-prey dynamics \cite{Blank2018}.Considering ecological significance of group defense, Freedman and Wolkowicz \cite{Freedman1986} investigated its effects on predator-prey systems and demonstrated that it can significantly influence population dynamics and stability. With this idea, Yadav et al. \cite{yadav2026ecological} examined the fear-induced group defence. Sokol and Howell \cite{SokolHowell1980} introduced the simplified Monod–Haldane functional response $p(x)=\frac{mx}{a+x^2}$, which captures the key inhibitory effects of the classical response while reducing the number of parameters and simplifying the mathematical analysis. Using this type of non-monotonic functional response, Xiao and Ruan \cite{XiaoRuan2001} further studied a predator–prey system and analyzed its rich dynamical behavior, including stability changes and bifurcation phenomena.
	
	Since species continuously move and interact across space, incorporating spatial dispersal into ecological models provides a more realistic description of population dynamics \cite{CantrellCosner2003}. This framework has been widely used to investigate species persistence, biological invasions, and the emergence of spatial patterns in heterogeneous environments \cite{tiwari2020exploring}. Pang and Wang \cite{PangWang2004} incorporated diffusion into a predator–prey system with non monotonic functional response and analyzed the existence and bifurcation of non-constant positive steady states induced by spatial effects. More recently, Song et al. \cite{Song2019MonodHaldaneDiffusion} investigated a reaction–diffusion predator–prey model with Monod–Haldane functional response and demonstrated the occurrence of diffusion-driven instability, Turing patterns, and Hopf bifurcation, highlighting the complex spatio-temporal dynamics arising from the combined effects of nonmonotonic interaction and spatial diffusion. In recent years, several reaction–diffusion predator–prey models incorporating the Monod–Haldane functional response have been proposed to account for group defense effects in prey populations. These studies have investigated the influence of diffusion, cross-diffusion, protection zones, and Allee effects on the dynamics of such systems, revealing rich bifurcation structures and complex spatio-temporal pattern formation \cite{SongYangZhangTang2019,MuniyagounderSahadevan2017,WangLiu2023,Xu2024ADM}.
	
	Predator interference can significantly influence predator–prey interactions by reducing the effective predation rate due to mutual interactions among predators, thereby altering the overall system dynamics. Hassell and Varley \cite{HassellVarley1969} incorporated this idea in their study of insect parasite population dynamics, providing the first mathematical indication of interference effects. In this direction, the concept of predator interference was later formalized in functional responses such as the Beddington–DeAngelis and Crowley–Martin models \cite{Beddington1975, DeAngelis1975, CrowleyMartin1989, tiwari2020modeling, tiwari2020predator}, where the predation rate explicitly depends on predator density to account for mutual interference among predators. 
	Prey-taxis, representing the tendency of prey to avoid predators, has attracted considerable attention in reaction–diffusion predator–prey models due to its significant influence on spatial dynamics and pattern formation \cite{WangWangYu2015, KoehnkeSiekmannMalchow2020, dey2023spatio, ZhangWuLi2024}.
	
	In this study, we investigate the combined effects of group defense, predator interference, and prey-taxis on the dynamics of a prey--predator system. To incorporate group defense and predator interference, we consider the modified non-monotone functional response
	$
	p(x,y)=\frac{x}{1+hy+dx^2}.
	$
	Since both mechanisms reduce predation efficiency, we determine suitable parameter ranges that support predator persistence and long-term coexistence of the two species. Furthermore, the model is formulated as a prey-taxis reaction--diffusion system to examine how directed movement influences the spatial distribution, pattern formation, and spatio-temporal dynamics of prey and predator populations.

The rest of this paper is organized as follows. Section 2 formulates the predator–prey framework, while Section 3 establishes the global existence of classical solutions. Section 4 explores the corresponding non-spatial system, focusing on its bifurcation behavior and the global stability of the spatially homogeneous steady state within the spatial domain. The existence of non-constant spatially heterogeneous steady states is demonstrated in Section 5. Section 6 provides numerical simulations to validate the analytical results, and Section 7 concludes the paper with a comprehensive discussion of the findings.
	\section{Model description}
We begin by assuming that the prey population grows logistically in the absence of predators, as described by:
\begin{equation*}
	\frac{du}{dt} = r u \left(1- \frac{u}{K} \right) ,
\end{equation*}
where $u$ denotes the prey population density, $r$ is its intrinsic growth rate, and $K$ represents the carrying capacity. In contrast, when prey is completely absent, the predator population undergoes exponential decay governed by:
\begin{equation*}
	\frac{dv}{dt} = -mv,
\end{equation*}
where $m$ is the natural death rate of predators. When both species are present in the same habitat, predators consume prey for survival, growth, and reproduction. To incorporate this interaction, a functional response is introduced to describe the rate of prey consumption by predators. Depending on the underlying biological assumptions, various functional responses have been proposed, including the Holling \cite{holling1959some}, Beddington–DeAngelis \cite{beddington1975mutual}, Michaelis–Menten \cite{MichaelisMenten1913}, Monod \cite{Monod1949}, ratio-dependent \cite{ArditiGinzburg1989}, Leslie–Gower \cite{LeslieGower1960}, and Crowley–Martin \cite{CrowleyMartin1989}. In particular, Monod-Haldane functional response,
$
\frac{au}{1+du^2},$
is a non-monotonic function that is widely used to model prey group defense. Here, $a$ denotes the maximum predation rate, while $d$ represents the strength of the group defense effect. The rate of prey consumption is described by the predation function in the mathematical model. In \cite{XiaoRuan2001}, the predation function is given by
\[
g(u,v) = \frac{a u v}{1 + d u^{2}},
\]
which satisfies \(g(0,v)=0\) and \(\lim_{u \to \infty} g(u,v)=0\). It indicates that predation ceases at both zero and extremely high prey densities. Also $\frac{\partial g}{\partial u} > 0  ,$ for $u < \frac{1}{\sqrt{d}}$, meaning predation initially increases with prey density. However, once the prey population exceeds the critical threshold of $u = \frac{1}{\sqrt{d}},$ the derivative $\frac{\partial g}{\partial u} ,$ becomes negative. This shift to a monotonically decreasing predation rate mathematically captures the mechanism of group defense, where higher prey concentrations successfully diminish predator efficiency. In the present study, we incorporate both group defense and predator interference into the predator–prey interaction framework. To capture these two biological mechanisms more realistically, the predation function is suitably modified as 
$$g(u,v) = \frac{auv}{1+hv+du^2},$$
where, $h$ denotes the saturation constant associated with predator interference, $a$ denotes the maximum predation rate, and $d$ represents the strength of the group defense effect.
\begin{figure}[h]
	\centering
	\includegraphics[width=0.5\textwidth]{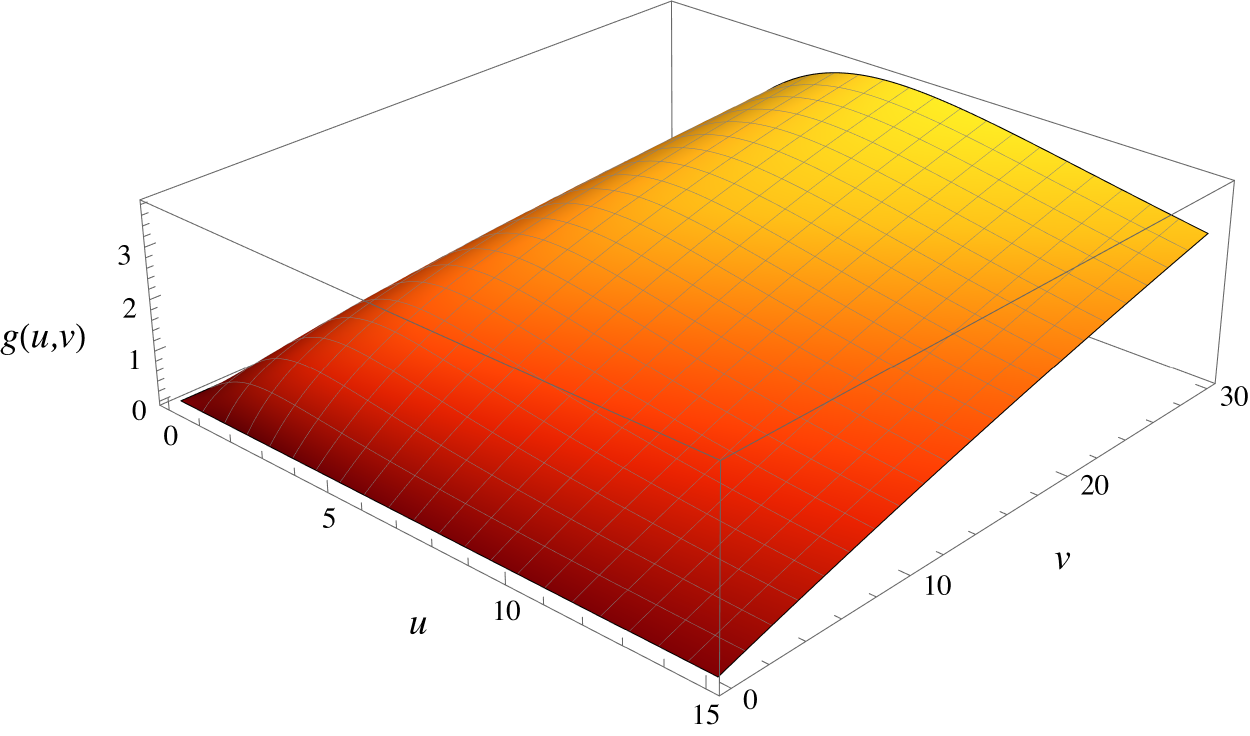}
	\caption{Surface plot of the predation function $g(u,v)$ illustrating its variation with respect to prey and predator densities for the parametric values $a=0.7, h=0.6,$ and $d=0.4,$ showing the synergistic effect of prey group defense and interference among predators.}
	\label{figguv}
\end{figure}
As the predator density becomes very large, we obtain
$
\lim_{v \to \infty} \frac{1}{u} g(u,v) = \frac{a}{h}.$
This implies that the per capita predation on prey decreases due to predator interference and eventually approaches a finite constant value. Hence, the predation pressure on each prey individual does not increase indefinitely with increasing predator density, but instead stabilizes at a level determined by the system parameters. To further illustrate the behavior of the predation function, we present a numerical simulation of $g(u,v)$ by fixing the parametric values $a = 0.7, h = 0.6,$ and $d = 0.4$. The surface plot of \(g(u,v)\) is shown in Fig.~\ref{figguv}, which clearly demonstrates how the predation rate varies with respect to both prey and predator densities under the synergistic effect of prey group defense and interference among predators.
Now, incorporating the above functional response into the previously assumed growth equations for prey and predator, we obtain the following coupled system of differential equations that accounts for their mutual interaction:
\begin{equation*}
	\begin{aligned}
		\frac{du}{dt} &= r u \left(1-\frac{u}{K}\right) - \frac{a u v}{1 + h v + d u^2}, \\
		\frac{dv}{dt} &= \frac{b a u v}{1 + h v + d u^2} - mv,
	\end{aligned}
\end{equation*}
where $b$ denotes the conversion efficiency of consumed prey biomass into predator population growth.

Populations are rarely distributed uniformly in nature, and the movement of individuals and their responses to environmental heterogeneity can significantly influence population persistence, species coexistence, and pattern formation. To account for the random movement, diffusion terms $d_u \Delta u$ and $d_v \Delta v$ are introduced for the prey and predator populations, respectively.In addition to random movement, predators actively bias their spatial movement toward higher prey concentrations—a directional chasing behavior represented by the directed advection term $-\nabla \cdot (\sigma(v) v \nabla u)$. The negative sign indicates that predators move along the positive gradient of prey density, while the sensitivity function $\sigma(v)$ regulates the intensity of this taxis based on local predator density. To model overcrowding prevention, we assume a maximal predator threshold $v_s$ beyond which directional aggregation ceases, i.e., $\sigma(v_s) = 0$. This mechanism is widely recognized as the volume-filling effect \cite{hillen2001global}. Biologically, it ensures that predators stop aggregating toward prey gradients once local overcrowding reaches a critical capacity, consistent with the formulation in \cite{bendahmane2007two}. Driven by this volume-filling principle \cite{painter2002volume,hillen2001global}, we adopt the following prey-taxis sensitivity function:
\begin{equation}
	\sigma(v) =
	\begin{cases}
		\chi_v\left(1 - \dfrac{v}{v_s}\right)^2, & \text{if } 0 \leq v < v_s, \\[2mm]
		0, & \text{if } v \geq v_s,
	\end{cases}
\end{equation}
where $\chi_v$ is  parameter. 
Accounting for both random diffusion and prey-tactic movement, the spatiotemporal evolution of the population in a bounded spatial domain $\Omega \subset \mathbb{R}^N$ ($N \ge 1$) with a smooth boundary $\partial\Omega$ is governed by the following reaction-diffusion-advection system:
\begin{equation}
	\begin{cases}
		\displaystyle 
		\frac{\partial u}{\partial t} = d_u \Delta u + ru \left( 1-\frac{u}{K}\right) - \frac{auv}{1+hv+du^2},
		& \text{in } Q_T, \\[2mm]
		
		\displaystyle 
		\frac{\partial v}{\partial t} = d_v \Delta v - \nabla \cdot \left(\sigma(v) \nabla u\right) + \frac{bauv}{1+hv+du^2} - mv,
		& \text{in } Q_T, \\[2mm]
		
		\displaystyle 
		\frac{\partial u}{\partial \nu} = \frac{\partial v}{\partial \nu} = 0,
		& \text{on } \Sigma_T, \\[2mm]
		
		\displaystyle 
		u(x,0) = u_0(x), \quad v(x,0) = v_0(x),
		& \text{in } \Omega,
	\end{cases}
	\label{2.2}
\end{equation}
where $u(x,t)$ and $v(x,t)$ represent the population densities of prey and predator at spatial location $x$ and time $t$, respectively. Here, $Q_T = \Omega \times (0,T)$ and $\Sigma_T = \partial \Omega \times (0,T)$ for a fixed time $T > 0$, while $\nu$ denotes the outward unit normal vector on $\partial\Omega$.
For simplicity, system (\ref{2.2}) is nondimensionalized using the scaling transformations:
\[ u \to ku, \qquad v \to \frac{r}{a}v, \qquad t \to \frac{t}{r}.	\]
Here, the variables on the right-hand side of the arrows denote the newly non-dimensionalized quantities. Substituting these rescalings into system (\ref{2.2}) leads to the normalized system:
Therefore, we obtain the following system:
\begin{equation}
	\begin{cases}
		\displaystyle 
		\frac{\partial u}{\partial t}
		= d_1 \Delta u + u( 1-u) - \frac{uv}{1+\alpha v+\beta u^2} ,
		& \text{in } Q_T, \\[2mm]
		
		\displaystyle 
		\frac{\partial v}{\partial t}
		= d_2 \Delta v - \nabla \cdot \left(\sigma(v)v \nabla u\right) + \frac{\gamma uv}{1+\alpha v+\beta u^2} - \mu v,
		& \text{in } Q_T, \\[2mm]
		
		\displaystyle 
		\frac{\partial u}{\partial \nu}
		= \frac{\partial v}{\partial \nu}
		= 0,
		& \text{on } \Sigma_T, \\[2mm]
		
		\displaystyle 
		u(x,0) = u_0(x), \quad v(x,0) = v_0(x),
		& \text{in } \Omega,
	\end{cases}\label{2.3}
\end{equation}
where the dimensionless parameters are:
\begin{equation}
	d_1= \frac{d_u}{r},\ \
	d_2= \frac{d_v}{r}, \ \
	\alpha =\frac{hr}{a},\ \
	\beta = dk^2,\ \
	\gamma = \frac{bak}{r},\ \ 
	\mu = \frac{m}{r},\ \ 
	\chi=\frac{\chi_v k}{r}, \ \ 
	v_m= \frac{a v_s}{r}
	\label{2.4}
\end{equation}
All parameters are positive: $d_1, d_2, \alpha, \beta, \gamma, \mu ,\chi, v_m > 0$, and prey-taxis sensititvity function transformed as:
\begin{equation}
	\sigma(v) =
	\begin{cases}
		\chi\left(1 - \dfrac{v}{v_m}\right)^2, & \text{if } 0 \leq v < v_m, \\[2mm]
		0, & \text{if } v \geq v_m.
	\end{cases}
\end{equation}
Throughout the remainder of this manuscript, all theoretical and numerical investigations are conducted exclusively on the non-dimensionalized system (\ref{2.3}). In this model, $d_1$ and $d_2$ represent the rescaled diffusion rates of the prey and predator, while $\alpha$ and $\beta$ account for predator interference and prey group defense, respectively. Furthermore, $\gamma$ denotes the biomass conversion efficiency, $\mu$ is the predator mortality rate, and $\chi$ measures the intensity of prey-tactic sensitivity.
	Observe that steady-state solutions of system (\ref{2.3}) satisfy the following strongly coupled elliptic system:
	\begin{equation}
		\begin{cases}
			\displaystyle 
			-d_1 \Delta u = u(1-u) - \frac{uv}{1+\alpha v+\beta u^2},
			& \text{in } \Omega, \\[2mm]
			
			\displaystyle 
			-d_2 \Delta v + \nabla \cdot \left(\sigma(v)v \nabla u\right)
			= \frac{\gamma uv}{1+\alpha v+\beta u^2} - \mu v,
			& \text{in } \Omega, \\[2mm]
			
			\displaystyle 
			\frac{\partial u}{\partial \nu}
			=
			\frac{\partial v}{\partial \nu}
			= 0,
			& \text{on } \partial \Omega.
		\end{cases}\label{2.6}
	\end{equation}

	\section{Global existence of classical solutions}\label{section3}
	In this section, we establish the global existence of solutions for the prey–predator model (\ref{2.3}). Our proof relies on the Banach contraction mapping principle, combined with $L^p$ estimates and Schauder estimates for parabolic partial differential equations.
	We have 
	$\sigma(v) \in C^1([0, +\infty)),$
	and $\sigma'(v)$ is Lipschitz continuous, i.e.,
	\begin{equation}|\sigma'(v_1) - \sigma'(v_2)| \le L |v_1 - v_2| 
	\quad \text{for any } v_1, v_2 \in [0, +\infty), \label{3.1}
\end{equation}
	where $L$ is a positive constants. Let $\eta(v) := v\,\sigma(v)$, so both
\begin{equation}
	\eta(v) \text{ and } \eta'(v) \text{ are bounded, with } \eta'(v) \text{ being Lipschitz continuous.}\label{3.2}
\end{equation}
To establish the existence and uniqueness of solutions to system (\ref{2.3}), we impose the following standard assumptions on the domain and initial data:
	\begin{equation}
		\begin{aligned}
			& 0 \le u_0(x) \le 1, \quad v_0(x) \ge 0, \quad \text{for all } x \in \overline{\Omega}, \\
			& \partial \Omega \in C^{2+\theta}, \quad u_0, v_0 \in C^{2+\theta}(\overline{\Omega}) \quad \text{with } \theta \in (0,1), \\
			& \frac{\partial u_0}{\partial \nu} = \frac{\partial v_0}{\partial \nu} = 0 \quad \text{on } \partial \Omega.
		\end{aligned}
		\label{3.3}
	\end{equation}
	
	For integers $m \ge 0$ and exponents $\theta, \delta \in (0,1)$, $C^{m+\theta,\delta}_{x,t}(Q_T)$ represents the space of functions $u(x,t)$ bounded under the norm defined in \cite{friedman2005analysis}:
	\[
	\|u\|_{C^{m+\theta,\delta}_{x,t}(Q_T)} 
	= \sum_{|l|=0}^{m} \left( \sup_{Q_T} |D_x^l u| 
	+ \langle D_x^l u \rangle^{(\theta)}_{x,Q_T} 
	+ \langle D_x^l u \rangle^{(\delta)}_{t,Q_T} \right),
	\]
	in which the spatial and temporal seminorms are respectively given by
	\[
	\langle w \rangle^{(\theta)}_{x,Q_T} 
	= \sup_{(x,t),(y,t)\in Q_T} \frac{|w(x,t) - w(y,t)|}{|x - y|^\theta},
	\]
	\[
	\langle w \rangle^{(\delta)}_{t,Q_T} 
	= \sup_{(x,t),(x,\tau)\in Q_T} \frac{|w(x,t) - w(x,\tau)|}{|t - \tau|^\delta}.
	\]
	
	In addition, the function space $C^{2+\theta,\,1+\delta}_{x,t}(Q_T)$ is endued with the norm
	\[
	\|u\|_{C^{2+\theta,\delta}_{x,t}(Q_T)} 
	+ \|u_t\|_{C^{\theta,\delta}_{x,t}(Q_T)}.
	\]
	The existence and uniqueness framework for system (\ref{2.3}) is developed across three subsections. Local existence and uniqueness are first proved in Subsection \ref{section3.1}. Uniform a priori estimates are then derived in Subsection \ref{section3.2}, which subsequently serve to establish the global well-posedness of system (\ref{2.3}) in Subsection \ref{section3.3}.
	\subsection{Local existence and uniqueness}\label{section3.1}
We start by considering the problem:
	\begin{equation}
		\begin{aligned}
			&\partial_t v - d_2 \Delta v + \nabla \cdot \big( \eta(v)\nabla u \big) = h v\text{ in } Q_T, \\
			&\frac{\partial v}{\partial \nu} = 0 
			\quad \text{ on } \Sigma_T,  \\
			&v(x,0) = v_0(x), 
			\quad x \in \Omega 
		\end{aligned} \label{3.4}
	\end{equation}
	To ease notation, $A$ represents a generic positive constant throughout this section which can vary with $T$, while $A_0$ stands for a positive constant that remains free of $T$.
	\begin{lemma}\label{lemma3.1}
		Assume that $u(x,t) \in C^{2+\theta,\,1+\theta/2}(Q_T)$ and $h(x,t) \in C^{\theta,\,\theta/2}(Q_T)$ satisfy the bounds
		\begin{equation}
			\|u\|_{C^{2+\theta,\,1+\theta/2}(Q_T)} \leq A_0, 
			\quad 
			\|h\|_{C^{\theta,\,\theta/2}(Q_T)} \leq A_0. \label{3.5}
		\end{equation}
		Under the assumption \ref{3.3}, there exists a sufficiently small $T>0$, depending on $\|v_0\|_{C^{2+\alpha}(\Omega)}$, such that the nonlinear problem \ref{3.4} admits a unique non-negative solution
		$
		v(x,t) \in C^{2+\theta,\,1+\theta/2}(Q_T).
		$
	\end{lemma}
	\begin{proof}
		We prove this lemma using a fixed point argument.
		Let $X$ be the Banach space consisting of functions $v$ equipped with the norm
		\[
		\|v\|_{C^{1+\theta,\,\theta/2}(Q_T)}, \quad 0 < T < 1.
		\]
		Define the closed subset
		\[
		X_{M_0} = \left\{ v \in X : v(x,0) = v_0(x) \ \text{and} \ \|v\|_{C^{1+\theta,\,\theta/2}(Q_T)} \leq M_0 \right\},
		\]
		where
		\[
		M_0 = \|u_0\|_{C^{2+\theta}(\Omega)} + \|v_0\|_{C^{2+\theta}(\Omega)} + 1.
		\]
		For each function $v \in X_{M_0}$, let $\tilde{v} = F(v)$ represent the unique solution to the linear problem:
		\begin{equation}
			\begin{aligned}
				\partial_t \tilde{v} - d_2 \Delta \tilde{v} - h \tilde{v}
				&= -\eta'(v)\,\nabla u \cdot \nabla v - \eta(v)\,\Delta u 
				\quad \text{in } Q_T, \\
				\frac{\partial \tilde{v}}{\partial \nu} &= 0 
				\quad \text{on } \Sigma_T, \\
				\tilde{v}(x,0) &= v_0(x), \quad x \in \Omega.
			\end{aligned}
			\label{3.6}
		\end{equation}
		using the fact from (\ref{3.2}),  $\eta(v)$ and its derivative 
		$\eta'(v)$ are bounded functions, and $\eta'(v) $ is Lipschitz continuous and condition (\ref{3.5},) and the fact that $v \in X_B$, it follows that
		\begin{equation}
		f_1 := -\eta'(v)\,\nabla u \cdot \nabla v  - \eta(v)\,\Delta u 
		\in C^{\theta,\,\theta/2}(Q_T).\label{3.7}
	\end{equation}
		using conditions \ref{3.3}, \ref{3.5} together with the parabolic Schauder theory (see \cite{ladyzhenskaia1968linear}), we obtain that problem \ref{3.6} admits a unique solution $\tilde{v}$ satisfying
	\begin{equation}
		\begin{aligned}
			\|\tilde{v}\|_{C^{2+\theta,\,1+\theta/2}(Q_T)}
			& \le 
			\|\tilde{v}|_{t=0}\|_{C^{2+\theta}(\Omega)} + M_1(M_0)
			= 
			\|v_0\|_{C^{2+\theta}(\Omega)} + M_1(M_0) \\
			& \le M_0 + M_1(M_0) := M_2(M_0), 
		\end{aligned}
		\label{3.8}
	\end{equation}
	where $M_1(M_0)$ and $M)_2(M_0)$ are positive constants determined solely by $M_0$. In the sequel, $M_j \equiv M_j(M_0)$ ($j=3,4,\dots$) denote generic positive constants that depend exclusively on $M_0$.
	
	Furthermore, for an arbitrary function $\tilde{v}(x,t)$, we have
		\begin{equation}
		\|\tilde{v}(x,t) - \tilde{v}(x,0)\|_{C^{1+\theta,\,\theta/2}(Q_T)}
		\le 
		A_0 \max\left(T^{\theta/2},\, T^{1-\theta/2}\right)
		\|\tilde{v}\|_{C^{2+\theta,\,1+\theta/2}(Q_T)}. \label{3.9}
	\end{equation}
		Together, (\ref{3.8}) and (\ref{3.9}) imply that if $T > 0$ is picked sufficiently small (determined by $M_0$),
	\begin{equation}
		\|\tilde{v}\|_{C^{1+\theta,\,\theta/2}(Q_T)}
		\le 
		\|\tilde{v}(x,0)\|_{C^{1+\theta,\,\theta/2}(Q_T)}
		+ A_0 \max\left(T^{\theta/2},\, T^{1-\theta/2}\right) M_2(M_0)
		\le 
		\|v_0\|_{C^{2+\theta}(\Omega)} + 1
		\le M_0. \label{3.10}
	\end{equation}
	Therefore, $\tilde{v} \in X_{M_0}$, confirming that $F$ maps $X_{M_0}$ into itself. To establish that $F$ acts as a contraction mapping, we proceed in analogy with \cite{tao2010global}. Applying the Banach contraction principle, $F$ possesses a unique fixed point $v$, which serves as the solution to system \eqref{2.3}. Furthermore, since $u \in C^{2+\theta,\,1+\theta/2}(Q_T)$, the parabolic maximum principle \cite{ladyzhenskaia1968linear} guarantees $v(x,t) \ge 0$. This concludes the proof. \hfill $\square$
	\end{proof}
	\begin{theorem}\label{theorem3.2}
	Under assumption \eqref{3.3}, system \eqref{2.3} admits a unique solution 
	$U(x,t) = (u(x,t), v(x,t)) \in C^{2+\theta,\,1+\theta/2}(Q_T)$ 
	for a sufficiently small $T > 0$, where the time horizon $T$ depends on the initial norm 
	$\|U_0\|_{C^{2+\theta}(\Omega)} := \|u_0\|_{C^{2+\theta}(\Omega)} + \|v_0\|_{C^{2+\theta}(\Omega)}$. 
	Furthermore, the solution satisfies the non-negativity condition:
	\begin{equation}
		u(x,t) \ge 0, \quad v(x,t) \ge 0 \quad \text{in } Q_T.
		\label{3.11}
	\end{equation}
	\end{theorem}
	\begin{proof}
	We establish the local existence of solutions using a fixed-point argument. Let $Y$ be the Banach space of functions $U=(u,v)$ equipped with the norm
	\[
	\|U\|_{C^{\theta,\theta/2}(Q_T)}, \quad 0<T<1.
	\]
	Define the subset of $Y$ as
	\[
	Y_{N_0} = \left\{ U = (u,v) \in Y : u, v \ge 0 \text{ in } Q_T, \; U|_{t=0} = (u_0, v_0), \text{ with } \|U\|_{C^{\theta,\theta/2}(Q_T)} \le N_0 \right\}
	\]
	where $N_0>0$ is chosen as before. For any $U \in Y_{N_0}$, define the mapping $G$ by
	\[
	\bar{U} = G U = (\bar{u}, \bar{v}),
	\]
	where $\bar{U}$ uniquely solves the system
	\begin{align}
		&\frac{\partial \bar{u}}{\partial t} - d_1 \Delta \bar{u} = \left( 1-u - \frac{v}{1+\alpha v + \beta u^2 }\right) \bar{u},
		\text{ in } Q_T \label{3.12}\\
		&\frac{\partial \bar{u}}{\partial \nu}=0 \text{ on } \Sigma_T, \quad \bar{u}(x,0)= u_0(x) \text{ for } x \in \Omega, \label{3.13}\\
		&\frac{\partial \bar{v}}{\partial t}
		- d_2 \Delta \bar{v} - \nabla \cdot \left(\eta(\bar{v}\nabla \bar{u}\right) = \left( \frac{\gamma u}{1+\alpha v+\beta u^2} - \mu \right)\bar{v}, \label{3.14}\\
		& \frac{\partial \bar{v}}{\partial \nu}=0 \text{ on } \Sigma_T, \quad \bar{v}(x,0)= v_0(x) \text{ for } x \in \Omega,\label{3.15}
	\end{align}
	Applying the parabolic Schauder estimates alongside equations \eqref{3.12} and \eqref{3.13}, condition \eqref{3.3}, and the fact that $(u,v) \in Y_{N_0}$, we deduce that problem (\ref{3.12}) - (\ref{3.13}) admits a unique solution $\bar{u}$ satisfying
	\begin{equation}
		\begin{aligned}
			\|\bar{u}\|_{C^{2+\theta,\,1+\theta/2}(Q_T)}
			&\le 
			\|\bar{u}|_{t=0})\|_{C^{2+\theta}(\Omega)} + M_3(N_0)
			= 
			\|u_0\|_{C^{2+\theta}(\Omega)} + M_3(N_0).\\
			&\le N_0 + M_3(N_0) := M_4(N_0).
		\end{aligned}\label{3.16}
	\end{equation}
	Furthermore, from (\ref{3.12}), (\ref{3.13}), $u_0(x)\ge 0$ and the parabolic maximum principle, we deduce:
	\begin{equation}
	\bar{u}(x,t) \ge 0 \quad \text{in } Q_T. \label{3.17}
\end{equation}
	following same way, by (\ref{3.14}), (\ref{3.15}), $(u,v)\in Y_{N_0} $ and Lemma \ref{lemma3.1}, system \eqref{3.14} - \eqref{3.15} admits a unique solution $\bar{v}$ satisfying
	\begin{equation}
		\|\bar{v}\|_{C^{2+\theta}(\Omega)} \le M_5(N_0)   \label{3.18}
	\end{equation}
	with
	\begin{equation}
		\bar{v}\ge 0 \text{ in } Q_T. \label{3.19}
	\end{equation}
	From estimates (\ref{3.16}) and (\ref{3.18}), we obtain
	\begin{equation}
		\|\bar{U}\|_{C^{2+\theta,\,1+\theta/2}(Q_T)} \leq M_6(N_0).\label{3.20}
	\end{equation}
	Moreover, for any function $\bar{U}(x,t)$, one can verify that
	\begin{equation}
		\|\bar{U}(x,t) - \bar{U}(x,0)\|_{C^{\theta,\,\theta/2}(Q_T)} 
		\leq A_0 \max\left( T^{\theta/2},\, T^{1-\theta/2} \right)
		\|\bar{U}\|_{C^{2+\theta,\,1+\theta/2}(Q_T)}. \label{3.21}
	\end{equation}
	Combining (\ref{3.20}) with (\ref{3.21}), we deduce that, for sufficiently small $T>0$ (depending only on $N_0$),
	\begin{align}
		\|\bar{U}\|_{C^{\theta,\,\theta/2}(Q_T)} 
		&\leq \|\bar{U}(x,0)\|_{C^{\theta,\,\theta/2}(Q_T)}  
		+ A_0 \max\left( T^{\theta/2},\, T^{1-\theta/2} \right)
		\|\bar{U}\|_{C^{2+\theta,\,1+\theta/2}(Q_T)} \notag \\
		&\leq \|U_0\|_{C^{2+\theta}(\Omega)} + 1 \equiv N_0. \label{3.22}
	\end{align}
	
	Therefore $\bar{U} \in Y_{N_0}$, confirming that $G$ maps $Y_{N_0}$ into itself. To establish that $G$ acts as a contraction mapping, we proceed in analogy with  \cite{tao2008global}. Applying the Banach contraction principle, $G$ possesses a unique fixed point $U$, which serves as the solution to system (\ref{2.3}). Furthermore, applying Schouder parabolic theory, regularity of $U$ can be improved to  
	$ U \in C^{2+\theta,\,1+\theta/2}(Q_T)$. 
\end{proof}
	\subsection{A priori bounds}\label{section3.2}
	We establish a priori bounds for system \eqref{2.3}, which are essential to prove the global existence of solutions. 
	\begin{lemma}
		If \eqref{3.3} holds and let $(u,v) \in C^{2,1}(Q_T)$ be a classical solution to system \eqref{2.3}. Then, \begin{equation}
			0\le u \le 1 , \quad v \ge 0.\label{3.23}
		\end{equation}
	\end{lemma}
	\begin{proof}
		Rewriting the system \ref{2.3} as 
		\begin{align}
			&\frac{\partial {u}}{\partial t} - d_1 \Delta {u} - \left( 1-u - \frac{v}{1+\alpha v + \beta u^2 }\right) {u}=0,
			\text{ in } Q_T \label{3.24}\\
			&\frac{\partial {u}}{\partial \nu}=0 \text{ on } \Sigma_T, \quad {u}(x,0)= u_0(x) \text{ for } x \in \Omega, \label{3.25}\\
			&\frac{\partial {v}}{\partial t}
			- d_2 \Delta {v} + \eta'(v)\nabla u\cdot \nabla v + \left[\sigma(v) \Delta {u} - \frac{\gamma u}{1+\alpha v+\beta u^2} + \mu \right]{v}=0, \label{3.26}\\
			& \frac{\partial {v}}{\partial \nu}=0 \text{ on } \Sigma_T, \quad {v}(x,0)= v_0(x) \text{ for } x \in \Omega. \label{3.27}
		\end{align} 
	Since $u \equiv 0$, $v \equiv 0$ are solutons to (\ref{3.24})--(\ref{3.27}), so by Maximum principle \cite{protter1967maximum}
	\begin{equation}\label{3.28}
	v(x,t) \ge 0,\qquad
	u(x,t) \ge 0. 
	\end{equation}
From equations (\ref{3.24}), (\ref{3.25}), and (\ref{3.28}),
\begin{equation}
\frac{\partial {u}}{\partial t} - d_1 \Delta {u} \le u( 1-u). \label{3.29}
\end{equation}
Let $\bar{u} $ is the solution of logistic equation, then
$
\bar{u}(0) = \max_{x \in \Omega} u_0(x) \le 1.
$
Then $\bar{u}(t)$ is a supersolution to \ref{3.29}, hence
\begin{equation}
u(x,t) \le \bar{u}(t) \le 1. \label{3.30}
\end{equation}
This completes the proof.
		\end{proof}
	\subsection{Global existence of solution}\label{section3.3}
	To ensure global-in-time existence of solutions of the sytem (\ref{2.3}), we start with following Lemma
	\begin{lemma}\label{lemma3.4}
		Suppose $(u,v) \in C^{2,1}(Q_T)$ is a classical solution to system \eqref{2.3}. Then, for every $p > 1$, there exists a positive constant $A$ such that
		\begin{equation}
		\|u\|_{L^{p+1}(Q_T)} \leq A. \label{3.31}
		\end{equation}
	\end{lemma}
	\begin{proof}
	We multiply the first equation of system \eqref{2.3} by $u$ and integrate over $Q_T$. Applying the no-flux condition, the non-negativity $u \ge 0, v \ge 0$, and the estimate $u(1-u) - \frac{uv}{1+\alpha v +\beta u^2} \le u$, it follows that
		\begin{equation}
			\frac{1}{2} \int_{\Omega} u^2(x,t)\,dx 
			- \frac{1}{2} \int_{\Omega} u_0^2(x)\,dx 
			+ d_1 \int_0^t \int_{\Omega} |\nabla u|^2 \,dx\,dt 
			\leq\int_0^t \int_{\Omega} u^2 \,dx\,dt. \label{3.32}
		\end{equation}
		Using (\ref{3.3}), (\ref{3.23}), we get
		\begin{equation}
			\int_0^t \int_{\Omega} |\nabla u|^2 \,dx\,dt 
			\leq A. \label{3.33}
		\end{equation}
		Taking into the account $u \ge0$, $v\ge0$ and 
		\begin{equation*}
			\frac{\gamma u v}{1+\alpha v+ \beta u^2} - \mu v \le \frac{\gamma u v}{1+\alpha v+ \beta u^2} \le \frac{\gamma u v}{1+\alpha v}\le \frac{\gamma}{\alpha}.
		\end{equation*}
		Integrating the second equation in \eqref{2.3} against $v^p$ over $Q_T$ and invoking the zero-flux conditions, we deduce that
		\begin{equation}
			\begin{aligned}
				\frac{1}{1+p} &\int_{\Omega} v^{p+1}(x,t)\,dx 
				- \frac{1}{1+p} \int_{\Omega} v_0^{p+1}(x)\,dx + p d_2\int_0^t \int_{\Omega} v^{p-1} |\nabla v|^2 \, dx\,dt\\
				&\le p \int_0^t \int_{\Omega} v^p\,\sigma(v)\,\nabla u \cdot \nabla v \, dx\,dt + \frac{\gamma}{\alpha}\int_0^t \int_{\Omega} v^{p+1}dxdt.
			\end{aligned}\label{3.34}
		\end{equation}
		We know that
		\begin{equation}\begin{aligned}
				&\left| \int_0^t \int_{\Omega} v^p\,\sigma(u)\,\nabla u \cdot \nabla v \, dx\,dt \right|=
				\left|\int_0^t \int_{\Omega} v^{\frac{p+1}{2}}\sigma(v) v^{\frac{p-1}{2}}\nabla u\cdot \nabla v \,dx\,dt\right|\\
				&\leq v_m^{\frac{p+1}{2}} \chi \int_0^t \int_{\Omega} \left| v^{\frac{p-1}{2}} \nabla u\cdot\nabla v \right|\,dx\,dt\\
				&\le \epsilon \int_0^t \int_{\Omega} v^{p-1} |\nabla v|^2 \,dx\,dt + \frac{1}{2\epsilon}A_0\int_0^t \int_{\Omega} |\nabla u|^2 \,dx\,dt
			\end{aligned}\label{3.35}
		\end{equation}
		for sufficiently small $\epsilon>0$.
		From (\ref{3.33}), (\ref{3.34}) and (\ref{3.35}), we deduce that
		\begin{align}
			\int_{\Omega} v^{p+1}(x,t)\,dx 
			+ p(p+1)(d_2 - \epsilon)\int_0^t \int_{\Omega} v^{p-1} |\nabla v|^2 \,dx\,dt
			\leq A + A_0 \int_0^t \int_{\Omega} v^{p+1} \,dx\,dt.
			\label{3.36}
		\end{align}
		We take \(0 < \epsilon < d_2\), so we deduce from (\ref{3.36}):
		\begin{align*}
			\int_{\Omega} v^{p+1}(x,t)\,dx 
			\leq A + A_0 \int_0^t \int_{\Omega} v^{p+1} \,dx\,dt.
		\end{align*}
	Applying Grönwall's inequality \cite{bellman1943stability}, we arrive at
		\begin{align*}
			\int_0^t \int_{\Omega} v^{p+1} \,dx\,dt \leq A.
		\end{align*}
		This concludes the proof of Lemma \ref{lemma3.4}.
	\end{proof}
	\begin{lemma}
		Suppose $(u,v) \in C^{2,1}(Q_T)$ be a classical solution to system \eqref{2.3}. Then, for every $p > 5$, 
		\begin{equation}
			\|(u,v)\|_{W^{2,1}_p(Q_T)} \leq A. \label{3.37}
		\end{equation}
	\end{lemma}
	
	\begin{proof}
		We first express the equation for $u$ in system \eqref{2.3} as
		\begin{equation}
			\partial_t u - d_1 \Delta u - \left( 1 - u - \frac{v}{1+\alpha v+\beta u^2} \right) u = 0. \label{3.38}
		\end{equation}
		By virtue of \eqref{3.23} and Lemma \ref{lemma3.4}, it follows that
		\begin{equation}
			\left\| 1 - u - \frac{v}{1+\alpha v+\beta u^2} \right\|_{L^p(Q_T)} \le A. \label{3.39}
		\end{equation}
		Applying maximal parabolic $L^p$-regularity theory to \eqref{3.38} in conjunction with bounds \eqref{3.23}, \eqref{3.31}, and \eqref{3.39}, it follows that
		\begin{equation}
			\|u\|_{W^{2,1}_p(Q_T)} \leq A. \label{3.40}
		\end{equation}
		Since $p > 5$, the Sobolev embedding theorem (\cite{ladyzhenskaia1968linear}, Lemma~3.3, p.~80) applied to \eqref{3.40} yields
		\begin{equation}
			\|\nabla u\|_{L^\infty(Q_T)} \leq A. \label{3.41}
		\end{equation}
		
		Next, we rewrite the governing equation for $v$ in non-divergence form:
		\begin{equation}
			v_t - d_2\Delta v + \eta'(v)\nabla u \cdot \nabla v = -\eta(v)\Delta u - \mu v + \frac{\gamma uv}{1+\alpha v +\beta u^2}. \label{3.42}
		\end{equation}
		Combining estimates \eqref{3.2}, \eqref{3.23}, \eqref{3.31}, and \eqref{3.41}, the coefficients and right-hand side of \eqref{3.42} satisfy
		\begin{equation}
			\|\eta'(v)\nabla u\|_{L^\infty(Q_T)} \leq A, \qquad \left\| -\eta(v)\Delta u - \mu v + \frac{\gamma uv}{1+\alpha v +\beta u^2} \right\|_{L^p(Q_T)} \leq A. \label{3.43}
		\end{equation}
		Consequently, invoking standard parabolic $L^p$-estimates for \eqref{3.42}, we deduce that
		\begin{equation}
			\|v\|_{W^{2,1}_p(Q_T)} \leq A. \label{3.44}
		\end{equation}
		Combining the bounds for $u$ and $v$ completes the proof.
	\end{proof}
		\begin{lemma}\label{lemma3.6}
			Suppose that $(u,v)\in C^{2,1}(Q_T)$ solves system \eqref{2.3}. Then there is a positive constant $A$ such that
			\begin{equation}
				\|u,v\|_{C^{2+\theta,\,1+\theta/2}(Q_T)}\leq A .
				\label{3.45}
			\end{equation}
		\end{lemma}
		
		\begin{proof}
			In view of \eqref{3.37} and the Sobolev embedding theorem (\cite{ladyzhenskaia1968linear}, Lemma 3.3, p.--80), by choosing $p>5$, we obtain
			\begin{equation}
				\|u,v\|_{C^{\theta,\,\theta/2}(Q_T)}\leq A .
				\label{3.46}
			\end{equation}
			We now apply the parabolic Schauder estimate to the first equation of the system \eqref{2.3}. Combining \eqref{3.3} with estimates \eqref{3.23} and \eqref{3.46}, it follows that
			\begin{equation}
				\|u\|_{C^{2+\theta,\,1+\theta/2}(Q_T)}\leq A .
				\label{3.47}
			\end{equation}
			In the smane manner, applying the parabolic Schauder estimate to the second equation of the system \eqref{2.3}, and using \eqref{3.2} and \eqref{3.3} together with \eqref{3.23}, \eqref{3.46}, and \eqref{3.47}, gives
			\begin{equation}
				\|v\|_{C^{2+\theta,\,1+\theta/2}(Q_T)}\leq A .
				\label{3.48}
			\end{equation}
			Combining \eqref{3.47} and \eqref{3.48}, we conclude that $	\|u,v\|_{C^{2+\theta,\,1+\theta/2}(Q_T)}\leq A.$ Therefore, the proof is complete.
		\end{proof}
		By Lemma \eqref{lemma3.6}, the local solution established in Theorem \eqref{theorem3.2} can be continued for all time. Consequently, we obtain the following result.
		
		\begin{theorem}
			Under assumption \eqref{3.3}, for every $T>0$, system \eqref{2.3} possesses a unique solution
			$
			(u,v)\in C^{2+\theta,\,1+\theta/2}(Q_T).
			$
			Furthermore, the solution satisfies
			$
			0\le u(x,t)\leq 1,
			\
			v(x,t)\geq 0,
			$
			for every $x\in\Omega$ and $t>0$.
		\end{theorem}
	\section{Interactions with no spatial structure}
	This section is devoted to the analysis of the temporal dynamics for system \eqref{2.3}. Specifically, we explore the existence and linear stability of positive steady states for the kinetic model \eqref{4.1} within the non-negative quadrant $\mathbb{R}^2_+$. In the absence of spatial diffusion and taxis mechanisms, the governing framework reduces to
	\begin{equation}
		\begin{aligned}
			\frac{du}{dt} &= u(1-u) - \frac{uv}{1 + \alpha v + \beta u^2}, \\
			\frac{dv}{dt} &= \frac{\gamma u v}{1 + \alpha v + \beta u^2} - \mu v.
		\end{aligned}\label{4.1}
	\end{equation}
	As shown in \cite{berezovskaya2001parametric,Li2007HeteroclinicBI}, system (\ref{4.1}) in the positive quadrant is equivalent to solving the polynomial system:
	\begin{equation}
		\begin{aligned}
			\frac{du}{dt} &= u(1-u)(1 + \alpha v + \beta u^2) - uv, \\[4pt]
			\frac{dv}{dt} &= \gamma u v - \mu \left(1 + \alpha v + \beta u^2\right) v.
		\end{aligned}\label{4.2}
	\end{equation}
	From the following lemma we show, the non-negativity and boundedness of solutions to system \eqref{4.2} in the positive quadrant.
	\begin{lemma}
		\label{lemmaboundedness}
		Under the initial conditions $u_0 > 0$ and $v_0 > 0$, the solution of system (\ref{4.2}) is nonnegative and ultimately bounded, which implies
		\begin{equation}
			\limsup_{t \to \infty} W(\tau) \leq \max\left\{ \frac{1+\mu}{\mu} u_0,\; \frac{1+\mu}{\mu} \right\}, \quad \text{where } W(t) = \gamma u(t) + v(t).
		\end{equation}
	\end{lemma}
	\begin{proof}
		Applying the governing equation for $u$ in system \eqref{4.2}, we obtain $
		\frac{du}{dt} \leq u(1-u),
		$
		which implies
		\[
		u(t) \leq \max\{u_0,1\} \equiv M
		\]
		for all $t \geq 0$.
		Define $W(t)=\gamma u(t)+v(t)$. Then
		\[
		\frac{dW}{dt}
		= \gamma u(1-u) - \mu v
		= \gamma u(1-u+\mu) - \mu W
		\leq \gamma M(1+\mu) - \mu W.
		\]
		Upon solving this differential inequality, it follows that
		\[
		W(t) \leq W(0)e^{-\mu t}
		+ \frac{\gamma M(1+\mu)}{\mu}\left(1-e^{-\mu t}\right).
		\]
		Taking $\limsup$ as $t \to \infty$, we obtain
		\[
		\limsup_{ t \to\infty} W(t)
		\leq \frac{\gamma M(1+\mu)}{\mu}
		=\frac{\gamma(1+\mu)}{\mu} \max\left\{u_0,1\right\}.
		\]
		Thus, the solutions are ultimately bounded.
	\end{proof}
	\subsection{Stability analysis}
	System \eqref{4.1} inherently possesses two boundary steady states, $E_0 = (0,0)$ and $E_1 = (1,0)$. To determine the existence of an interior equilibrium $(u^*, v^*)$ with $u^* > 0$ and $v^* > 0$, we set the nullclines to zero. The nullclines yield $v^* = \frac{\gamma u^*(1-u^*)}{\mu}$, which implies $u^* < 1$ for positivity. Meanwhile, first nullcline gives $v^* = \frac{(1-u^*)(1+\beta u^{*2})}{1-\alpha(1-u^*)}$. For $v^*$ to remain strictly positive, the denominator requires $1 - \alpha(1-u^*) > 0$, equivalent to $u^* > 1 - \frac{1}{\alpha}$. Consequently, any positive steady state $(u^*, v^*)$ must lie within the range
	\begin{equation*}
		\max\left\{1-\frac{1}{\alpha},0\right\}<u^*<1.
	\end{equation*}
	Now, by eliminating $v$ from both the nullclines, following quadratic equation is obtained 
	\begin{equation}\label{4.4}
		p(u) = (\alpha \gamma -\mu \beta) {u}^2 +\gamma(1-\alpha)u -\mu =0.
	\end{equation}
	So first coordinate of positive equilibrium points are the roots of (\ref{4.4}), which satisfy 	$\max\left\{1-\frac{1}{\alpha},0\right\}<u^*<1$ and second coordinate is given by $v^*=\frac{\gamma u^*(1-u^*)}{\mu}$.
	In the following lemma, we determine the conditions under which the system admits one ore more positive equilibrium points.
	\begin{lemma}\label{lemma4.2}
		\begin{enumerate}
			\item[(i)] If $\alpha<min\{1, \frac{\mu\beta}{\gamma}\}$, and  $\frac{2\mu\left(\sqrt{\alpha^2 + \beta(1 - \alpha)^2} - \alpha\right)}{(1 - \alpha)^2} <\gamma<\mu(1+\beta),$   then system \eqref{4.2} admits two interior equilibrium points ${E^*}_1=({u^*}_1,{v^*}_1)$ and ${E^*}_2=({u^*}_2,{v^*}_2)$,
			where
			$$ {u^*}_1 = \frac{\gamma(1-\alpha) - \sqrt{\gamma^2(1-\alpha)^2 - 4\mu(\mu\beta - \alpha\gamma)}}{2(\mu\beta-\alpha\gamma)}, \quad 
			{v^*}_1 = \frac{\gamma u_1 (1-u_1)}{\mu}
			$$
			$${u^*}_2 = \frac{\gamma(1-\alpha) + \sqrt{\gamma^2(1-\alpha)^2 - 4\mu(\mu\beta - \alpha\gamma)}}{2(\mu\beta-\alpha\gamma)}, \quad 
			{v^*}_2 = \frac{\gamma u_2 (1-u_2)}{\mu}.
			$$
			\item[(ii)] If $\alpha<min\{1, \frac{\mu\beta}{\gamma}\}$, and  $\frac{2\mu\left(\sqrt{\alpha^2 + \beta(1 - \alpha)^2} - \alpha\right)}{(1 - \alpha)^2} = \gamma<\mu(1+\beta),$   then system \eqref{4.2} admits a unique interior equilibrium point $(\frac{\gamma(1-\alpha)}{2(\mu\beta-\alpha\gamma)}, \frac{\gamma(1-\alpha)(\mu\beta-\gamma)}{(\alpha\gamma-\mu\beta)^2}$.
			\item[(iii)]  If $\gamma >\mu(1+\beta)$, then system \eqref{4.2} admits a unique interior equilibrium point ${E^*}_1=({u^*}_1,{v^*}_1).$
		\end{enumerate}
	\end{lemma}
	\begin{proof}
		We know that quadratic equation \ref{4.4} may have two positive roots if $\alpha\gamma-\mu\beta<0$, and $\gamma(1-\alpha)>0$, which implies $\alpha < min\{1,\frac{\mu\beta}{\gamma}\}.$ Also, the discriminant of \ref{4.2} should be greater than zero, which gives $\frac{2\mu\left(\sqrt{\alpha^2 + \beta(1 - \alpha)^2} - \alpha\right)}{(1 - \alpha)^2} <\gamma.$ Since both roots are less then one, it is possible only when, $p(1)<0$ which implies $\gamma<\mu(1+\beta).$ If the discriminant is zero then both the roots will coincide and we get unique equilibrium point. For the third part of the Lemma, in \ref{4.4}, $p(0)=-m<0$, and if $p(1)>0$, using intermediate value theorem on $(0,1)$, there is only one positive root in $(0,1).$
	\end{proof}
	At the equilibrium point $(u,v)$, the characteristic equation of the linearized system \eqref{4.2} reads
	\begin{equation*}
		\lambda^2 - (a + d)\lambda + a d - b c = 0,
	\end{equation*}
	where
	\begin{align*}
		&a = (1-2u)(1 + \alpha v + \beta u^2) + 2\beta u^2(1-u) - v, \quad
		b = \alpha u(1-u)-u  \quad
		c = v(\gamma - 2\mu \beta u),\text{ and } \\ &d=\gamma u - \mu (1+\alpha v+ \beta u^2)-\mu v \alpha.
	\end{align*}
	\begin{theorem}
		The species free equilibrium point $E_0=(0,0)$ is a saddle point possessing an unstable manifold in the $u$-direction and a stable manifold in the $v$-direction.
	\end{theorem}
	\begin{proof}
		At the equilibrium $E_0(0,0)$, the Jaccobian matrix has eigenvalues $\lambda_1=1$ and $\lambda_2= -\mu$. Since $\mu > 0$, we have $\lambda_1 > 0$ and $\lambda_2 < 0$. Hence, the equilibrium exhibits unstable behaviour along the $u$- direction and stable behaviour along the $v$-direction. 
	\end{proof}
	\begin{theorem}
		Regarding the predator-free equilibrium $E_1 = (1,0):$
		\begin{enumerate}
			\item[\rm (i)] If $\gamma < \mu(1+\beta)$, then $E_1$ is a locally asymptotically stable node.
			\item[\rm (ii)] If $\gamma > \mu(1+\beta)$, then $E_1$ is a saddle point, possessing a stable manifold along the $u$-axis and an unstable manifold along the $v$-axis.
		\end{enumerate}
	\end{theorem}
	
	\begin{proof}
		The eigenvalues of the Jacobian matrix evaluated at $E_1 = (1,0)$ are given by $\lambda_1 = -(1+\beta)$ and $\lambda_2 = \gamma - \mu(1+\beta)$. When $\gamma < \mu(1+\beta)$, both eigenvalues are strictly negative, making $E_1$ an asymptotically stable node. Conversely, if $\gamma > \mu(1+\beta)$, $\lambda_2 > 0$ while $\lambda_1 < 0$, which implies that $E_1$ is a saddle point.
	\end{proof}
	
	\begin{theorem}\label{theorem4.5}
		For interior equilibria:
		\begin{enumerate}
			\item[\rm (i)] The positive equilibrium ${E^*}_1$ is locally asymptotically stable provided that
			\[
			-2\beta {u^*_1}^2 + \left(2\beta + \alpha\gamma - \frac{\gamma}{\mu}\right) u^*_1 - \alpha\gamma < 0,
			\]
			and unstable if this expression is strictly positive.
			\item[\rm (ii)] The interior state ${E^*}_2$, whenever it exists, is inherently a saddle point.
		\end{enumerate}
	\end{theorem}
	
	\begin{proof}
		The Jacobian matrix associated with an arbitrary positive equilibrium $E^*$ takes the form
		\begin{equation}
			J = \begin{pmatrix}
				-\frac{\gamma}{\mu} {u^*}^2 + 2\beta {u^*}^2(1-u^*) & \alpha u^*(1-u^*) - u^* \\
				\gamma v^* - 2\mu\beta u^* v^* & -\mu\alpha v^*
			\end{pmatrix} 
			= \begin{pmatrix}
				a_{11} & a_{12} \\
				a_{21} & a_{22}
			\end{pmatrix}. \label{59}
		\end{equation}
		The determinant of $J$ simplifies to
		\begin{equation}
			\det(J) = \left[\gamma(1-\alpha) + 2(\alpha\gamma - \mu\beta) u^*\right] u^* v^*. \label{60}
		\end{equation}
		Furthermore, the trace of $J$ is given by
		\begin{equation}
			\operatorname{Tr}(J) = -\frac{\gamma}{\mu}{u^*}^2 + 2\beta {u^*}^2(1-u^*) - \mu\alpha v^* = u^* \left[-2\beta {u^*}^2 + \left(2\beta + \alpha\gamma - \frac{\gamma}{\mu}\right) u^* - \alpha\gamma\right]. \label{61}
		\end{equation}
		
		Evaluating these quantities at ${E^*}_1$, we find $\det(J) = \sqrt{\gamma^2(1-\alpha)^2 - 4\mu(\mu\beta - \alpha\gamma)}\, u^* v^* > 0$. Thus, stability is governed by the sign of $\operatorname{Tr}(J)$. If $-2\beta {u^*_1}^2 + \left(2\beta + \alpha\gamma - \frac{\gamma}{\mu}\right) u^*_1 - \alpha\gamma < 0$, the trace is negative, rendering ${E^*}_1$ locally asymptotically stable; otherwise, it is unstable.
		
		At ${E^*}_2$, the determinant evaluates to $\det(J) = -\sqrt{\gamma^2(1-\alpha)^2 - 4\mu(\mu\beta - \alpha\gamma)}\, u^* v^* < 0$. Because the determinant is strictly negative, ${E^*}_2$ is a saddle point.
	\end{proof}
	
	\begin{theorem}\label{theorem_4.6}
		Let ${E^*}_1$ denote the unique interior equilibrium of the system. Assuming ${E^*}_1$ is locally asymptotically stable and $\beta < 3$, then ${E^*}_1$ is globally asymptotically stable.
	\end{theorem}
\begin{proof}
	Consider the Dulac function
$
	B(u,v)=\frac{1}{uv},
$
	defined in the simply connected region $\mathbb{R}_+^2=\{(u,v):u>0,v>0\}$. In the system \ref{4.2}, we have $f(u,v)=u(1-u)(1+\alpha v+\beta u^2)-uv$
	and $g(u,v)= \gamma u v -\mu v (1+\alpha v +\beta u^2).$
	Then
	\[
	\frac{\partial(Bf)}{\partial u}
	+
	\frac{\partial(Bg)}{\partial v}
	=
	\frac{-1-\alpha v+2\beta u-3\beta u^2}{v}
	-\frac{\mu\alpha}{u}.
	\]
	Since, $
	2\beta u-3\beta u^2
	=
	\beta(2u-3u^2)
	\leq \frac{\beta}{3},$
	we have
	\[
	\frac{\partial(Bf)}{\partial u}
	+\frac{\partial(Bg)}{\partial v}
	\le
	\frac{-1-\alpha v+\beta/3}{v}
	-\frac{\mu\alpha}{u}.
	\]
	For $\beta<3$, 
	\[
	\frac{\partial(Bf)}{\partial u}
	+\frac{\partial(Bg)}{\partial v}<0
	\]
	for all $(u,v)\in \mathbb{R}_+^2$.
	Therefore, by the Bendixson--Dulac criterion \cite{perko2001differential}, the system admits no nontrivial periodic orbit in the positive quadrant. Hence ${E^*}_1$ is globally asymptotically stable in $\mathbb{R}_+^2.$ 
\end{proof}
	\subsection{Transcritical bifurcation}
	Let $
	F(u,v,)=
	\begin{pmatrix}
		u(1-u)(1+\alpha v+\beta u^2)-uv
		\\[6pt]
		\gamma uv-\mu(1+\alpha v+\beta u^2)v
	\end{pmatrix}.
	$
	The Jaccobian matrix at predator free equilibrium point $E_1=(1,0)$ is given by 
	\begin{equation*}
		J(E_1)= \begin{pmatrix}
			1+\beta & 0\\
			0& \gamma-\mu(1+\beta)
		\end{pmatrix}.
	\end{equation*}
	The Jaccobian matrix $J(E_1$ possess zero eigenvalue if $\gamma- \mu(1+\beta)=0 $. Let $X$ and $Y$ denote the right and left eigenvectors of $J(E_1)$, respectively, associated with the zero eigenvalue. So 
	$$X=\begin{pmatrix}
		x_1\\x_2
	\end{pmatrix} = \begin{pmatrix}
		0\\1
	\end{pmatrix} , Y =\begin{pmatrix}
		y_1\\y_2
	\end{pmatrix} = \begin{pmatrix}
		0\\1
	\end{pmatrix}$$
	Further, we compute the expressions $\Delta_1$, $\Delta_2$, and $\Delta_3$ to verify the transcritical bifurcation conditions discussed in Sotomayor's Theorem \cite{perko2001differential}. Thus, we obtain
	\begin{equation*}
		\Delta_1 
		= Y^{T}\left[F_\gamma(1,0)\right]
		= 
		\begin{bmatrix}
			0 & 1
		\end{bmatrix}
		\begin{bmatrix}
			0\\
			0
		\end{bmatrix}
		=0,
	\end{equation*}
	\begin{equation*}
		\Delta_2
		=
		Y^{T}\left[DF_\gamma(1,0)X\right]
		=
		\begin{bmatrix}
			0 & 1
		\end{bmatrix}
		\begin{bmatrix}
			0\\
			1
		\end{bmatrix}
		=1\neq0,
	\end{equation*}
	\begin{equation*}
		\Delta_3
		=
		Y^{T}\left[D^2F[(1,0),\gamma](X,X)\right]
		=
		-2\mu\alpha \neq0.
	\end{equation*}
	Hence, by Sotomayor's theorem, the equilibrium point $E_1$ undergoes a transcritical bifurcation when $\gamma-\mu(1+\beta)=0$.
	\begin{theorem}\label{theorem4.7}
		System \ref{4.2} undergoes a transcritical bifurcation at the predator free equilibrium point $E_1(1,0)$ with respect to the bifurcation parameter $\beta$, when
		$\beta=\beta_{TC}=\frac{\gamma}{\mu}-1,$
		where $\beta_{TC}$ denotes the critical bifurcation value.
	\end{theorem}
	\subsection{Saddle node bifurcation}
	Let $
	F(u,v,)=
	\begin{pmatrix}
		u(1-u)(1+\alpha v+\beta u^2)-uv
		\\[6pt]
		\gamma uv-\mu(1+\alpha v+\beta u^2)v
	\end{pmatrix}.
	$ From Lemma \ref{lemma4.2}, if $\alpha<min\{1, \frac{\mu\beta}{\gamma}\}$, and  $\frac{2\mu\left(\sqrt{\alpha^2 + \beta(1 - \alpha)^2} - \alpha\right)}{(1 - \alpha)^2} = \gamma<\mu(1+\beta),$ then system \ref{4.2} has repeated positive equilibrium point. We consider $\beta$ as our parameter of interest, let $\beta_{SN}=
	\frac{\alpha\gamma}{\mu}
	+\frac{\gamma^2(1-\alpha)^2}{4\mu^2}$ be bifurcation parameter and let $E^*_{SN}$ be equilibrium point at $\beta = \beta_{SN}$, then $E^*_{SN}=\left(\frac{\gamma(1-\alpha)}{2(\mu\beta-\alpha\gamma)}, \frac{\gamma(1-\alpha)(\mu\beta-\gamma)}{(\alpha\gamma-\mu\beta)^2}\right)$. At $\beta=\beta_{SN}$ it can be easily obtained that 
	$$ \det(J(E^*_{SN})= 0.$$
	which gives a zero eigenvalue of Jaccobian matrix $J(E^*_{SN})$.  
	Let $\zeta = \begin{pmatrix} 1 & x_2 \end{pmatrix}^T,
	\eta = \begin{pmatrix} y_1 & 1 \end{pmatrix}^T
	$ be right eigenvector and left eigenvector respectively, coresponding to the zero eigenvalue, where $$x_2=
	\frac{
		\gamma(\mu\beta-\alpha\gamma)-2\mu\beta\gamma(1-\alpha)
	}{
		\mu\alpha(\mu\beta-\alpha\gamma)
	} \text{ and } y_1=
	\frac{
		\alpha\gamma(\mu\beta-\gamma)
	}{
		\mu\beta(\alpha-1)
	}.$$
	The system \ref{4.2} then experiences a saddle-node bifurcation at 
	$\beta = \beta_{SN}$ if the following transversality and nondegeneracy
	conditions hold at $\beta = \beta_{SN}$:
	\begin{align*}
		\eta^{T} F_{\beta}\left(E^{*}_{SN};\, \beta= \beta_{SN}\right)
		&=
		\frac{
			\gamma^2(1-\alpha)^2(\mu\beta-\gamma)
		}{
			2(\mu\beta-\alpha\gamma)^3
		}
		\neq 0,
		\\
		\eta^{T} D^{2}F\left(E^{*}_{SN};\, \beta = \beta_{SN}\right)(\zeta,\zeta)
		&=
		\frac{
			2\gamma^2(\mu\beta-\gamma)
		}{
			\mu\beta(\alpha-1)(\mu\beta-\alpha\gamma)^2
		}
		\\
		&\quad \times
		\left[
		2\mu^2\beta^2(2\alpha-1)
		-\mu\beta\gamma(5\alpha-2\alpha^2-2)
		\right.
		\\
		&\qquad \left.
		+\alpha\gamma^2(1-\alpha)
		+\mu\beta^2(\alpha-1)^2
		\right]
		\neq 0.
	\end{align*}
	\begin{theorem}\label{theorem4.8}
		System \ref{4.2} undergoes a saddle-node bifurcation at the positive equilibrium point with respect to bifurcation parameter $\beta$ at $\beta= \beta_{SN}=
		\frac{\alpha\gamma}{\mu}
		+\frac{\gamma^2(1-\alpha)^2}{4\mu^2}$ .  
	\end{theorem}
\subsection{Hopf bifurcation}
Since $\det(J(E^*_1)) > 0$, the Jacobian matrix $J(E^*_1)$ has a pair of purely imaginary eigenvalues at $\beta = \beta_{H}$ if 
\begin{equation}
	\operatorname{Tr}\big(J(E^*_1)\big)\Big|_{\beta = \beta_{H}} = 0. \label{4.8}
\end{equation}
From \eqref{4.8}, the trace condition yields:
\begin{equation}
	\left[-2 \beta {u^*_1}^2 + \left( 2 \beta +\alpha\gamma-\frac{\gamma}{\mu}\right) {u^*_1} -\alpha \gamma \right]_{\beta=\beta_{H}}=0.
\end{equation}

Furthermore, the system undergoes a Poincaré--Andronov--Hopf bifurcation at $\beta = \beta_{H}$ because the transversality condition is satisfied:
\begin{equation}
	\left.\frac{d}{d\beta}\Big(\operatorname{Tr}(J(E^*_1))\Big)\right|_{\beta=\beta_{H}} = \left[ 2u^*_1(1-u^*_1) + \left(2\beta(1-2u^*_1) + \alpha\gamma - \frac{\gamma}{\mu}\right)\frac{du^*_1}{d\beta} \right]_{\beta=\beta_H} \neq 0.
\end{equation}
Hence, a limit cycle bifurcates from the equilibrium $E^*_1$ as $\beta$ passes through $\beta_{H}$.
	\subsection{Turing Instability}
	
Turing instability arises when a steady state that is locally asymptotically stable for the non-spatial ODE system becomes unstable upon introducing diffusion and taxis terms. When spatial factors are combined \eqref{4.2}, we get following system
	\begin{equation}
		\begin{aligned}
			\frac{\partial u}{\partial t} &= d_1 \Delta u + u(1-u)(1 + \alpha v + \beta u^2) - uv, \\
			\frac{\partial v}{\partial t} &= d_2 \Delta v - \nabla \cdot (\sigma(v)\nabla u) + \gamma uv - \mu(1 + \alpha v + \beta u^2)v.
		\end{aligned}
		\label{63}
	\end{equation}
	
	Following \cite{Ardizzone2013TuringPI,tripathi2018interaction}, we analyze the temporal evolution of small spatially non-uniform perturbations about the homogeneous state $(u^*, v^*)$ by expanding
	\begin{equation}
		\begin{pmatrix} u \\ v \end{pmatrix} = \begin{pmatrix} u^* \\ v^* \end{pmatrix} + \varepsilon \begin{pmatrix} u_k \\ v_k \end{pmatrix} e^{\lambda t + i \mathbf{k} \cdot \mathbf{r}} + \text{c.c.} + \mathcal{O}(\varepsilon^2), \label{64}
	\end{equation}
	where $\lambda$ denotes the temporal growth rate, $i = \sqrt{-1}$ is the imaginary unit, $\mathbf{r} = (x,y)$ represents the spatial coordinate vector in $\mathbb{R}^2$, and $\mathbf{k}$ denotes the spatial wave vector with magnitude $|\mathbf{k}| = k$. The term $\text{c.c.}$ indicates the complex conjugate.
	
	Linearizing \eqref{63} via expansion \eqref{64} leads to the dispersion relation determined by $\det A = 0$, where
	\begin{equation}
		A = \begin{pmatrix}
			a_{11} - d_1 k^2 - \lambda & a_{12} \\
			a_{21} + v^* \sigma(v^*) k^2 & a_{22} - d_2 k^2 - \lambda
		\end{pmatrix},
	\end{equation}
	with the entry parameters $a_{11}, a_{12}, a_{21}, a_{22}$ defined in \eqref{59}.
	
	Consequently, the growth eigenvalues $\lambda_k$ satisfy
	\begin{equation}
		\lambda_k = \frac{\operatorname{tr}_k \pm \sqrt{(\operatorname{tr}_k)^2 - 4\Delta_k}}{2}.
	\end{equation}
	where
	\begin{equation}\label{4.11}
		\begin{aligned}
			\mathrm{tr}_k &= a_{11} + a_{22} - k^2(d_1 + d_2) = \mathrm{tr} J - k^2(d_1 + d_2),\\
			\Delta_k &= a_{11}a_{22} - a_{12}a_{21} - k^2(a_{11}d_2 + a_{22}d_1+v^*\sigma(v^*)a_{12}) + k^4 d_1 d_2 \\
			&= \det J - k^2(a_{11}d_2 + a_{22}d_1+v^*\sigma(v^*)a_{12}) + k^4 d_1 d_2.
		\end{aligned}
	\end{equation}
	\begin{figure}[ht]
		\centering
		\begin{subfigure}{0.60\textwidth}
			\centering
			\includegraphics[width=\linewidth]{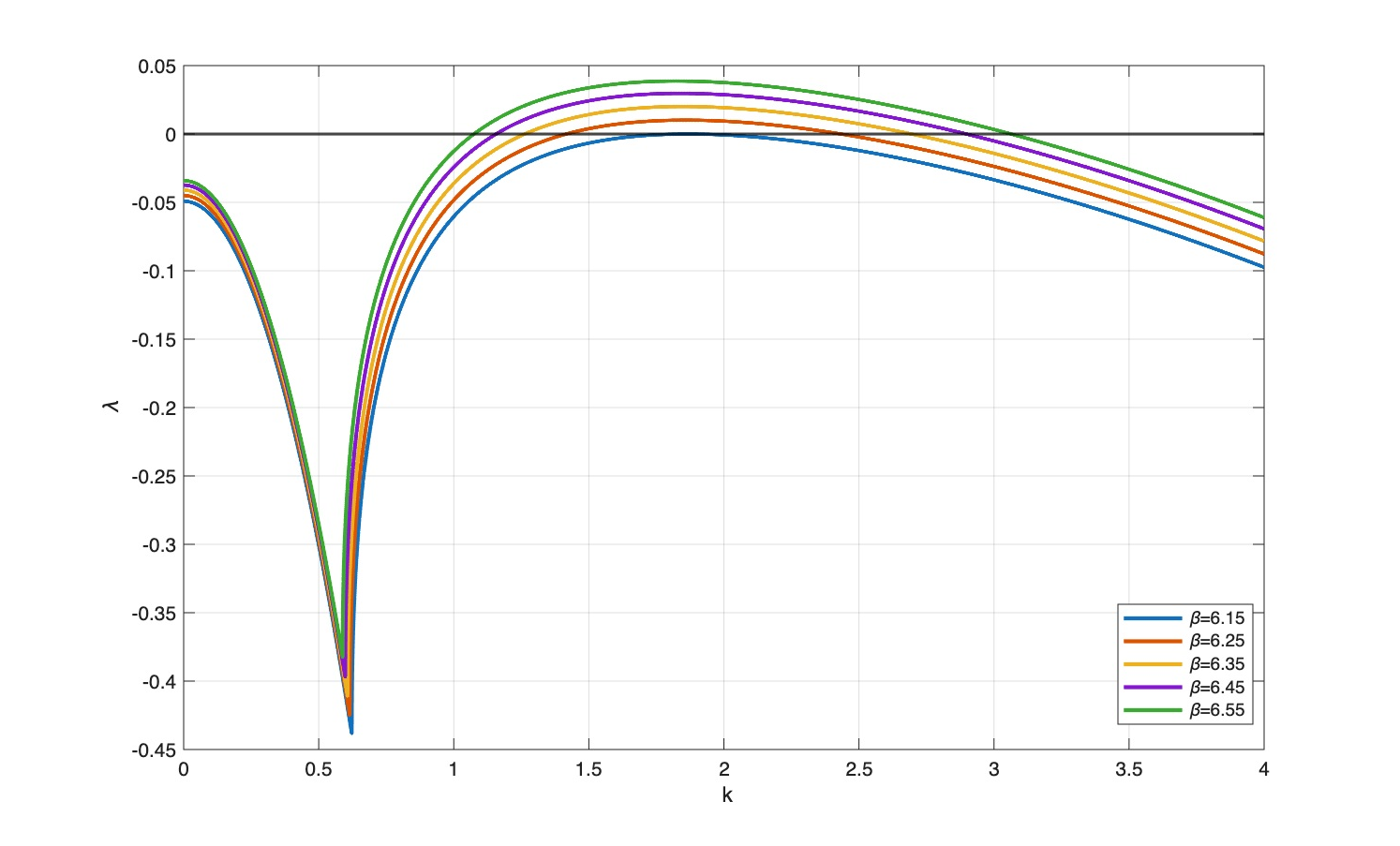}
			\caption{}
			\label{}
		\end{subfigure}
		\hfill
		\begin{subfigure}{0.34\textwidth}
			\centering
			\includegraphics[width=\linewidth]{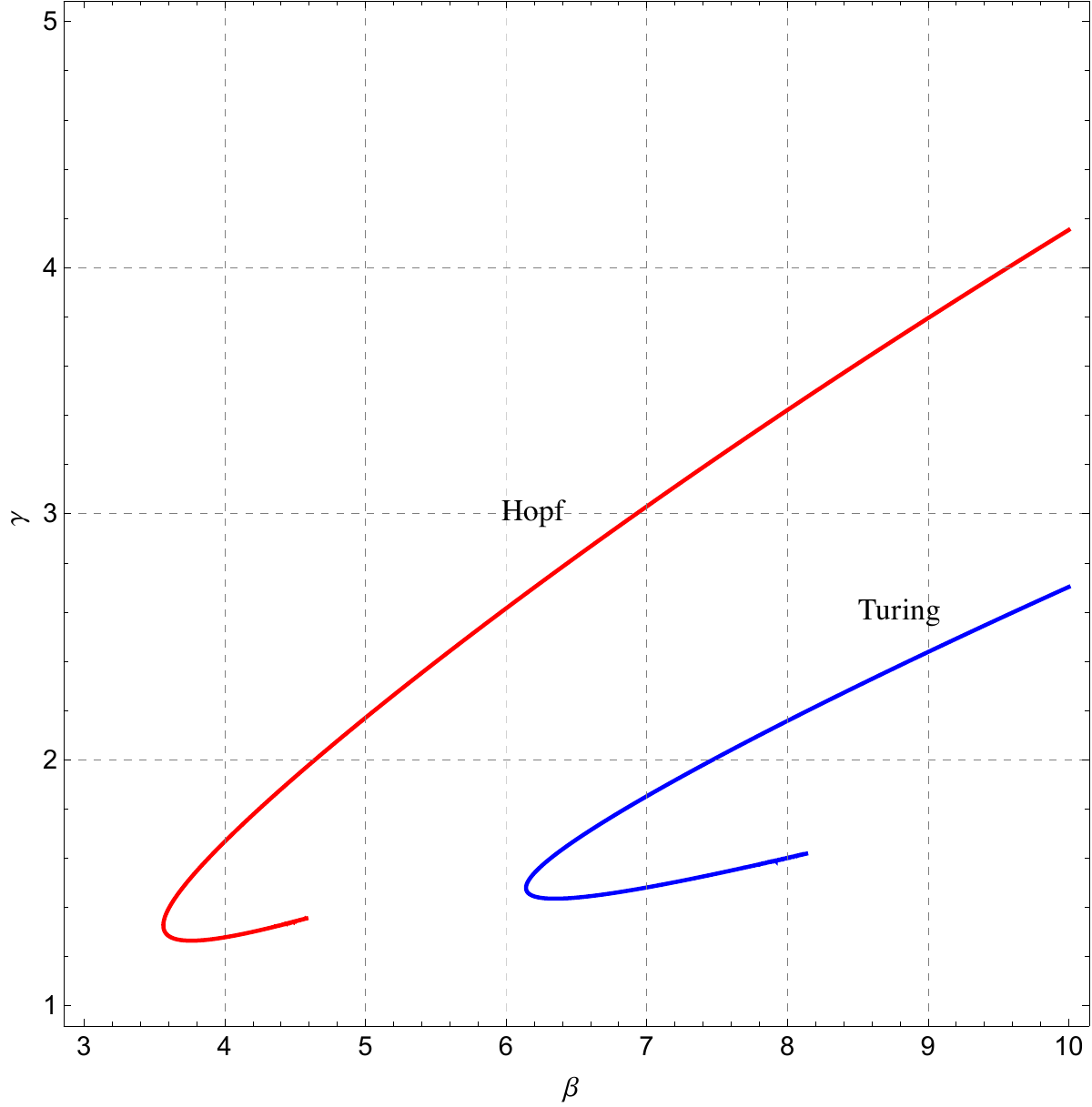}
			\caption{}
			\label{}
		\end{subfigure}
	\caption{(a) Dispersion curves of system \eqref{2.3} for different values of $\beta$. Other parametric values are fixed at $
		\alpha=0.5,\gamma=1.5, \mu=0.2,
		v_m=5, d_1=0.01, d_2=2, \chi=0.01.
		$ while $\beta=6.15,6.25,6.35,6.45,$ and $6.55$. Positive values of $\lambda(k)$ correspond to unstable spatial modes and indicate the onset of diffusion-driven instability. (b) Bifurcation diagram of system \eqref{2.3} in the $(\beta,\gamma)$ parameter plane. The red and blue curves denote the Hopf and Turing bifurcation boundaries, respectively, separating regions of temporal oscillations and diffusion-driven pattern formation.}
	\end{figure}
	The system undergoes a Hopf bifurcation when the parameter 
	$\beta=\beta_H$ satisfies condition \ref{4.8}, resulting in the emergence of temporal oscillations around the positive equilibrium. In contrast, a Turing bifurcation occurs when the characteristic roots satisfy $
	\operatorname{Re}(\lambda_k)=0, \ \operatorname{Im}(\lambda_k)=0,$
	for some nonzero wave number $k=k_T\neq 0$, where
	\[
	k_T^2=\sqrt{\frac{J}{d_1d_2}}.
	\]
	The corresponding critical value of the Turing bifurcation parameter, denoted by $\beta_T$, can be obtained from the above bifurcation conditions. Since its explicit analytical expression is exceedingly lengthy, it is omitted here for brevity. At the Turing instability threshold, the spatially homogeneous steady state loses stability solely due to diffusion effects, giving rise to a diffusion-driven instability. Consequently, the spatial symmetry of the system is broken and stationary heterogeneous patterns emerge. These patterns are temporally stationary but spatially periodic, with the characteristic wavelength $	\lambda_T=\frac{2\pi}{k_T}.$
	The wavelength $\lambda_T$ determines the dominant spatial scale of the pattern generated through the Turing instability mechanism.
	
Notice that $a_{22}=-\mu\alpha v^*\leq0$, and since $u^*>1-\dfrac{1}{\alpha}$, we have $
a_{12}=\alpha u^*(1-u^*)-u^*<0.
$
Moreover, if
$
\alpha\geq \dfrac{2\mu\beta}{\gamma},
$
then $a_{11}\leq0$. Therefore, $
a_{11}\leq0,\quad a_{12}<0, \quad a_{22}\leq0,$
implying that neither species exhibits local self-activation. Consequently, the activator--inhibitor structure necessary for diffusion-driven instability is absent. Ecologically, the condition $\alpha\geq \frac{2\mu\beta}{\gamma}$ indicates that predator interference exceeds a critical threshold, causing predators to interfere so strongly with one another that their ability to aggregate efficiently in prey-rich regions is substantially reduced. As a result, the positive feedback mechanism required for local activation is suppressed, while the negative interaction $a_{12}<0$ further stabilizes the coexistence equilibrium. Therefore, spatial perturbations cannot be amplified, diffusion-driven instability is precluded, and no stationary Turing patterns can emerge.
	
When $a_{11}>0$, the prey population provides the local activation required for Turing instability, while $a_{12}<0$ represents the inhibitory effect of predators on prey. For relatively small prey-taxis sensitivity, this stabilizing feedback is weaker than the diffusion-driven activation mechanism, allowing spatial perturbations to grow and stationary Turing patterns to emerge. However, as the prey-taxis sensitivity increases, predators move more efficiently toward prey-rich regions, enhancing predation pressure and suppressing prey aggregation. Consequently, the stabilizing effect of prey-taxis gradually dominates the diffusion-driven destabilization, damping spatial heterogeneity and eventually restoring the spatially homogeneous steady state. Thus, Turing patterns may occur for low prey-taxis sensitivity but disappear when the taxis effect becomes sufficiently strong (refer  Fig. \ref{fig9}).
	
	\subsection{Global Stability of non negative steady states of spatial model}
	In this subsection we shall study the global stability of nonnegative steady states of \ref{2.2}. Since all the equilibrium points of the system \ref{4.2} are solutions of \ref{2.3}, so these are nonnegative constant steady states of the system \ref{2.2}. Following theorems will give the condition for global stability of non negative constant steady states.
	\begin{theorem}
	 Steady state $E_1=(1,0)$ is globally asymptotically stable whenever $\mu\ge\gamma $. 
	\end{theorem}
	\begin{proof}
		Consider a positive solution $
		(u(x,t),v(x,t))
		\in
		C^{2+\theta,\,1+\theta/2}
		(\Omega\times(0,\infty))
		$
		to the system \ref{2.2}. Let define the Lyapunov functional
		\[
		E(t)
		=
		\int_{\Omega}
		\left(
		\left(
		u-1-\ln u
		\right) + \frac{1}{\gamma} v 
		\right)\,dx,
		\]
		Then
		\[
		\frac{dE}{dt}
		=
		\int_{\Omega}
		\left[
		\left(1-\frac{1}{u}
		\right)u_{t} +\frac{1}{\gamma} v_{t}
		\right]dx.
		\]
		
		Integrating by parts over $\Omega$ and applying the boundary condition $\left.\frac{\partial u}{\partial \nu}\right|_{\partial\Omega} = 0$, we get
		\begin{align*}
			\frac{dE}{dt}
			=&
			-
			\int_{\Omega}
			\frac{d_{1}}{u^{2}}
			|\nabla u|^{2}\,dx
			+
			\int_{\Omega}
			(u-1)
			\left(
			1-u-\frac{v}{1+\alpha v+ \beta u^2}
			\right)dx +
			\int_{\Omega}
			\left(
			\frac{uv}{1+\alpha v+ \beta u^2} - \frac{\mu}{\gamma} v
			\right)dx
			,\\
			=&
			-
			\int_{\Omega}
			\frac{d_{1}}{u^{2}}
			|\nabla u|^{2}\,dx
			-
			\int_{\Omega}
			\left(1-u\right)^2dx
			+
			\int_{\Omega}
			v
			\left(
			\frac{1}{1+\alpha v+\beta u^2}
			- \frac{\mu}{\gamma}
			\right)dx,\\
			\le & -
			\int_{\Omega}
			\frac{d_{1}}{u^{2}}
			|\nabla u|^{2}\,dx
			-
			\int_{\Omega}
			\left(1-u\right)^2dx
			+
			\int_{\Omega}
			v
			\left(
			1
			- \frac{\mu}{\gamma}
			\right)dx,
		\end{align*}
		
		Therefore,
		$\frac{dE}{dt}\le 0$, if $\mu \ge \gamma $
		
		Moreover, the equality
		
		$\frac{dE}{dt}=0$
		holds if and only if
		$(u,v)=(1,0).$
		This completes the proof.
	\end{proof}
	\begin{theorem}
		If $ \frac{(1+u^*)^2}{4} -{u^*}^2  + \frac{m}{\alpha\gamma}
		\left(
		\sqrt{\frac{\gamma u^{*}}{m}}-1
		\right)^2 \leq 0$ and $\chi= \min \{2 \gamma d_1 u^*, \frac{2d_2}{v^*} \}$, then $(u^*,v^*)$ is globally asymptotically stable.      
	\end{theorem}
	\begin{proof}
		Consider a positive solution $
		(u(x,t),v(x,t))
		\in
		C^{2+\theta,\,1+\theta/2}
		(\Omega\times(0,\infty))
		$
		to the system \ref{2.2}. 
		Let, the Lyapunov functional
		\[
		\mathcal{V}(t)
		=
		\int_{\Omega}
		\left[
		\left(
		u-u^*-u^*\ln\frac{u}{u^*}
		\right)
		+
		\frac{1}{\gamma}\left(
		v-v^*-v\ln\frac{v}{v^*}
		\right)
		\right]dx.
		\]
		Then
		\[
		\frac{d\mathcal{V}}{dt}
		=
		\int_{\Omega}
		\left[
		\left(
		1-\frac{u^*}{u}
		\right)u_t
		+
		\frac{1}{\gamma}\left(
		1-\frac{v^*}{v}
		\right)v_t
		\right]dx.
		\]
		Integrating by parts over $\Omega$ and applying the boundary condition $\left.\frac{\partial u}{\partial \nu}\right|_{\partial\Omega} = 0$, we get
		\begin{align*}
			\frac{d\mathcal{V}}{dt}
			=&
			-\int_{\Omega}
			\left[
			\frac{d_1 u^*}{u^2}|\nabla u|^2
			+
			\frac{d_2 v^*}{\gamma v^2}|\nabla v|^2
			\right]dx
			+ \int_{\Omega}
			\frac{\sigma(v) v^*}{v}
			\nabla u\cdot \nabla v\,dx\\
			& + \int_{\Omega}
			(u-u^*)
			\left(
			(1-u) -\frac{v}{1+\alpha v +\beta u^2}
			\right)dx
			+ \int_{\Omega}
			\frac{1}{\gamma}
			(v-u^*)
			\left(
			\frac{\gamma u}{1+\alpha v +\beta u^2} -\mu
			\right)dx
			\\
			= & -\int_{\Omega}
			\left[
			\frac{d_1 u^*}{u^2}|\nabla u|^2 +
			\frac{d_2 v^*}{\gamma v^2}|\nabla v|^2
			\right]dx
			+ \int_{\Omega}
			\frac{\sigma(v) v^*}{v}
			\nabla u\cdot \nabla v\,dx
			\\
			&+ \int_{\Omega}
			\left[ -u^2 +(1+u^*)u -{u^*}^2 - \frac{v^* u}{1+\alpha v +\beta u^2} + \left(\frac{u^*v}{1+\alpha v+\beta u^2}-\frac{\mu v}{\gamma}\right)
			\right]dx\\
			\leq & 
			-\int_{\Omega}
			\left[
			\frac{d_1 u^*}{u^2}|\nabla u|^2 +
			\frac{d_2 v^*}{\gamma v^2}|\nabla v|^2
			\right]dx
			+ \int_{\Omega}
			\frac{\sigma(v) v^*}{v}
			\nabla u\cdot \nabla v\,dx
			\\
			&+ \int_{\Omega}
			\left[ -u^2 +(1+u^*)u -{u^*}^2  + \left(\frac{u^*v}{1+\alpha v} -\frac{\mu v}{\gamma}\right)
			\right]dx
			\\
			\leq &
			\left(
			d_{1}u^* -\frac{\chi}{2\gamma}
			\right)
			\int_{\Omega}
			|\nabla u|^{2}\,dx
			-\frac{v^*}{\gamma}
			\left(d_2 -\frac{\chi v^*}{2}
			\right)
			\int_{\Omega}
			\frac{1}{v^2}|\nabla v|^{2}\,dx\\
			&+ \int_{\Omega}
			\left[ -u^2 +(1+u^*)u -{u^*}^2  + \left(\frac{u^*v}{1+\alpha v} -\frac{\mu v}{\gamma}\right)
			\right]dx
		\end{align*}
		Since maximum of $-u^2 +(1+u^*)u$  is $\frac{(1+u^*)^2}{4}$ and 
		maximum of $\left(\frac{u^*v}{1+\alpha v} -\frac{\mu v}{\gamma}\right)$ is $\frac{m}{\alpha\gamma}
		\left(
		\sqrt{\frac{\gamma u^{*}}{m}}-1
		\right)^2$, so
		\begin{align*}
			\frac{d\mathcal{V}}{dt} \leq &
			\left(
			d_{1}u^* -\frac{\chi}{2\gamma}
			\right)
			\int_{\Omega}
			|\nabla u|^{2}\,dx
			-\frac{v^*}{\gamma}
			\left(d_2 -\frac{\chi v^*}{2}
			\right)
			\int_{\Omega}
			\frac{1}{v^2}|\nabla v|^{2}\,dx\\
			&+ \int_{\Omega}
			\left[ \frac{(1+u^*)^2}{4} -{u^*}^2  + \frac{m}{\alpha\gamma}
			\left(
			\sqrt{\frac{\gamma u^{*}}{m}}-1
			\right)^2
			\right]dx.
		\end{align*}
		Thus, assuming $\chi = \min \{2\gamma d_1 u^*, \frac{2d_2}{v^*}\}$ and 
		$$\frac{(1+u^*)^2}{4} - {u^*}^2 + \frac{m}{\alpha\gamma} \left(\sqrt{\frac{\gamma u^*}{m}}-1\right)^2 \leq 0,$$ 
		it follows that $\frac{dE}{dt} \leq 0$, with equality holding if and only if $(u,v) = (u^*, v^*)$, thereby completing the proof.
	\end{proof}
	\section{Existence of Non-constant steady state solution}
	This section establishes sufficient conditions for the existence of spatially non-constant positive steady states to system \eqref{2.6}. Our main tool is the fixed point index theory on positive cones. Since the general framework—including property $\gamma$ and the evaluation of topological indices—is standard, we omit the detailed definitions and refer the interested reader to Li et al.~\cite{li2014steady} for a comprehensive treatment.
	
	We first establish a priori estimates for positive solutions to system \eqref{2.6}.
	\begin{theorem}
		Every positive solution $(u,v)$ of (\ref{2.6}) satisfies
		\[
		u(x) \leq 1,
		\text{ and }  v(x)\leq
		\max \left\{
		\frac{\gamma}{4\mu},\;
		v_m
		\right\}
		\quad \text{in } \overline{\Omega}.
		\]\label{theorem5.2}
	\end{theorem}
	\begin{proof}
		Applying the governing equation for $u$ in system \eqref{2.6}, we obtain
		 \begin{equation}
			\displaystyle 
			-d_1 \Delta u = u( 1-u) - \frac{uv}{1+\alpha v+\beta u^2} \leq u(1-u)
			\label{5.1}
		\end{equation}
	Let $x_0 \in \overline{\Omega}$ denote a point where $u$ attains its maximum, so that $u(x_0) \ge u(x)$ for all $x \in \overline{\Omega}$. Applying the maximum principle yields $-d_1 \Delta u(x_0) \ge 0$, which, via \eqref{5.1}, implies
		$ u(x_0)(1-u(x_0)\geq0 \implies u(x_0)\leq1 \implies  u(x)\leq1 \ \forall x \in \overline{\Omega}.$
		For $v \geq v_m$, and taking into account that $u \leq 1$, we have
		\[
		- \Delta (\gamma d_1 u + d_2 v)= \gamma u(1-u)- \mu v 
		\leq \frac{\gamma}{4}-\mu v.
		\]
		Applying the maximum principle , we obtain
		$0 \leq\frac{\gamma}{4}-\mu v $ in $\overline{\Omega}$
		Hence, if $v \geq v_m$, it follows that
		\[
		v(x) \leq \frac{\gamma}{4\mu},
		\]
	and thus, in all cases, we obtain
		$$v(x)\leq
		\max \left\{
		\frac{\gamma}{4\mu},\;
		v_m
		\right\}.$$
	\end{proof}
	\textbf{Notation:} 
	\begin{enumerate}
		\item[\rm (I)] Consider the Banach product space $E = C_{\nu}^{1}(\overline{\Omega})\times C_{\nu}^{1}(\overline{\Omega})$, where the function space with Neumann boundary conditions is defined by
	\[
	C_{\nu}^{1}(\overline{\Omega}) = \left\{ f \in C^{1}(\overline{\Omega}) \;\middle|\; \frac{\partial f}{\partial \nu} = 0 \text{ on } \partial\Omega \right\}.
	\]
		
		\item[\rm (II)] Let $\mathcal{N}= \mathcal{N}_u \times \mathcal{N}_v \subset E$, where the component sets are given by
		\[
		\begin{aligned}
			\mathcal{N}_u &= \left\{f \in C_{\nu}^{1}(\overline{\Omega}) \;\middle|\; f(x) < 2 \text{ for all } x \in \overline{\Omega} \right\}, \\[6pt]
			\mathcal{N}_v &= \left\{ f \in C_{\nu}^{1}(\overline{\Omega}) \;\middle|\; f(x) < \frac{\gamma}{4\mu} + 1 \text{ for all } x \in \overline{\Omega} \right\}.
		\end{aligned}
		\]
		
		\item[\rm (III)] Introduce the positive cone $\mathcal{W} = \mathcal{Q} \times \mathcal{Q}$, where $\mathcal{Q}$ represents the non-negative subcone
		\[
		\mathcal{Q} = \left\{ f \in C_{\nu}^{1}(\overline{\Omega}) \;\middle| \; f(x) \ge 0 \text{ in } \overline{\Omega} \right\}.
		\]
		
		\item[\rm (IV)] Set $\mathcal{N}' = \mathcal{N} \cap \mathcal{W} $.
	\end{enumerate}
	As established in Section 3, system \eqref{2.3} possesses a unique classical solution $(u, v) \in C^{2+\theta} \times C^{2+\theta}$ with $\theta \in (0,1)$. By virtue of Theorem \ref{theorem5.2}, standard elliptic regularity estimates, and Sobolev embedding theorems under the smoothness assumption $\partial\Omega \in C^{2+\theta}$, any solution pair $(u, v)$ to the steady-state system \eqref{2.6} resides in $C^2(\overline{\Omega}) \times C^2(\overline{\Omega})$ \cite{peng2009non,gilbarg1998elliptic}. 
	
	Consequently, a uniform bound $C_1 > 0$ exists such that $\|\nabla u\| \le C_1$ and $\|\nabla v\| \le C_1$. Combining the $u$-equation of system \eqref{2.6} with Theorem \ref{theorem5.2} yields $\|\Delta u\| \le C_1$. Hence, one can choose a sufficiently large positive constant $C_0$ ensuring that the nonlinear terms $u(1 - u) - \dfrac{uv}{1 + \alpha v + \beta u^2} + C_0u $ and $-\chi\left(1 - \dfrac{v}{v_m}\right)\left(1 - \dfrac{3u}{v_m}\right) \nabla u \cdot \nabla v - \eta(v)\Delta u - \mu + \dfrac{\gamma uv}{1 + \alpha v + \beta u^2} + C_0v $
	are strictly monotonically increasing with respect to $u$ and $v$, respectively.
	
	We now construct a compact operator $\mathcal{A} : C^2(\overline{\Omega}) \oplus C^2(\overline{\Omega}) \to C^1(\overline{\Omega}) \oplus C^1(\overline{\Omega})$ defined by
	\begin{align*} 
		\mathcal{A}(u,v)=
		\begin{pmatrix}
			(-d_1\Delta + C_0)^{-1}
			\left(
			u(1-u)
			-\dfrac{uv}{1+\alpha v+\beta u^2}
		+C_0u	\right)
			\\[3mm]
			(-d_2\Delta + C_0)^{-1}
			\left(
			-\chi
			\left(1-\dfrac{v}{v_m}\right)
			\left(1-\dfrac{3v}{v_m}\right)\nabla u \cdot \nabla v 
			-\eta(v)\Delta u - \mu v + \frac{\gamma uv}{1+\alpha v +\beta u^2} 
		+C_0v	\right)
		\end{pmatrix}.
	\end{align*}
	Using approach introduced in \cite{ko2009qualitative}, we compute the index of fixed points for $\mathcal{A}$ on Int$\mathcal{N}'$
	relative to $\mathcal{W}$.
	
	\begin{lemma}
		\label{lemma5.3}
		$\operatorname{index}_{\mathcal{W}}(\mathcal{A},\operatorname{Int} \mathcal{N}') = 1$.
	\end{lemma}
	\begin{proof}
		To prove this Lemma, we define a homotopy invariance  $\mathcal{A}_{\theta}: C^{2}(\overline{\Omega})\oplus C^{2}(\overline{\Omega})\to C^{1}(\overline{\Omega})\oplus C^{1}(\overline{\Omega})$  for  $\theta \in (0,1)$ as as
		\begin{align*}
			\mathcal{A}_{\theta}(u,v)=
			\begin{pmatrix}
				(-d_{1}\Delta+C_0)^{-1}\bigl[ u(1-u) + \theta \bigl(-\frac{uv}{1+\alpha v +\beta u^2 }\bigr) +C_0u \bigr] \\[4mm]
				(-d_{2}\Delta+C_0)^{-1}\Bigl[ \theta\Bigl( - \nabla \cdot (v \sigma(v)\nabla u) + \frac{\gamma uv}{1+\alpha v+\beta u^2}\Bigr) -\mu v + C_0v\Bigr]
			\end{pmatrix}.
		\end{align*}
		Applying a similar reasoning to that in the proof of Theorem \ref{theorem5.2}, one can show that every positive fixed point $(u,v)$ of $\mathcal{A}_{\theta}$ satisfies the pointwise bound for each $\theta \in [0,1]$
		\[
		(u(x),v(x)) \le \left(1, \max\left\{\frac{\gamma}{4\mu}, u_{m}\right\}\right) \quad \text{in } \overline{\Omega}.
		\]
		Consequently, all fixed points of $\mathcal{A}_{\theta}$ are strictly interior to $\mathcal{N}'$, ensuring that the topological index $\operatorname{index}_{\mathcal{W}}(\mathcal{A}_{\theta}, \operatorname{Int} \mathcal{N}')$ is well-defined relative to the cone $\mathcal{W}$. Applying the homotopy invariance property of the fixed point index, we deduce
		\[
		\operatorname{index}_{\mathcal{W}}(\mathcal{A}_{1},\operatorname{Int} \mathcal{N}') = \operatorname{index}_{\mathcal{W}}(\mathcal{A}_{0},\operatorname{Int} \mathcal{N}') = \operatorname{index}_{\mathcal{Q}}(\mathcal{H}_{u},\operatorname{Int} \mathcal{N}_{u})\,\operatorname{index}_{\mathcal{Q}}(\mathcal{H}_{v},\operatorname{Int} \mathcal{N}_{v}),
		\]
		where the decoupled component maps $\mathcal{H}_u$ and $\mathcal{H}_v$ are defined by
		\begin{align*}
			\mathcal{H}_{u}(u) &= (-d_{1}\Delta+C_0)^{-1}\left[(C_0 + 1 - u)u\right], \\
			\mathcal{H}_{v}(v) &= (-d_{2}\Delta+C_0)^{-1}\left[(C_0-\mu)v\right].
		\end{align*}
		
		We now establish that
		\[
		\operatorname{index}_{\mathcal{Q}}(\mathcal{H}_{u},\operatorname{Int} \mathcal{N}_{u}) = \operatorname{index}_{\mathcal{Q}}(\mathcal{H}_{v},\operatorname{Int} \mathcal{N}_{v}) = 1.
		\]
		To this end, construct the family of homotopies
		\[
		\mathcal{H}_{u,\theta}(u) = (-d_{1}\Delta+C_0)^{-1}\left[\left(C_0+ \theta (1-u)\right)u\right]
		\quad \text{and} \quad
		\mathcal{H}_{v,\theta}(v) = (-d_{2}\Delta+C_0)^{-1}\left[(C_0-\theta \mu)v\right].
		\]
		By homotopy invariance and localized property of the index at the origin, we have
		\[
		\operatorname{index}_{\mathcal{Q}}(\mathcal{H}_{u},\operatorname{Int} \mathcal{N}_{u}) = \operatorname{index}_{\mathcal{Q}}(\mathcal{H}_{u,1},\operatorname{Int} \mathcal{N}_{u}) = \operatorname{index}_{\mathcal{Q}}(\mathcal{H}_{u,0},\operatorname{Int} \mathcal{N}_{u}) = \operatorname{index}_{\mathcal{Q}}(\mathcal{H}_{u,0},0)
		\]
		and
		\[
		\operatorname{index}_{\mathcal{Q}}(\mathcal{H}_{v},\operatorname{Int} \mathcal{N}_{v}) = \operatorname{index}_{\mathcal{Q}}(\mathcal{H}_{v,1},\operatorname{Int} \mathcal{N}_{v}) = \operatorname{index}_{\mathcal{Q}}(\mathcal{H}_{v,0},\operatorname{Int} \mathcal{N}_{v}) = \operatorname{index}_{\mathcal{Q}}(\mathcal{H}_{v,0},0).
		\]
		
		Recalling that the principal eigenvalue of the Laplacian $-\Delta$ subject to Neumann boundary conditions is zero, the spectral radii of the linear operators $\mathcal{H}_{u,0}$ and $\mathcal{H}_{v,0}$ evaluate to
		\[
		r(\mathcal{H}_{u,0}) = r(\mathcal{H}_{v,0}) = 1.
		\]
		An application of Lemma 3.1 in \cite{amann1976fixed} directly yields
		\[
		\operatorname{index}_{\mathcal{Q}}(\mathcal{H}_{u},\operatorname{Int} \mathcal{N}_{u}) = \operatorname{index}_{\mathcal{Q}}(\mathcal{H}_{v},\operatorname{Int} \mathcal{N}_{v}) = 1,
		\]
		which completes the argument.
	\end{proof}
	\begin{lemma}
		\label{}
		\(\operatorname{index}_{\mathcal{W}}(\mathcal{A}, (0,0)) = 0\).
	\end{lemma}
	
	\begin{proof}
		A direct computation shows that \(\overline{\mathcal{W}}_{(0,0)} = \mathcal{W}\), \(\mathcal{S}_{(0,0)} = \{(0,0)\}\) and
		\[
		\mathcal{A}'(0,0) = 
		\begin{pmatrix}
			(-d_1\Delta + C_0)^{-1} (C_0 + 1) &0\\[2mm]
			0&(-d_2\Delta + C_0)^{-1} (C_0- \mu)
		\end{pmatrix}.
		\]
		Assume that \(\mathcal{A}'(0,0)(\phi,\psi)^{\mathrm{T}} = (\phi,\psi)^{\mathrm{T}}\) for some \((\phi,\psi)^{\mathrm{T}}\in \mathcal{W}\). Then
		\begin{equation}
		\begin{cases}
			-d_1\Delta \phi = \phi & \text{in } \Omega,\\[1mm]
			-d_2\Delta \psi = -\mu \psi & \text{in } \Omega,\\[1mm]
			\displaystyle\frac{\partial\phi}{\partial\nu} = \frac{\partial\psi}{\partial\nu} = 0 & \text{on } \partial\Omega.
		\end{cases}\label{5.2}
	\end{equation}
		From the first equation  we easily obtain \(\phi \equiv 0\) in \(\Omega\). Since \(\psi \in Q\) satisfies \(\int_\Omega \psi \,dx = 0\), it must attain a non‑positive minimum in \(\Omega\); applying the strong maximum principle and Hopf's lemma yields \(\psi \equiv 0\). Hence \(I - \mathcal{A}'(0,0)\) is invertible on \(\overline{\mathcal{W}}_{(0,0)}\). Now choose \((\phi,\psi) \equiv (1,0) \in \overline{\mathcal{W}}_{(0,0)}\setminus \mathcal{S}_{(0,0)}\) and \(t = \frac{C_0}{1+C_0} \in (0,1)\). A simple verification gives
		\[
		(\phi,\psi)^{\mathrm{T}} - t\mathcal{A}'(0,0)(\phi,\psi)^{\mathrm{T}} = (0,0)^{\mathrm{T}} \in \mathcal{S}_{(0,0)},
		\]
		which shows that \(\mathcal{A}'(0,0)\) possesses property \(\gamma\). Consequently, Lemma 3.1 in \cite{amann1976fixed} implies the desired index value.
	\end{proof}
	
	\begin{lemma}
		\label{lemma5.5}
		\(\operatorname{index}_{\mathcal{W}}(\mathcal{A}, (1,0)) = 0\).
	\end{lemma}
	
	\begin{proof}
		Observe that \(\overline{\mathcal{W}}_{(1,0)} = \mathcal{Q} \oplus C_{\nu}^{1}(\overline{\Omega})\) and \(\mathcal{S}_{(1,0)} = \{0\} \oplus C_{\nu}^{1}(\overline{\Omega})\). The Fréchet derivative at \((1,0)\) is
		\[
		\mathcal{A}'(1,0)(\phi,\psi)^{\mathrm{T}} 
		 = \begin{pmatrix} 
			(-d_1\Delta + C_0)^{-1}(-1 + C_0) & (-d_1\Delta + C_0)^{-1}\left(-\dfrac{1}{1 + \beta}\right) \\[8pt] 
			0 & (-d_2\Delta + C_0)^{-1}\left(-\mu + \dfrac{\gamma}{1 + \beta} + C_0\right) 
		\end{pmatrix} 
		\begin{pmatrix} \phi \\ \psi \end{pmatrix}
		\]
If \(\mathcal{A}'(1,0)(\phi,\psi)^{\mathrm{T}} = (\phi,\psi)^{\mathrm{T}}\) in \(\overline{\mathcal{W}}_{(1,0)}\), then
\[
\begin{cases}
	-d_1\Delta \phi = -\phi - \dfrac{1}{1+\beta}\psi & \text{in } \Omega,\\[2mm]
	-d_2\Delta \psi = \left(-\mu + \dfrac{\gamma}{1+\beta}\right)\psi & \text{in } \Omega,\\[2mm]
	\dfrac{\partial\phi}{\partial\nu} = \dfrac{\partial\psi}{\partial\nu} = 0 & \text{on } \partial\Omega.
\end{cases}
\]
By the strong maximum principle and Hopf's lemma we deduce \(\psi \equiv 0\) in \(\Omega\) (assuming \(\mu > \dfrac{\gamma}{1+\beta}\)), and then \(\phi \equiv 0\) as well. Thus \(I - \mathcal{A}'(1,0)\) is invertible on \(\overline{\mathcal{W}}_{(1,0)}\).

To see that \(\mathcal{A}'(1,0)\) has property \(\gamma\), take \((\phi,\psi) \equiv (0,1) \in \overline{\mathcal{W}}_{(1,0)}\setminus S_{(1,0)}\) and set
\[
t = \frac{C_0}{-\mu + \dfrac{\gamma}{1+\beta} + C_0} \in (0,1).
\]
One readily checks that
\[
(\phi,\psi)^{\mathrm{T}} - t\mathcal{A}'(1,0)(\phi,\psi)^{\mathrm{T}} \in S_{(1,0)}.
\]
Hence Lemma 4.1(i) again yields \(\operatorname{index}_{W}(\mathcal{A},(1,0)) = 0\).
\end{proof}
\begin{lemma}\label{lemma5.6}
		Assume that positive equilibrium point $(u^*,v^*)$ exists. Let
		\begin{equation}
			D(\mu):= d_1d_2\mu^2+B\mu+C, \label{5.3}
		\end{equation}
		where
	 $B=d_1\alpha\mu(1-u^*)
	-d_2K_1
	+\sigma(v^*)v^*K_2$, \quad $C=\mu(1-u^*)
	\left(
	1-\frac{2\mu\beta}{\gamma}u^*\right)$ \\ 
	and $K_1 =-u^*+
	\frac{2\mu^2\beta }
	{\gamma^2}v^*$,  $K_2=\frac{-\mu}{\gamma}\left(1-\alpha(1-u^*)\right).$
	Then:
		\begin{enumerate}
			\item[(i)] If
			\begin{equation}
				\gamma >
				2\mu\beta \max\left\{
			u^*, 1-u^*
				\right\} \text{ and } B\ge0
			\end{equation}
			then
			\[
			\operatorname{index}_{\mathcal{W}}(\mathcal{A},(u^*,v^*))=1.
			\]
			
			\item[(ii)] Suppose 
				\begin{equation}
				\gamma >
				2\mu\beta \max\left\{
				u^*, 1-u^*
				\right\} ,  \quad B<0, \text{ and } B^2-4d_1d_2C\ge0
			\end{equation}
			such that the function $D(\mu)$, given by \eqref{5.3}, admits exactly two positive roots.
			\[
			\mu^- \in (\mu_{k_1^*},\mu_{k_1^*+1}),
			\qquad
			\mu^+ \in (\mu_{k_2^*},\mu_{k_2^*+1})
			\]
			for some \(1\le k_1^*\le k_2^*\). Then we have
			\begin{equation}
				\operatorname{index}_{\mathcal{W}}(\mathcal{A},(u^*,v^*))
				=
				\begin{cases}
					1,
					& \text{if }
					\displaystyle\sum_{k=k_1^*+1}^{k_2^*} m_k
					\text{ is even},
					\\[2mm]
					-1,
					& \text{if }
					\displaystyle\sum_{k=k_1^*+1}^{k_2^*} m_k
					\text{ is odd}.
				\end{cases}
			\end{equation}
			
		\end{enumerate}
	\end{lemma}
	
	\begin{proof}
		(i) First, note that $
		\mathcal{W}(u^*,v^*)=\mathcal{S}(u^*,v^*)=E,$
		and
	
		\[
		\resizebox{1\textwidth}{!}{
			$
			\mathcal{A}'(u^*,v^*)
			=
			\begin{pmatrix}
				(-d_1\Delta+C_0)^{-1} \left[C_0+K_1\right] & (-d_1\Delta+C_0)^{-1} K_2 \\[8pt]
				(-d_2\Delta+C_0)^{-1} \left[(1-u^*)(\gamma-2\mu\beta u^*)-\sigma(v^*)v^* \frac{K_1}{d_1}\right] & (-d_2\Delta+C_0)^{-1} \left[C_0-\alpha \mu(1-u^*)-\sigma(v^*)v^* \frac{K_2}{d_1}\right]
			\end{pmatrix}
			$
		}
		\]
		where $K_1 =-u^*+
		\frac{2\mu^2\beta }
		{\gamma^2}v^*$  and $K_2=\frac{-\mu}{\gamma}\left(1-\alpha(1-u^*)\right).$
		
		Consider the linearized equation $\mathcal{A}'(u^*,v^*)(\phi,\psi)^T = (\phi,\psi)^T$ in $\mathcal{W}(\bar{u},\bar{v})$. By representing $\phi$ and $\psi$ via the eigenfunction decomposition (2.6) from \cite{ko2009qualitative}, we deduce
		\[
		\begin{pmatrix}
			d_1\mu_k -K_1&
		-K_2
			\\-(1-u^*)(\gamma-2\mu\beta u^*)+\sigma(v^*)v^* \frac{K_1}{d_1}&
			d_2\mu_k +\alpha \mu(1-u^*)+\sigma(v^*)v^* \frac{K_2}{d_1}
		\end{pmatrix}
		\binom{r_{kj}}{s_{kj}}
		=0,
		\]
		where
		\[
		D(\mu_k)
		:=
		\det
	\begin{pmatrix}
		d_1\mu_k -K_1&
		-K_2
		\\-(1-u^*)(\gamma-2\mu\beta u^*)+\sigma(v^*)v^* \frac{K_1}{d_1}&
		d_2\mu_k +\alpha \mu(1-u^*)+\sigma(v^*)v^* \frac{K_2}{d_1}
	\end{pmatrix}
		\]
		\[
		=
d_1d_2\mu_k^2
			+\Bigl[d_1\alpha\mu(1-u^*)
			-d_2K_1
			+\sigma(v^*)v^*K_2\Bigr]\mu_k+
				\mu(1-u^*)
				\left(
				1-\frac{2\mu\beta}{\gamma}u^*
				\right).	\]
		Let $B = d_1\alpha\mu(1-u^*) - d_2 K_1 + \sigma(v^*) v^* K_2$ and $C = \mu(1-u^*) \left(1 - \frac{2\mu\beta}{\gamma}u^*\right)$. Under the conditions $B > 0$ and $B^2 - 4 d_1 d_2 C < 0$, it follows that $r_{kj} = 0$ and $s_{kj} = 0$ for all $k \ge 0$ and $1 \le j \le m_k$, which implies that $(\phi,\psi) \equiv (0,0)$ in $\Omega$. Consequently, the linearized operator $I - \mathcal{A}'(u^*, v^*)$ is invertible on $\mathcal{W}(u^*, v^*)$. Furthermore, owing to the identity $\mathcal{W}(u^*, v^*) = \mathcal{S}(u^*, v^*)$, $\mathcal{A}'(u^*, v^*)$ fails to satisfy property $\gamma$ on $\mathcal{W}(u^*, v^*)$.
		
		We now verify that $\delta = 0$, where $\delta$ denotes the exponent specified in Lemma 4.1 in Li et al. \cite{li2014steady} corresponding to $\mathcal{A}'(u^*, v^*)$. Applying part (ii) of Lemma 4.1 in Li et al. \cite{li2014steady} then yields
		\[
		\operatorname{index}_{\mathcal{W}}\left(\mathcal{A}, (u^*, v^*)\right) = (-1)^\delta = 1.
		\]
		To verify this assertion, let $\eta > 0$ and consider the eigenvalue formulation
		\[
		\left(\mathcal{A}'(u^*, v^*) - I\right)(\phi, \psi)^T = \eta (\phi, \psi)^T, \qquad (\phi, \psi) \not\equiv (0, 0),
		\]
		namely,
		\begin{equation}
			\begin{cases}
				-d_1(\eta+1)\Delta\phi
				=
			-\eta C_0-K_1\phi
				+
				K_2
				\psi,
				\\[2mm]
				-d_2(\eta+1)\Delta\psi
				=
				(1-u^*)(\gamma-2\mu\beta u^*)-\sigma(v^*)v^* \frac{K_1}{d_1}\phi
			-\eta C_0)-\alpha \mu(1-u^*)-\sigma(v^*)v^* \frac{K_2}{d_1}\psi,
				\qquad \text{in }\Omega,
				\\[2mm]
				\partial_\nu\phi
				=
				\partial_\nu\psi
				=0
				\qquad \text{on }\partial\Omega.
			\end{cases}\label{5.7}
		\end{equation}
		Equation \eqref{5.7} admits a non-trivial solution corresponding to some $\eta > 0$ iff $\eta$ satisfies the charactristic equation:
		\[
		\det(B(\eta, \mu_k)) = 0
		\]
		for at least one index $k \ge 0$, where $B(\eta, \mu_k)$ is defined as
		\[
		\begin{pmatrix}
			d_1(\eta+1)\mu_k + \eta C_0 - K_1 & -K_2 \\
			-\left( (1-u^*)(\gamma - 2\mu\beta u^*) + \sigma(v^*)v^*\frac{K_1}{d_1} \right) & d_2(\eta+1)\mu_k + \eta C_0 + \alpha\mu(1-u^*) + \sigma(v^*)v^*\frac{K_2}{d_1}
		\end{pmatrix}.
		\]
		When $B, C > 0$, we observe that
		\[
		D(\mu_k) = \det(B(0, \mu_k)) > 0 \quad \text{for all } k \ge 0.
		\]
		Consequently, the operator $I - \mathcal{A}'(u^*, v^*)$ is boundedly invertible. Here, the total algebraic multiplicity is defined as $\delta = \sum_{k \ge 0} \sum_{\eta_k} m_{\eta_k}$, where $m_{\eta_k}$ counts the multiplicity of $\eta_k$ as a positive zero of the characteristic equation $\det(B(\eta, \mu_k)) = 0$. Expanding this determinant relation yields the polynomial equation
		\begin{equation}
			\begin{aligned}
				&(d_1\mu_k + C_0)(d_2\mu_k + C_0)\eta^2 \\
				&+ \left[ (d_1\mu_k + C_0)\left(d_2\mu_k + \alpha\mu(1-u^*) + \sigma(v^*)v^*\frac{K_2}{d_1}\right) + (d_2\mu_k + C_0)(d_1\mu_k - K_1) \right]\eta + D(\mu_k) = 0.
			\end{aligned}
			\label{73}
		\end{equation}
		
		If $B, C > 0$, equation \eqref{73} admits no positive real roots for any $k \ge 0$. Consequently, $\delta = 0$, thereby completing the proof of assertion (i).
		
		(ii) Given that the roots $\mu^-$ and $\mu^+$ of $D(\mu) = 0$ fulfill $\mu^- \in (\mu_{k_1^*}, \mu_{k_1^* + 1})$ and $\mu^+ \in (\mu_{k_2^*}, \mu_{k_2^* + 1})$ for suitable indices $k \ge 0$, it follows that $D(\mu_k) \neq 0$ for all $k \ge 0$. Hence, $I - \mathcal{A}'(u^*, v^*)$ remains invertible on $\mathcal{W}(u^*, v^*)$.
		
		We now evaluate the sum of algebraic multiplicities $\delta$ associated with the strictly positive eigenvalues of $I - \mathcal{A}'(u^*, v^*)$. In the special case $k = 0$ (i.e., $\mu_0 = 0$), the characteristic relation reduces to
		\begin{equation}
			C_0^2\eta^2 + C_0\left[ \alpha\mu(1-u^*) - K_1 + \sigma(v^*)v^*\frac{K_2}{d_1} \right]\eta - (1-u^*)\left[\alpha\mu K_1 + K_2(\gamma - 2\mu\beta u^*)\right] = 0,
			\label{74}
		\end{equation}
		which can yield either zero positive solutions, a unique double positive root, or two distinct positive roots. Thus, the corresponding algebraic multiplicity sum of positive roots is either $0$ or $2$.
		
		Next, for $k \ge 1$, we note that $D(\mu_k) < 0$ when $k_1^* + 1 \le k \le k_2^*$, whereas $D(\mu_k) > 0$ when $1 \le k \le k_1^*$ or $k \ge k_2^* + 1$. Consequently, for every index $k$ in the range $k_1^* + 1 \le k \le k_2^*$, the equation $\det(B(\eta, \mu_k)) = 0$ possesses precisely one simple positive root. Define the threshold set
		\[
		\hat{K} := \inf \left\{ k : (d_1\mu_k + C_0)\left(d_2\mu_k + \alpha\mu(1-u^*) + \sigma(v^*)v^*\frac{K_2}{d_1}\right) + (d_2\mu_k + C_0)(d_1\mu_k - K_1) > 0 \right\}.
		\]
		
		Then, for indices satisfying $1 \le k \le \min\{k_1^*, \hat{K}\}$ or $k_2^* + 1 \le k \le \max\{k_2^* + 1, \hat{K}\}$, equation $\det(B(\eta, \mu_k)) = 0$ has no positive root, a double positive root, or two simple positive roots. On the other hand, for $\min\{k_1^*, \hat{K}\} < k < k_1^* + 1$ or $k > \max\{k_2^* + 1, \hat{K}\} + 1$, the relation $\det(B(\eta, \mu_k)) = 0$ possesses no positive roots.
		 Accordingly, it follows that
		 \(
		 \delta = (-1)^{\sum_{k=k_1+1}^{k_2} m_k + s},
		 \)
		 where $s$ represents either zero or an even integer, which completes the proof.
	\end{proof}
	\begin{theorem}\label{theorem5.7}
		In the absence of a positive constant equilibrium $E^*$, system \eqref{2.6} possesses at least one spatially non-constant positive steady state.
	\end{theorem}
	
	\begin{proof}
		We proceed by contradiction. Suppose that system \eqref{2.6} admits no non-constant positive solutions. Invoking the index calculations from Lemmas \ref{lemma5.3}--\ref{lemma5.6}, the additivity property of the fixed point index yields
		\begin{equation*}
			\begin{aligned}
				1 &= \operatorname{index}_{\mathcal{W}}(\mathcal{A}, \operatorname{Int} \mathcal{N}) \\
				&= \operatorname{index}_{\mathcal{W}}(\mathcal{A}, (0,0)) + \operatorname{index}_{\mathcal{W}}(\mathcal{A}, (1,0)) = 0 + 0 = 0,
			\end{aligned}
		\end{equation*}
		a clear contradiction. 
	\end{proof}
	
	\begin{theorem}\label{theorem5.8}
		Suppose that the parameters satisfy
		\begin{equation}
			\gamma > 2\mu\beta \max\left\{ u^*, 1-u^* \right\}, \quad B < 0, \quad \text{and} \quad B^2 - 4d_1d_2C \ge 0.
		\end{equation}
		If the summation
		\[
		\sum_{k=k_1^*+1}^{k_2^*} m_k
		\]
		is an odd integer, then system \eqref{2.6} has at least one spatially non-constant positive steady state.
	\end{theorem}
	
	\begin{proof}
		Assuming the contrary, suppose system \eqref{2.6} possesses no non-constant positive solutions. Utilizing the index evaluation results established in Lemmas \ref{lemma5.3}--\ref{lemma5.6}, we obtain
		\begin{equation*}
			\begin{aligned}
				1 &= \operatorname{index}_{\mathcal{W}}(\mathcal{A}, \operatorname{Int} \mathcal{N}) \\
				&= \operatorname{index}_{\mathcal{W}}(\mathcal{A}, (0,0)) + \operatorname{index}_{\mathcal{W}}(\mathcal{A}, (1,0)) + \operatorname{index}_{\mathcal{W}}(\mathcal{A}, (u^*,v^*)) \\
				& = -1,
			\end{aligned}
		\end{equation*}
		which produces a contradiction. Hence, the result holds.
	\end{proof}
	\section{Numerical Results} 
\begin{figure}[H]
		\centering
		\begin{minipage}{0.32\textwidth}
			\centering
			\includegraphics[width=\linewidth]{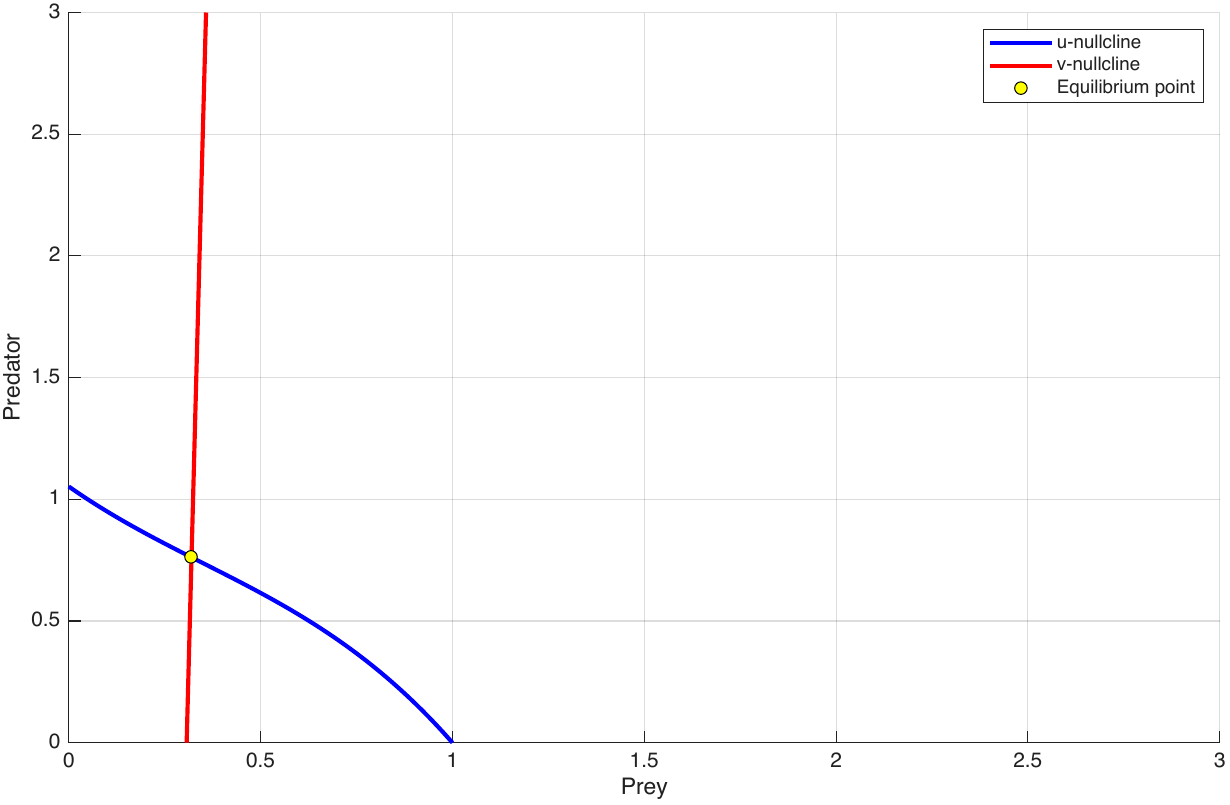}
			\caption*{(a)}
		\end{minipage}
		\hfill
		\begin{minipage}{0.32\textwidth}
			\centering
			\includegraphics[width=\linewidth]{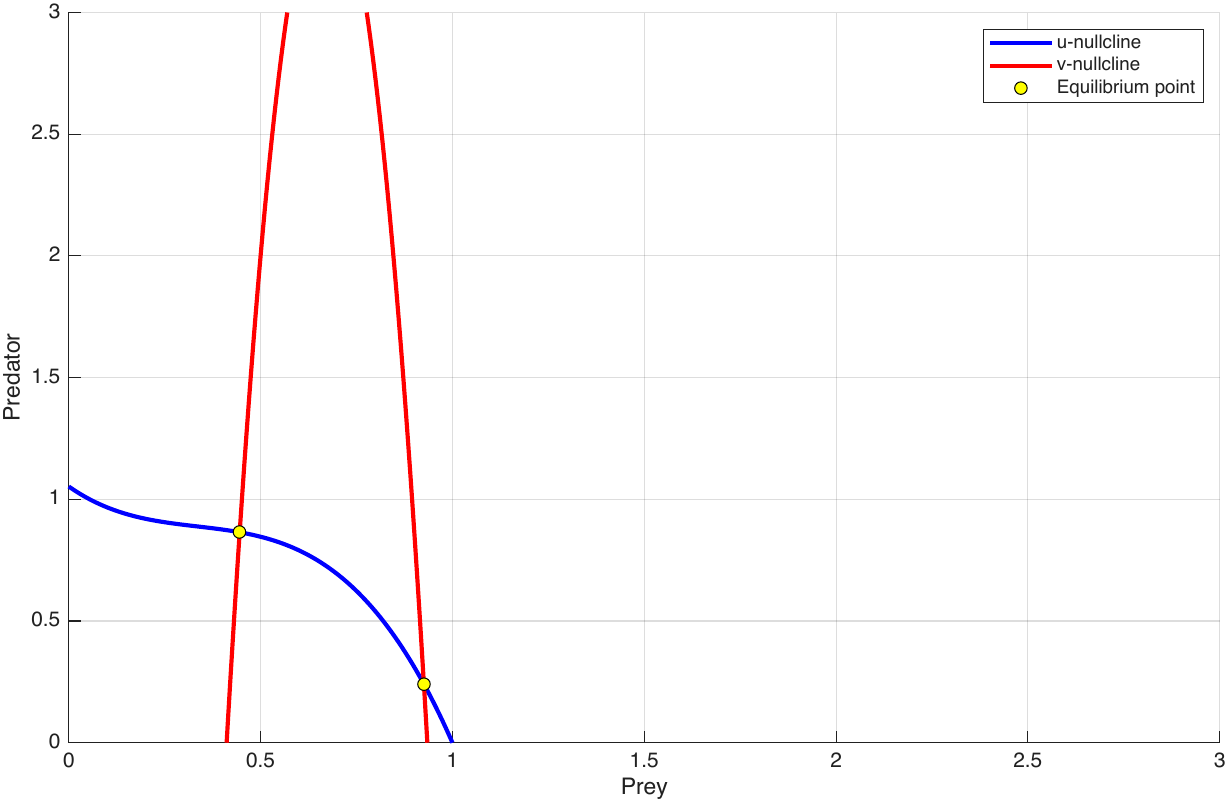}
			\caption*{(b)}
		\end{minipage}
		\hfill
		\begin{minipage}{0.32\textwidth}
			\centering
			\includegraphics[width=\linewidth]{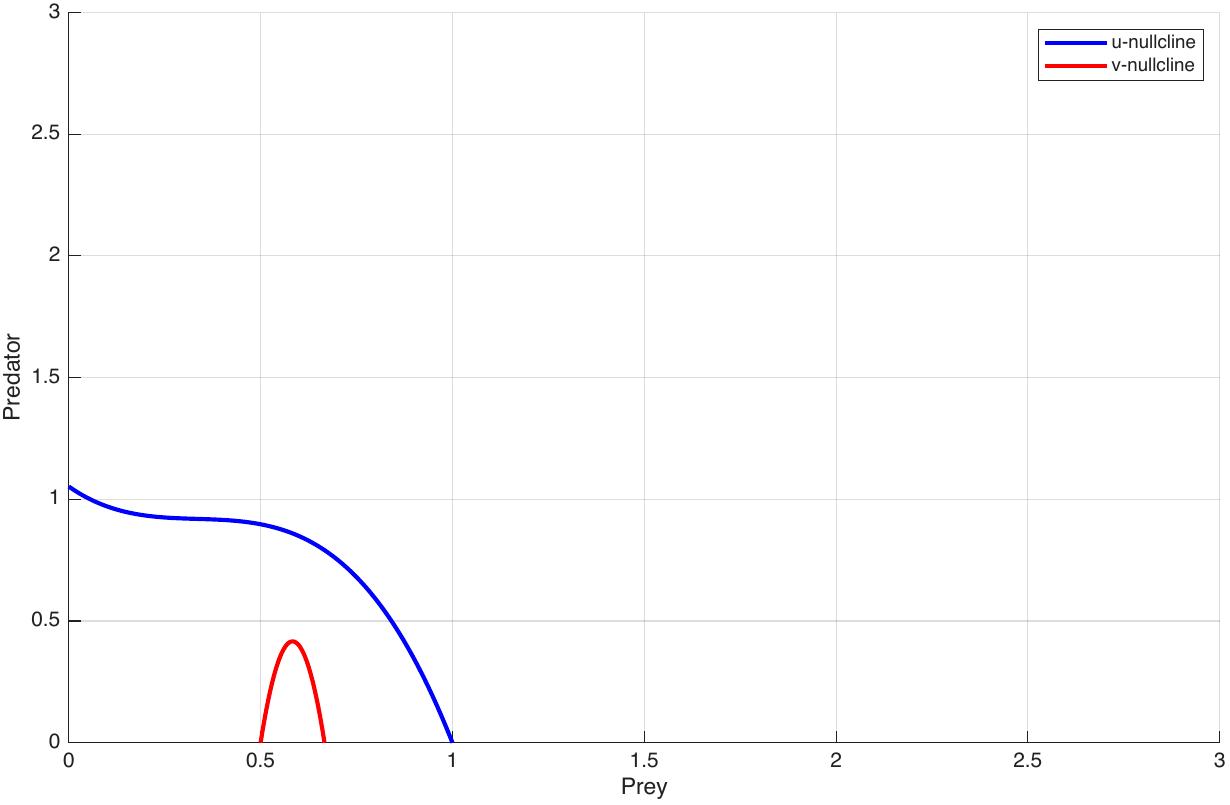}
			\caption*{(c)}
		\end{minipage}
		\caption{Possible number of positive equilibrium points as the value of group defense parameter $(\beta)$ is varied. In (a) there is one positive equilibrium point when $\beta = 0.8.$(b) As $\beta$ increases $0.8$ to $2.6$, there are two positive equilibrium points exists. (c) There is no positive equilibrium point when $\beta$ increases from $2.6$ to $3$. All other parametric values, in all three figures are $\alpha=0.05, \gamma= 0.7$ and $\mu=0.2$.}
		\label{fig3}
	\end{figure}

In this section we present some numerical simulations for both non spatial model \ref{4.2} and spatial model \ref{2.2}. In the non spatial system,
	for small values of the group defence parameter $\beta$, the system admits a unique positive coexistence equilibrium point. As the strength of group defence increases, the nonlinear structure of the system allows the emergence of multiple coexistence states, resulting in the existence of two positive equilibrium points. However, when the group defence effect becomes sufficiently large, the prey population attains an effective protection against predation, making predator persistence impossible. Consequently, the system no longer possesses any positive coexistence equilibrium state (refer Fig  \ref{fig3}).
	\subsection{Non spatial model} 
		\begin{figure}[!htpb]
		\centering
		\begin{subfigure}{0.45\textwidth}
			\centering
			\includegraphics[width=\linewidth]{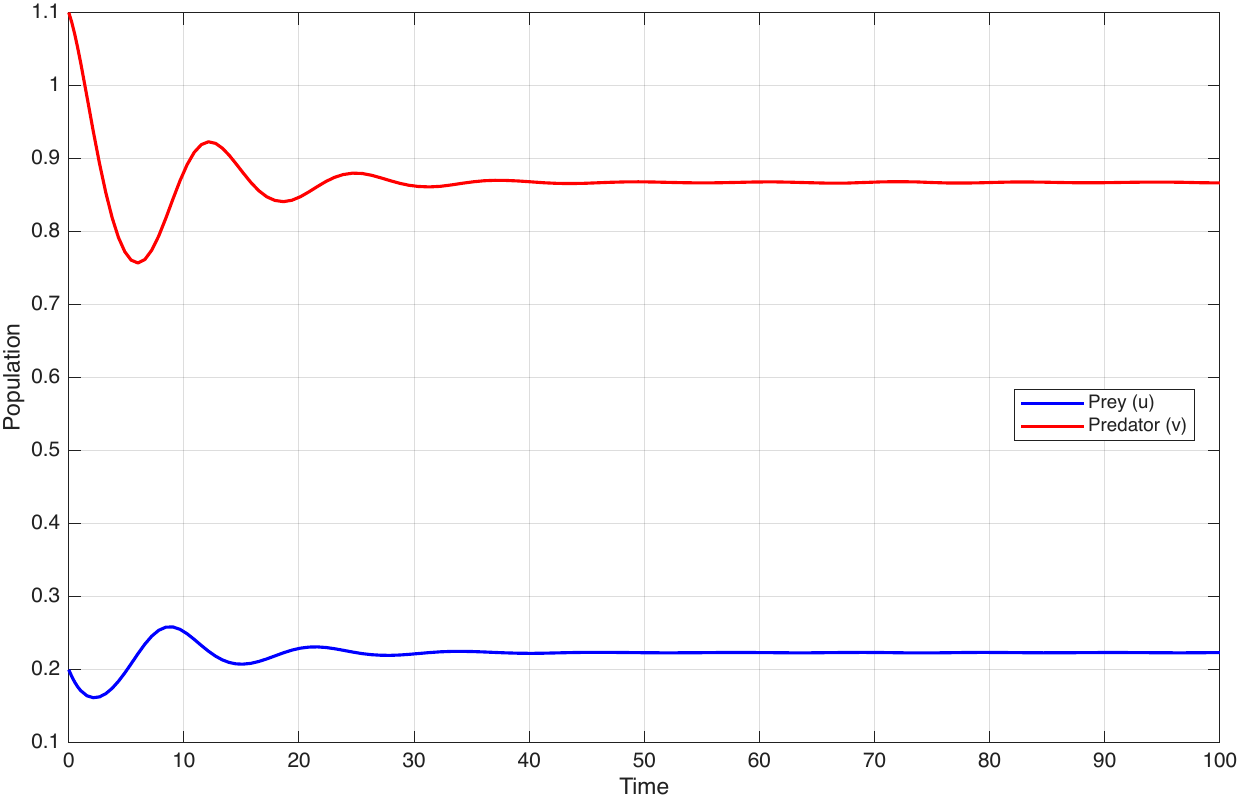}
			\caption{}
			\label{fig4a}
		\end{subfigure}
		\hfill
		\begin{subfigure}{0.45\textwidth}
			\centering
			\includegraphics[width=\linewidth]{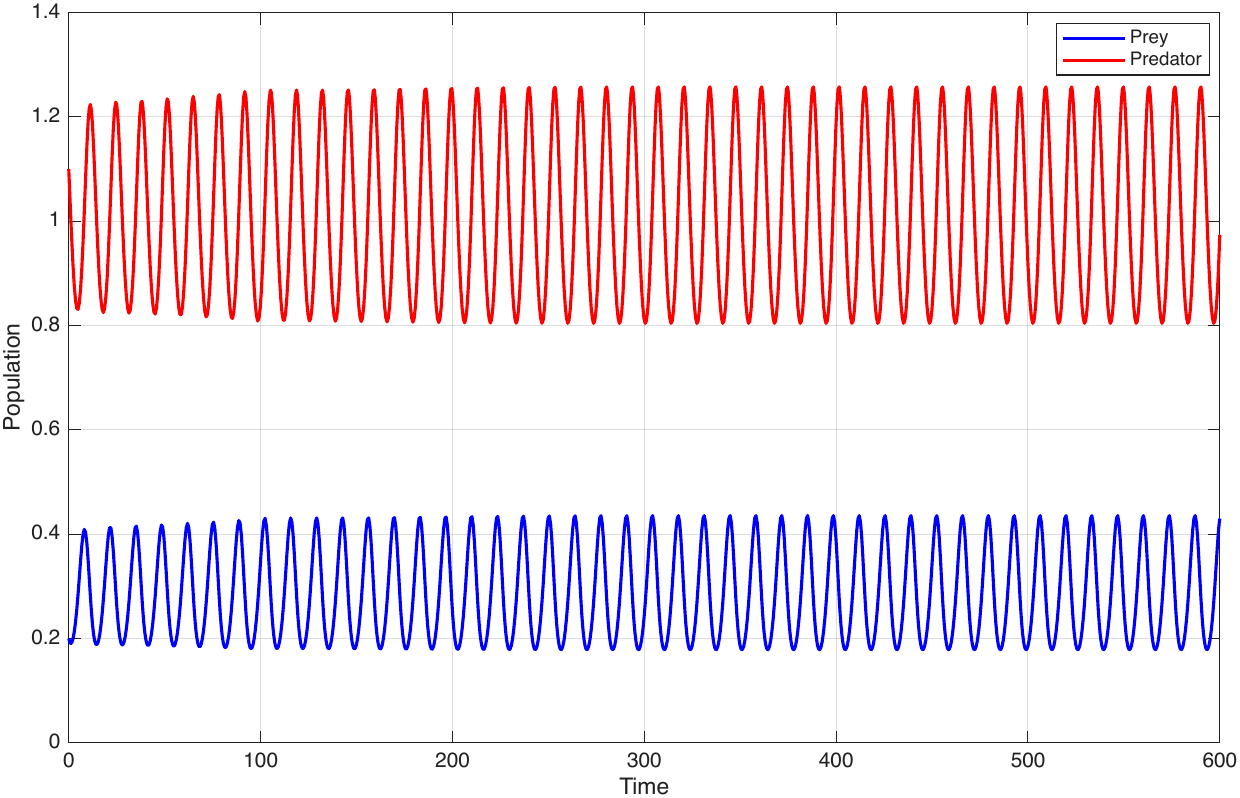}
			\caption{}
			\label{fig4b}
		\end{subfigure}
		
		\vspace{0.5cm}
		
		\begin{subfigure}{0.45\textwidth}
			\centering
			\includegraphics[width=\linewidth]{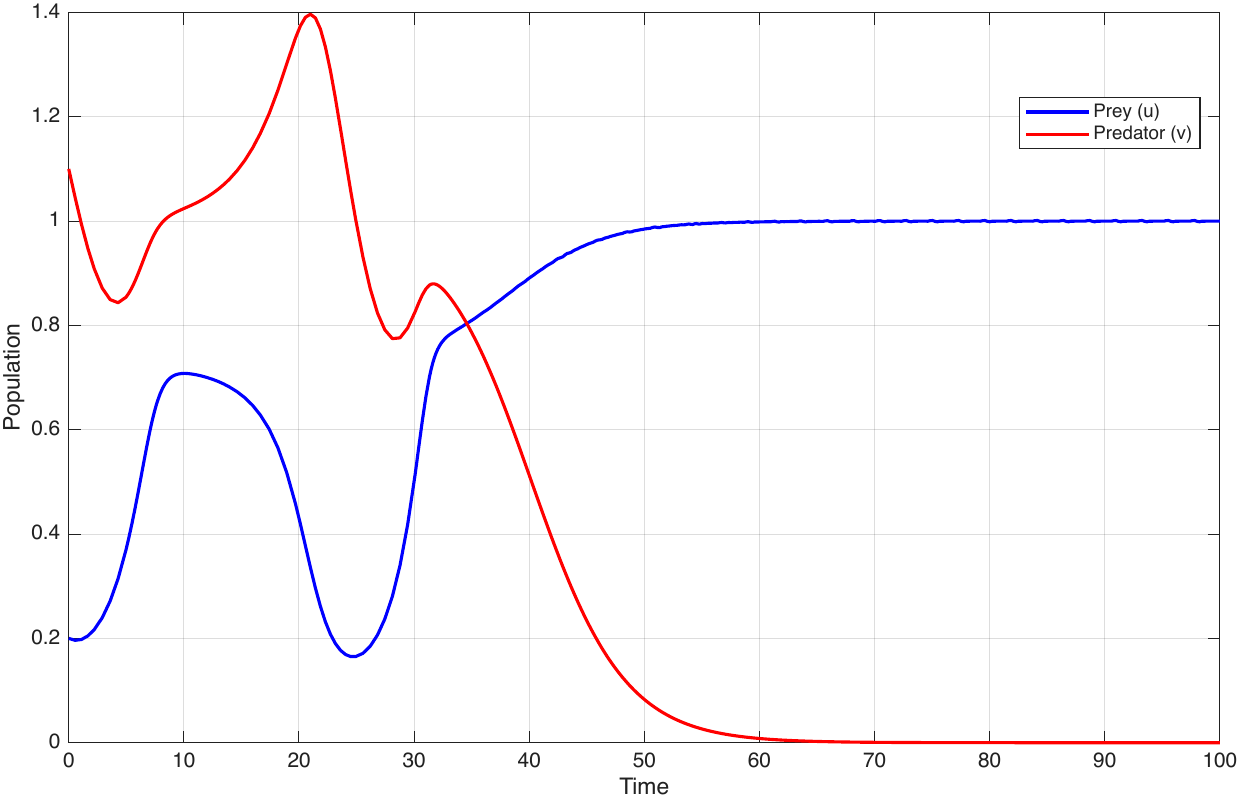}
			\caption{}
			\label{fig4c}
		\end{subfigure}
		\hfill
		\caption{Solution plots for the system \ref{4.2}, here we vary the value of group defense parameter $\beta,$ and we fix all other parametric values as $\alpha = 0.1,$ $\gamma=1.5,$ and $\mu=0.3$. }
		\label{fig:4}
	\end{figure}
	
	We vary group defense parameter $\beta $, assuming all other parameters $\alpha = 0.1,$ $\gamma=1.5,$ and $\mu=0.3$. In Fig.(\ref{fig4a}), $\beta=0.6$, the solution trajectories approaches the positive equilibrium point $(0.2233, 0.8672) $. In Fig.(\ref{fig4b},  $\beta$ is varied from $0.6$ to $3.8$, then periodic solutions are obtained around the positive equilibrium point $(0.2795, 1.0069) .$ Further in Fig.(\ref{fig4c}), if $\beta$ is increased from $3.8$ to $4.8$, then trajectories starts near the positive equilibrium point $(0.3201,1.0883)$ goes to the predator free state $(1,0)$.
	High the intensity of the group defense, it is harder to predator to survive, and hence the predator free state is more likely to be achieved. So the group defense play important role make system stable, oscillatory or predator free.

\begin{figure}[!htpb]
		\centering
		\begin{subfigure}{0.48\textwidth}
			\centering
			\includegraphics[width=\linewidth]{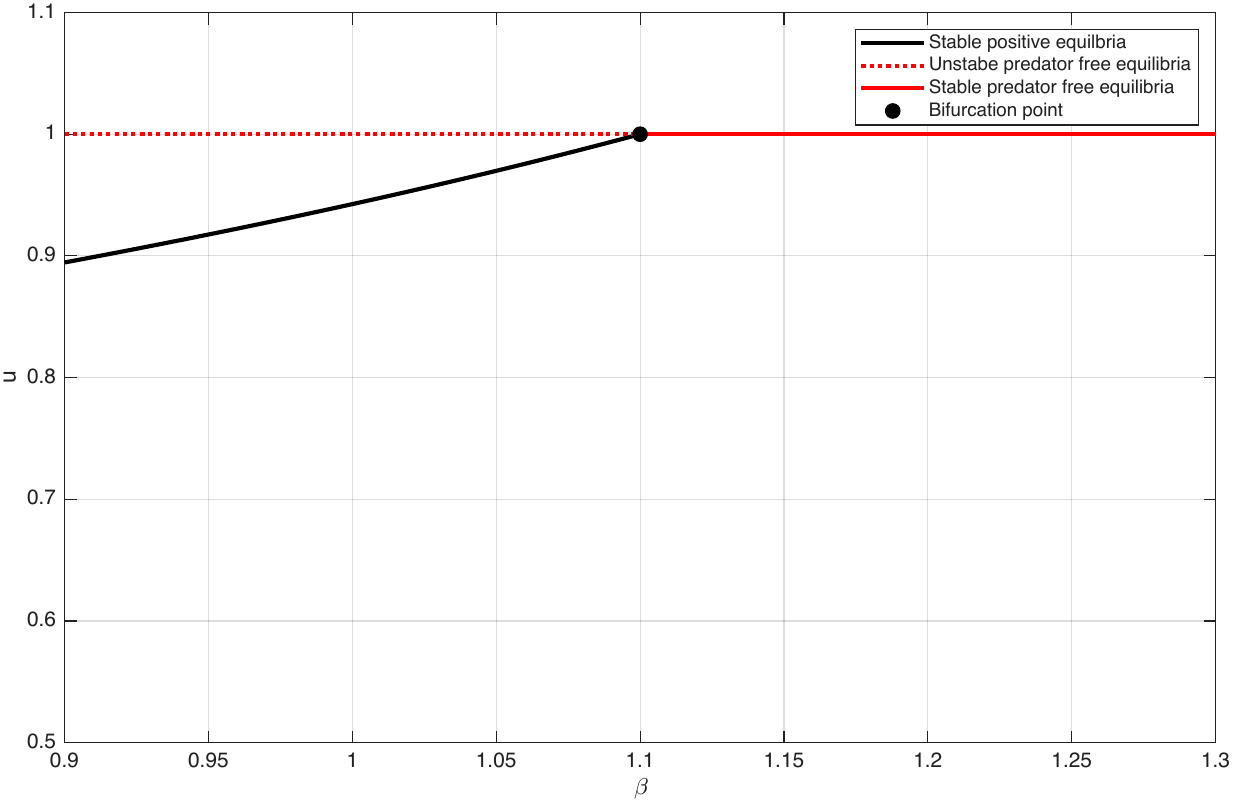}
			\caption{}
			\label{fig5a}
		\end{subfigure}
		\hfill
		\begin{subfigure}{0.48\textwidth}
			\centering
			\includegraphics[width=\linewidth]{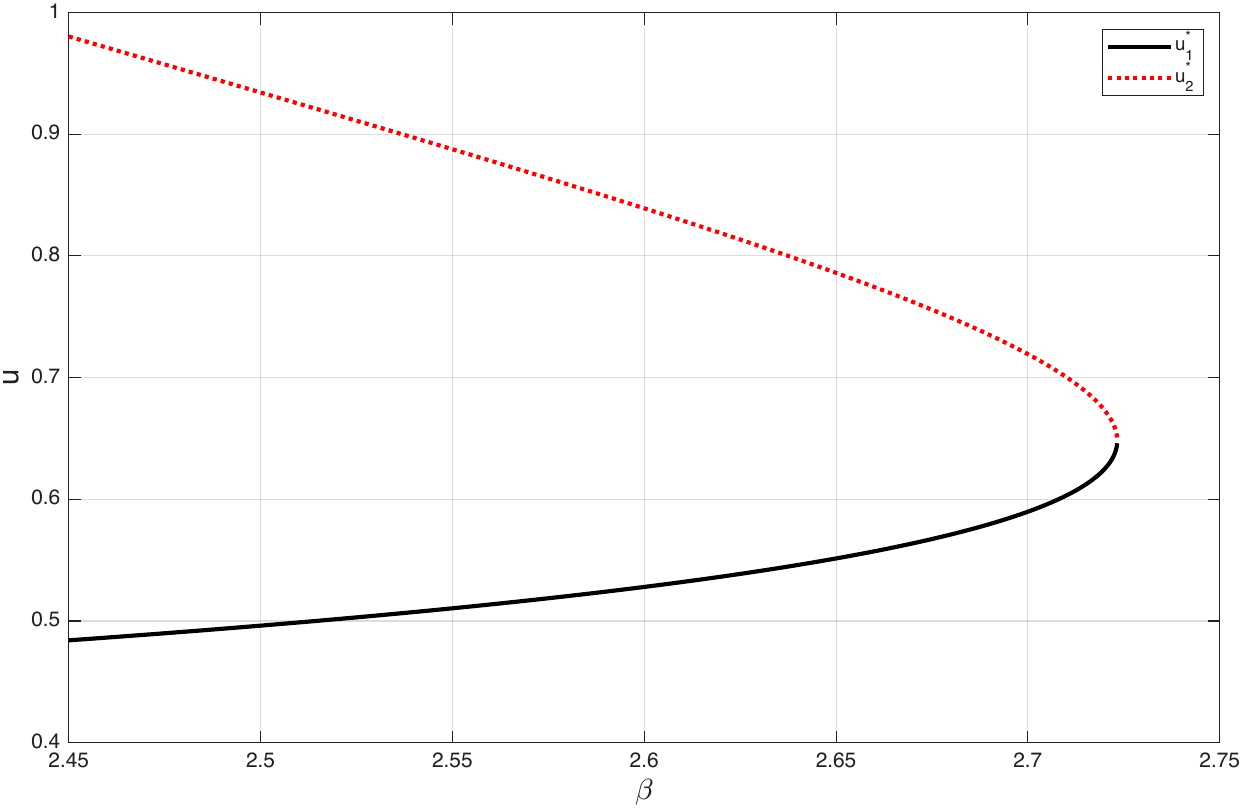}
			\caption{}
			\label{fig5b}
		\end{subfigure}
		\caption{Bifurcation diagrams illustrating the variation of the first component of the equilibrium with respect to the group-defense parameter $\beta$ (a) Transcritical bifurcation showing the exchange of stability between equilibrium branches at the critical value $\beta=1.1 $, keeping other paramtric values as $\alpha= 0.8, \gamma= 0.42$ and $\mu=0.2.$ (b) Saddle-node bifurcation showing the collision and annihilation of two positive equilibrium branches to $u=0.6502$ at $\beta=2.7232$, keeping other paramteric values as $\alpha=0.1, \gamma=1.2$ and $\mu=0.35$}
		\label{fig5}
	\end{figure}

	Figure (\ref{fig5a}) depicts the bifurcation diagram obtained by varying the group-defense parameter $(\beta)$ while keeping the remaining parameters fixed at $\alpha=0.8, \gamma=0.42,$ and $\mu=0.2).$ The analytical condition $\beta_{TC}=\frac{\gamma}{\mu}-1,$ given in Theorem (\ref{theorem4.7}), predicts a transcritical bifurcation at the critical value $\beta_{TC}=1.1$. As observed in the figure, the predator-free equilibrium and the positive coexistence equilibrium intersect at $\beta=\beta_{TC}=1.1$, where the stability of the equilibrium branches is exchanged.
	Figure (\ref{fig5b}) depicts the bifurcation diagram obtained by varying the group-defense parameter $\beta$ while keeping the remaining parameters fixed at $\alpha=0.1, \gamma=1.2$, and $\mu=0.35$. The analytical condition for the saddle-node bifurcation, given in Theorem (\ref{theorem4.8}), predicts a critical value $\beta_{SN}=
	\frac{\alpha\gamma}{\mu}
	+\frac{\gamma^2(1-\alpha)^2}{4\mu^2}= 2.7232.$ As observed in the figure, two positive equilibrium branches coalesce to $u =0.6502 $ at $\beta = 2.7232 $, where they merge and disappear, indicating the occurrence of a saddle-node bifurcation.

\begin{figure}[htbp]
		\centering
		\begin{subfigure}[b]{0.45\textwidth}
			\centering
			\includegraphics[width=\textwidth]{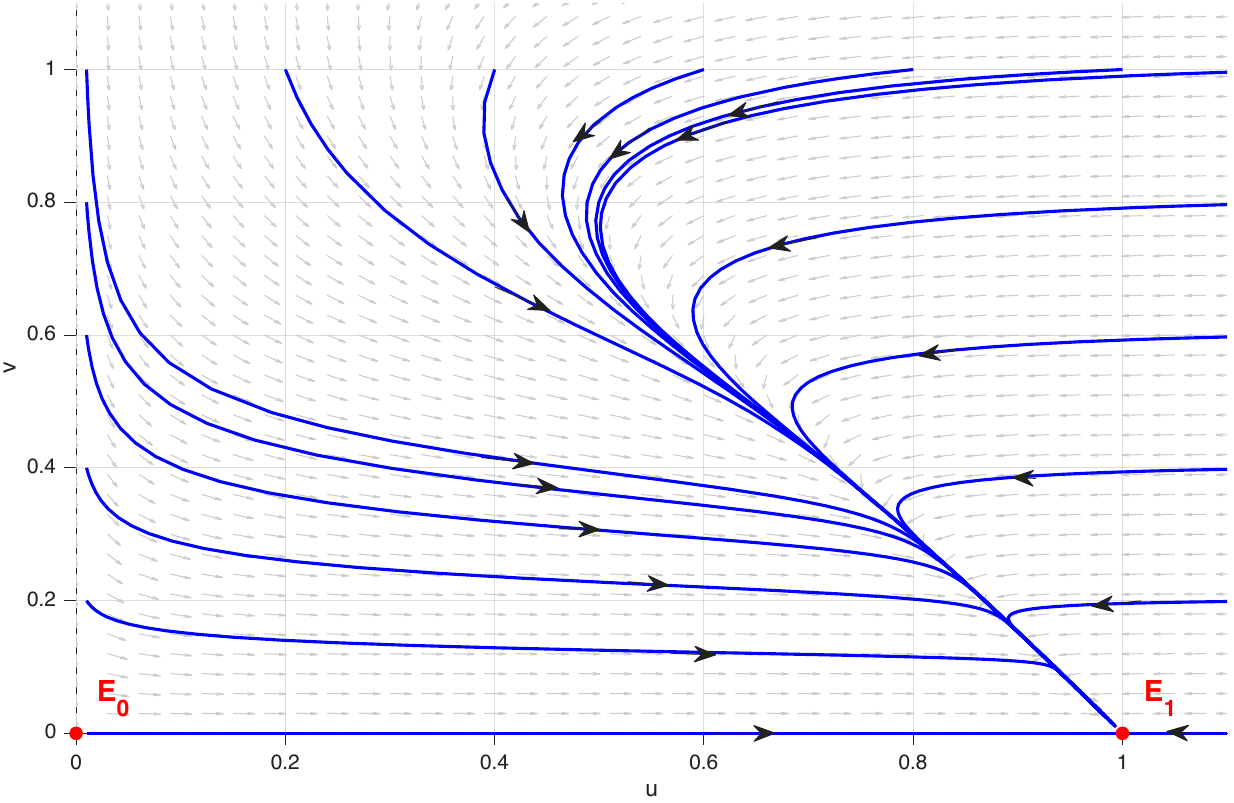}
			\caption{}
			\label{figfirstphase}
		\end{subfigure}
		\hfill
		\begin{subfigure}[b]{0.45\textwidth}
			\centering
			\includegraphics[width=\textwidth]{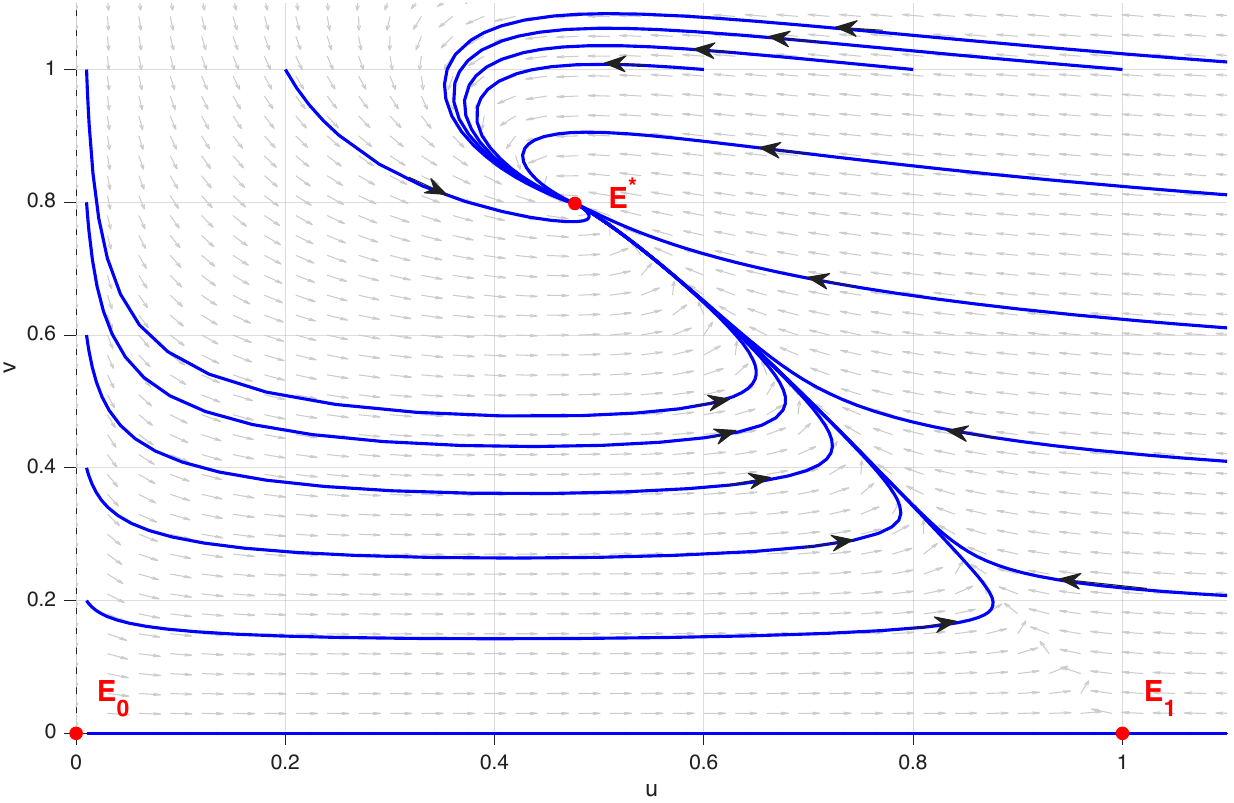}
			\caption{}
			\label{figsecondphase}
		\end{subfigure}
		\caption{Phase portraits of the prey--predator system \ref{4.2}: (a) for parameter values $\alpha=0.3$, $\beta=0.6$, $\gamma=0.12$, $\mu=0.10$, no positive equilibrium exists and $(1,0)$ is globally asymptotically stable; (b) for $\alpha=0.3$, $\beta=0.6$, $\gamma=0.32$, $\mu=0.10$, the unique positive equilibrium $(0.4767,0.7982)$ is globally asymptotically stable.}
		\label{figphaseportrait}
	\end{figure}

	Consider the parametric values $
	\alpha=0.3, \beta=0.6,\gamma=0.12, \mu=0.1.
	$
	Since
	$
	\gamma=0.12<
	\frac{2\mu\left(\sqrt{\alpha^2+\beta(1-\alpha)^2}-\alpha\right)}
	{(1-\alpha)^2}
	=0.1304,
	$ and $
	\gamma=0.12<\mu(1+\beta)=0.16,
	$ using Lemma \ref{lemma4.2},
	the system admits no positive equilibrium point. Moreover,
	$
	\gamma=0.12<\mu(1+\beta)=0.16,
	$
	which implies that the predator-free equilibrium $E_1=(1,0)$ is locally asymptotically stable. Since all the solutions are bounded and system possesses no periodic orbit. Therefore, the predator-free equilibrium $E_1=(1,0)$ is globally asymptotically stable. Fig.~\ref{figfirstphase} shows the corresponding phase portrait. It is observed that trajectories originating from different initial conditions in $\mathbb{R}_+^2$ converge to the equilibrium point ((1,0)), illustrating the global asymptotic stability of the predator-free state and the extinction of the predator population. Next, we consider the parameter values $\alpha=0.3,\quad \beta=0.6,\quad \gamma=0.32,\quad \mu=0.1.$
	Since $ \gamma=0.32>\mu(1+\beta)=0.16,$
	it follows from Lemma \ref{lemma4.2} that the system admits a unique positive equilibrium point $
	{E^*}_1=(0.4767,0.7982)$.
	For these parametric values, the Jacobian matrix evaluated at ${E^*}_1$ has $ \operatorname{Tr}(J({E^*}_1))=-0.4611<0,  \det(J({E^*}_1))=0.2541>0$, 
	which implies that ${E^*}_1$ is locally asymptotically stable. Furthermore, all solutions are positive and bounded by Lemma \ref{lemmaboundedness}. Since $(\beta=0.6<3)$, Theorem \ref{theorem_4.6} ensures the nonexistence of periodic orbits in the positive quadrant. Therefore, by the Poincar'e--Bendixson theorem, every trajectory converges to the unique positive equilibrium ${E^*}_1$. Consequently, ${E^*}_1=(0.4767,,0.7982) $ is globally asymptotically stable.
	Fig. \ref{figsecondphase} illustrates the corresponding phase portrait, where trajectories initiated from different points in $\mathbb{R}_+^2$ converge to the coexistence equilibrium ${E^*}_1$, confirming the global asymptotic stability of the positive steady state.
	
	\begin{figure}[!htpb]
		\centering
		\begin{subfigure}{0.45\textwidth}
			\centering
			\includegraphics[width=\linewidth]{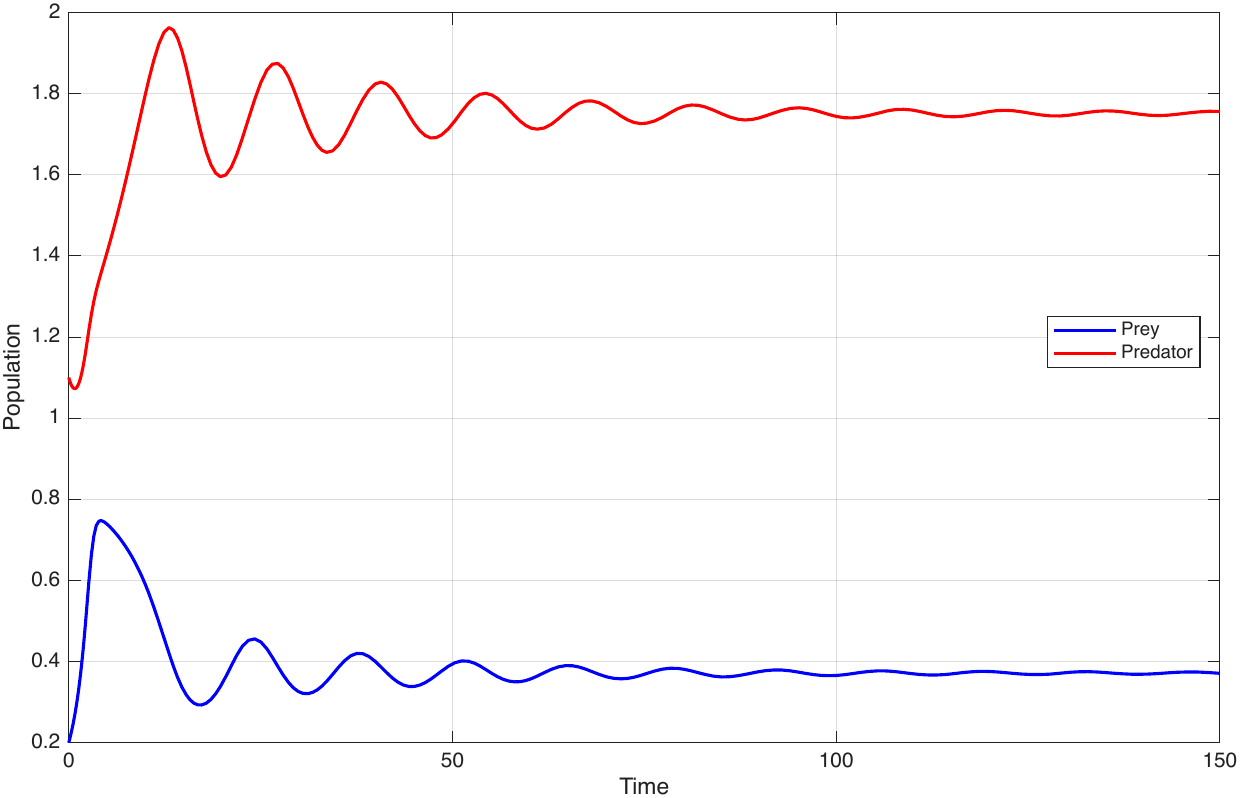}
			\caption{}
			\label{fig6a}
		\end{subfigure}
		\hfill
		\begin{subfigure}{0.38\textwidth}
			\centering
			\includegraphics[width=\linewidth,
			trim=7cm 0.5cm 5.5cm 0.5cm,clip]{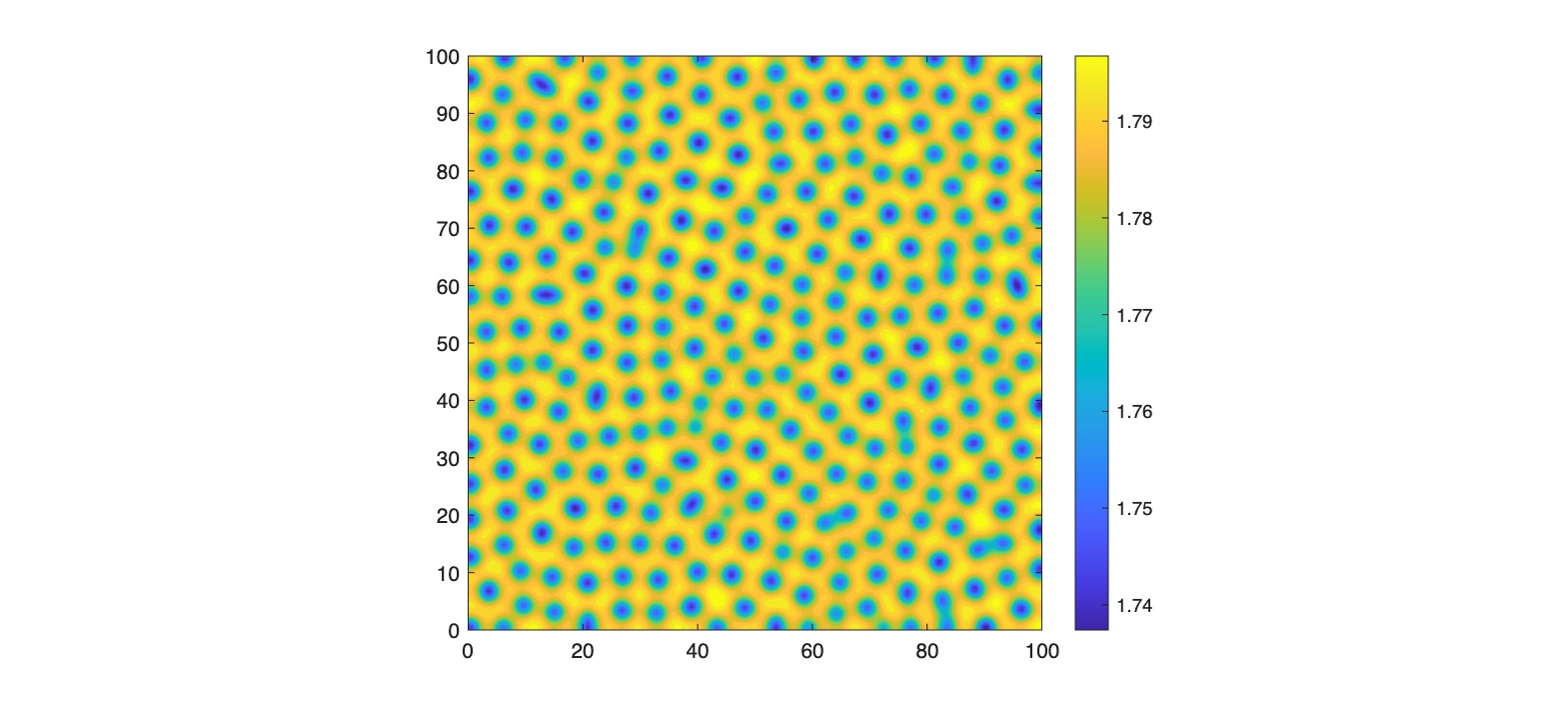}
			\caption{}
			\label{fig6b}
		\end{subfigure}
		
		\caption{
			(a) Temporal dynamics of prey and predator populations for $\alpha = 0.5$, $\beta = 6.6$, $\gamma = 1.5$, and $\mu = 0.2$.
			(b) Two-dimensional spatial distribution of the predator population at $t = 80\,000$, illustrating the emergent spatial pattern for the same parameter values as in panel (a). The additional parameters are fixed at $d_1=0.01$, $d_2=2$, $\chi=0.01$, and $v_m=2$.
		}
		\label{fig6}
	\end{figure}
	\subsection{Spatial model}
	To investigate the spatiotemporal dynamics of system (\ref{2.3}), numerical simulations are carried out on a two-dimensional spatial domain using an explicit Forward-Time Central-Space (FTCS) finite difference scheme. The computational domain consists of a $150 \times 150$ spatial grid, and homogeneous Neumann boundary conditions are imposed on all boundaries. The spatial step size is chosen as $\Delta x=\Delta y=\frac{2}{3}$, while the temporal step size is taken as $\Delta t=0.01$. To explore the evolution of spatial patterns, the system is initialized with small random perturbations around the positive coexistence equilibrium. The numerical simulations are then performed to examine the influence of diffusion and prey-taxis on the spatiotemporal behavior of the system and the emergence of spatially heterogeneous population distributions.
	
\begin{figure}[htbp]
		\centering
		\begin{subfigure}[t]{0.32\textwidth}
			\centering
			\includegraphics[width=\linewidth,
			trim=7cm 0cm 6cm 0cm,clip]{6_75.pdf}
			\caption{}\label{fig7a}
		\end{subfigure}
		\hfill
		\begin{subfigure}[t]{0.32\textwidth}
			\centering
			\includegraphics[width=\linewidth,
			trim=7cm 0cm 6cm 0cm,clip]{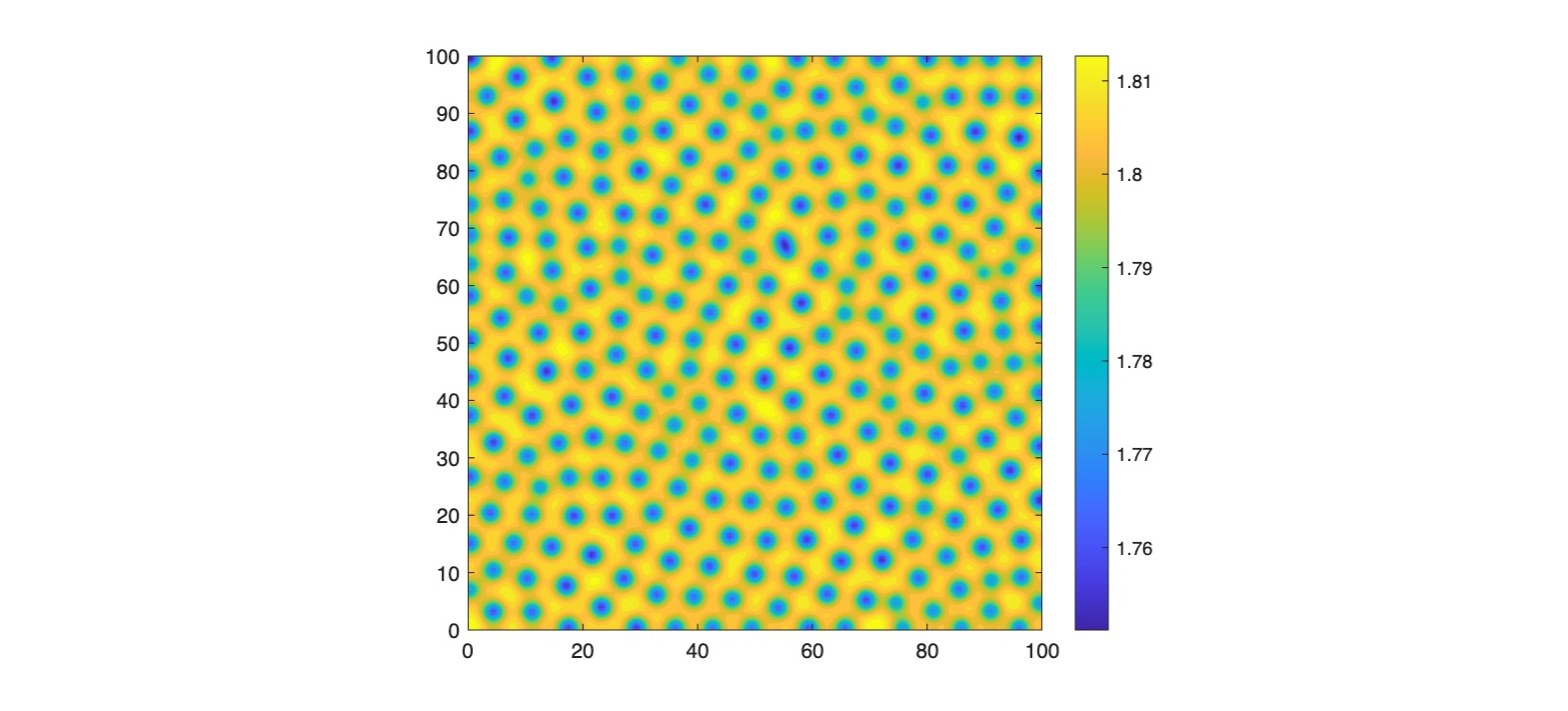}
			\caption{}
		\end{subfigure}
		\hfill
		\begin{subfigure}[t]{0.32\textwidth}
			\centering
			\includegraphics[width=\linewidth,
			trim=7cm 0cm 6cm 0cm,clip]{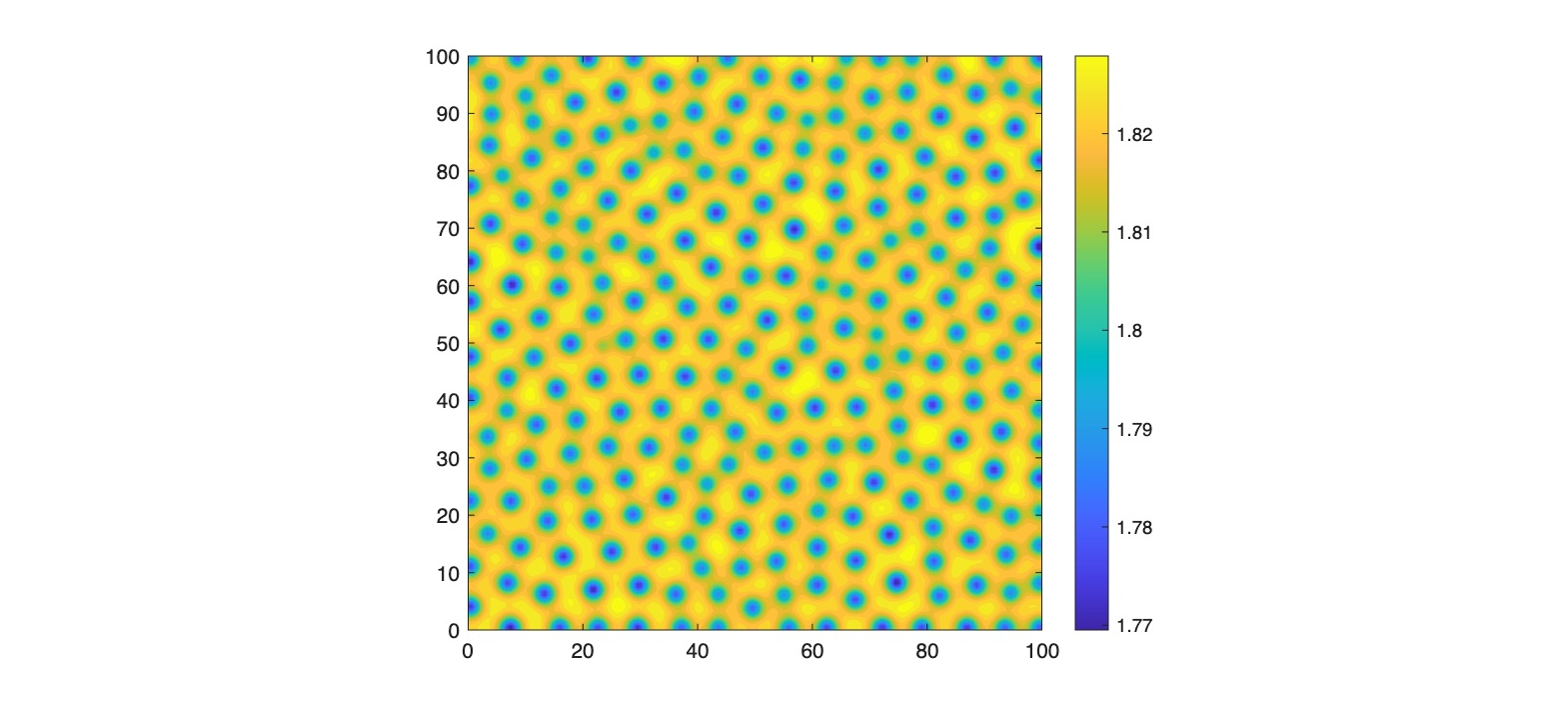}
			\caption{}
		\end{subfigure}
		
		\vspace{0.15cm}
		
		
		\begin{subfigure}[t]{0.32\textwidth}
			\centering
			\includegraphics[width=\linewidth,
			trim=7cm 0cm 6cm 0cm,clip]{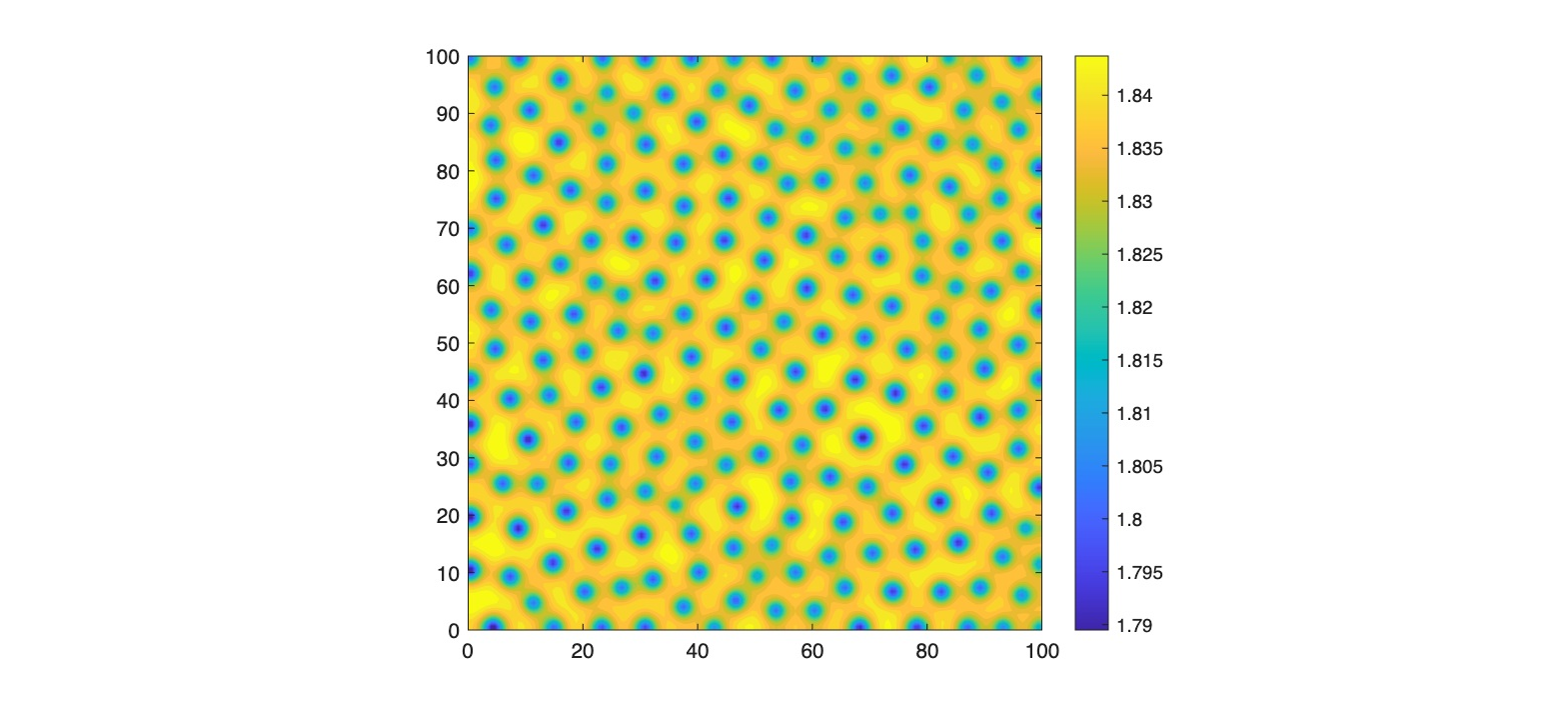}
			\caption{}
		\end{subfigure}
		\hfill
		\begin{subfigure}[t]{0.32\textwidth}
			\centering
			\includegraphics[width=\linewidth,
			trim=7cm 0cm 6cm 0cm,clip]{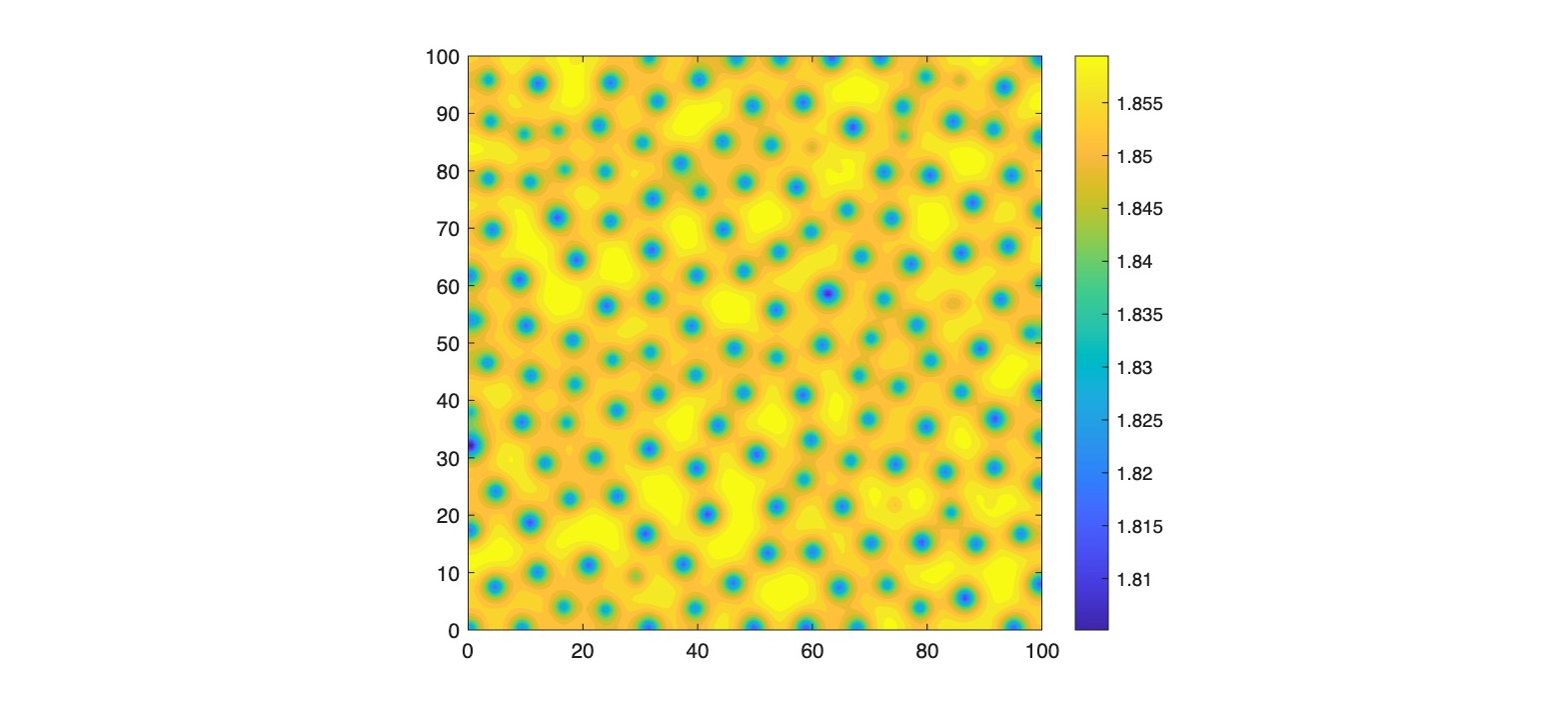}
			\caption{}
		\end{subfigure}
		\hfill
		\begin{subfigure}[t]{0.32\textwidth}
			\centering
			\includegraphics[width=\linewidth,
			trim=7cm 0cm 6cm 0cm,clip]{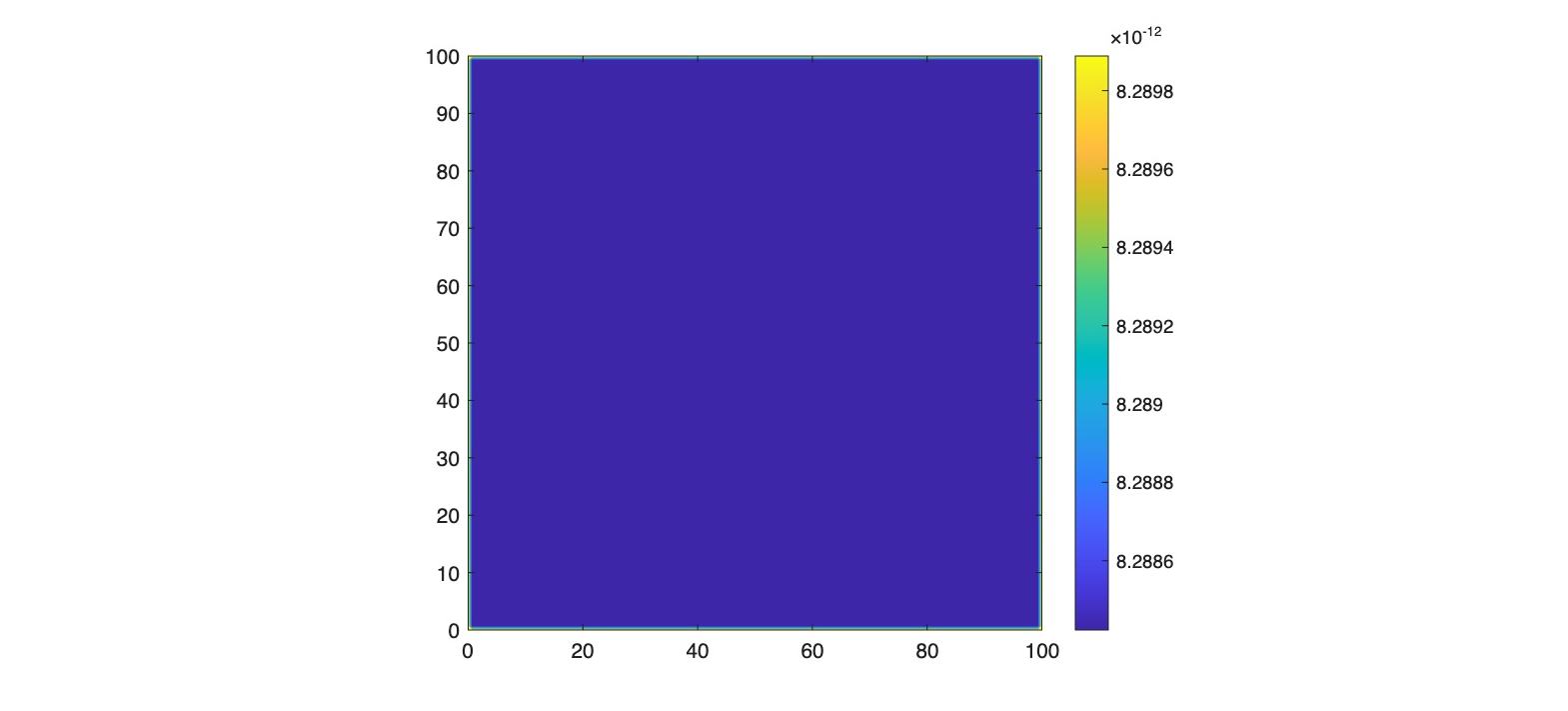}
			\caption{}
		\end{subfigure}
		
		\caption{Spatial distribution of the predator population at time t = 80,000 corresponding to different parametric values (a) $\beta = 6.75,$ (b) $\beta=6.85, $ (c) $\beta= 6.95,$ (d) $\beta= 7.05,$ (e) $ \beta= 7.15,$ and (f) $\beta=7.25 $.}
		\label{fig7}
	\end{figure}

	To demonstrate the occurrence of Turing instability, we choose the parameter values
	$
	\alpha=0.5,\beta=6.6,\gamma=1.5, \mu=0.2,
	v_m=5, d_1=0.01, d_2=2, \chi=0.01.
	$
	For these parameter values, in fig. \ref{fig6a} the positive equilibrium point
	$
	(u_1^*,v_1^*)=(0.3716,\,1.7514)
	$
	is locally asymptotically stable for the system \ref{4.2}, in accordance with Theorem~\ref{theorem4.5}. In fig \ref{fig6b}, with the presence of diffusion and prey-taxis, the condition
	$
	\Delta_{2.8}=-0.1411<0
	$
	holds for some wave number \(k=2.8\), implying that one eigenvalue of the characteristic equation becomes positive. Consequently, the positive equilibrium loses its stability through diffusion-driven instability, leading to the emergence of spatially heterogeneous spatial patterns (refer Fig \ref{fig6}).
	Keeping all remaining parameter values consistent with those previously specified, we systematically vary the control parameter $\beta$ to explore its impact on spatial dynamics. For $\beta = 6.75$, as shown in Fig.~\ref{fig7a}(a), the coexisting interior equilibrium point $(0.3856, 1.7769)$ is locally asymptotically stable in the non-spatial system (4.2), as it satisfies the Routh--Hurwitz criteria: $\det(J) = 0.2872 > 0$ and $\operatorname{Tr}(J) = -0.0596 < 0$. However, in the full reaction-diffusion-taxis system (2.3), diffusion-driven (or taxis-driven) instability is induced because the determinant of the characteristic matrix $\Delta_k$ becomes negative for a range of spatial wavenumbers $k$; for instance, $\Delta_{2.8} = -0.3185 < 0$. This instability breaks spatial homogeneity, driving the system to self-organize into a distinct spotted spatial pattern.
	
\begin{figure}[htbp]
		\centering
		
		
		\begin{subfigure}[t]{0.32\textwidth}
			\centering
			\includegraphics[width=\linewidth,trim=7cm 0cm 6cm 0cm,clip]{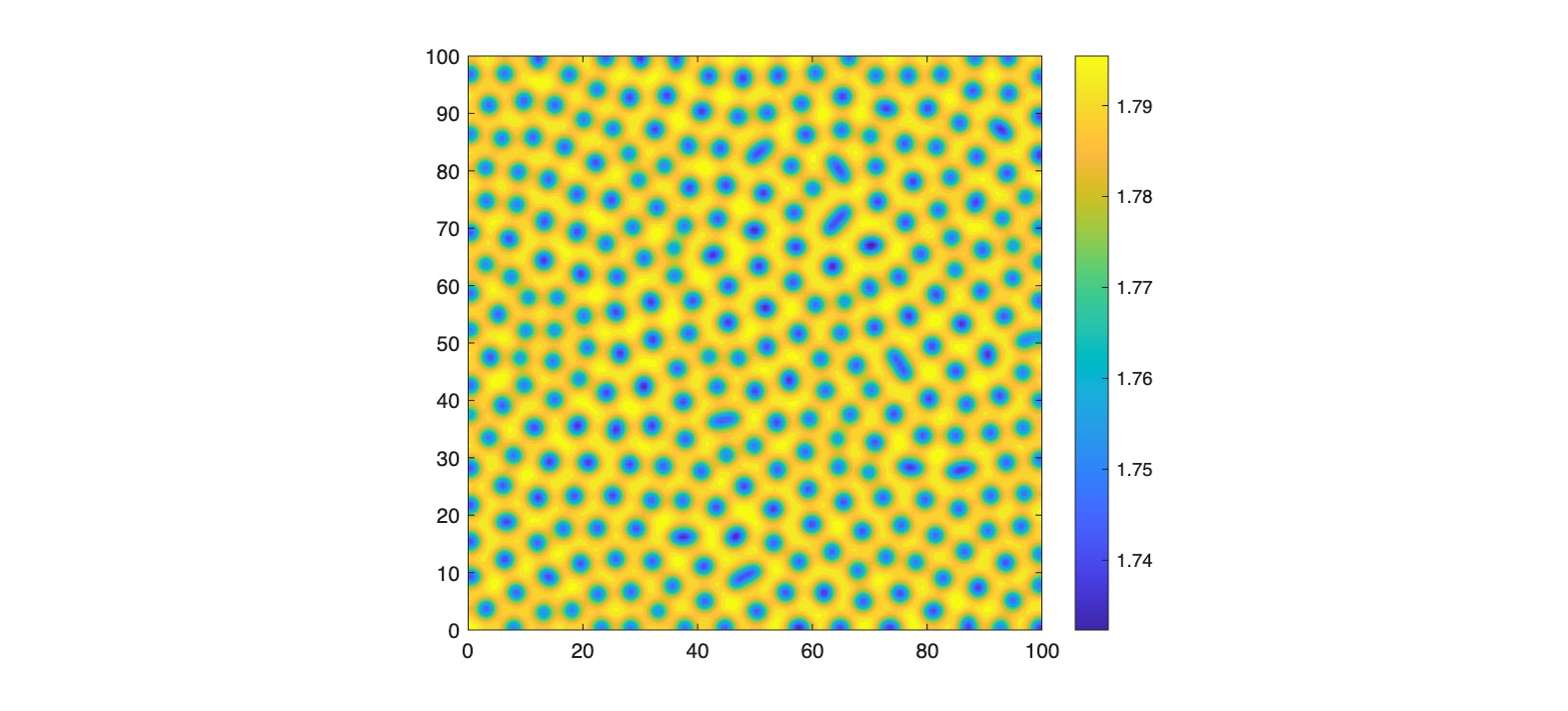}
			\caption{}\label{fig8a}
		\end{subfigure}
		\hfill
		\begin{subfigure}[t]{0.32\textwidth}
			\centering
			\includegraphics[width=\linewidth,
			trim=7cm 0cm 6cm 0cm,clip]{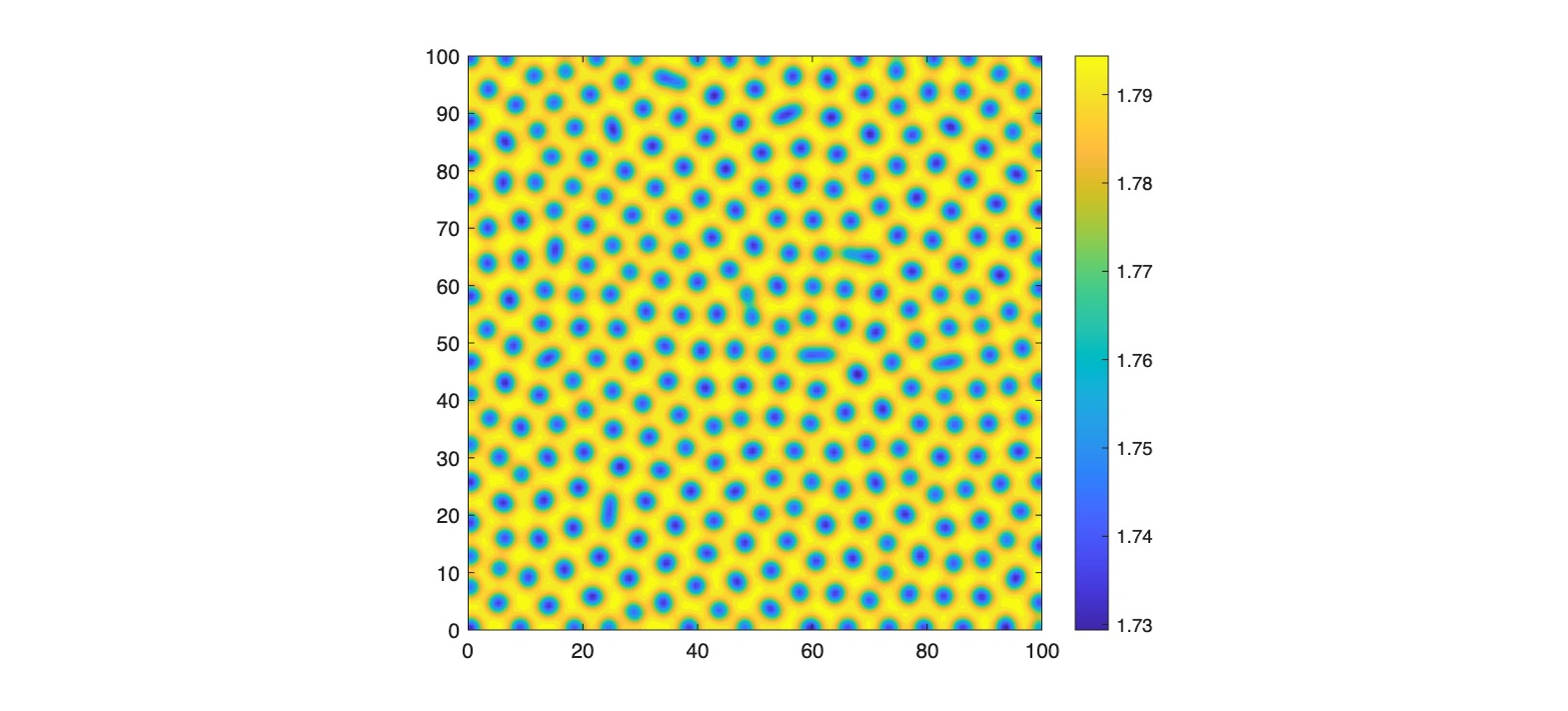}
			\caption{}
		\end{subfigure}
		\hfill
		\begin{subfigure}[t]{0.32\textwidth}
			\centering
			\includegraphics[width=\linewidth,
			trim=7cm 0cm 6cm 0cm,clip]{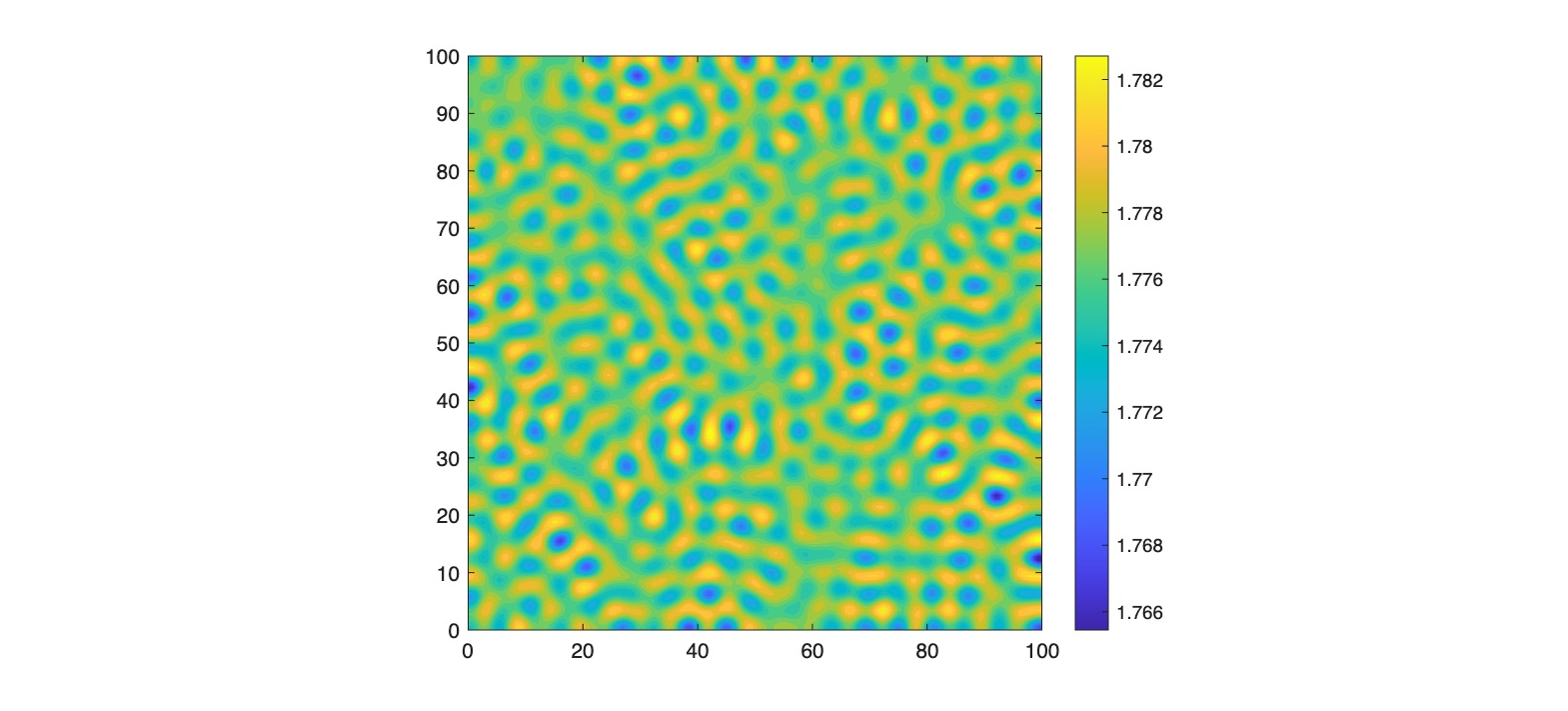}
			\caption{}
		\end{subfigure}
		
		\vspace{0.15cm}
		
		
		\begin{subfigure}[t]{0.32\textwidth}
			\centering
			\includegraphics[width=\linewidth,
			trim=7cm 0cm 6cm 0cm,clip]{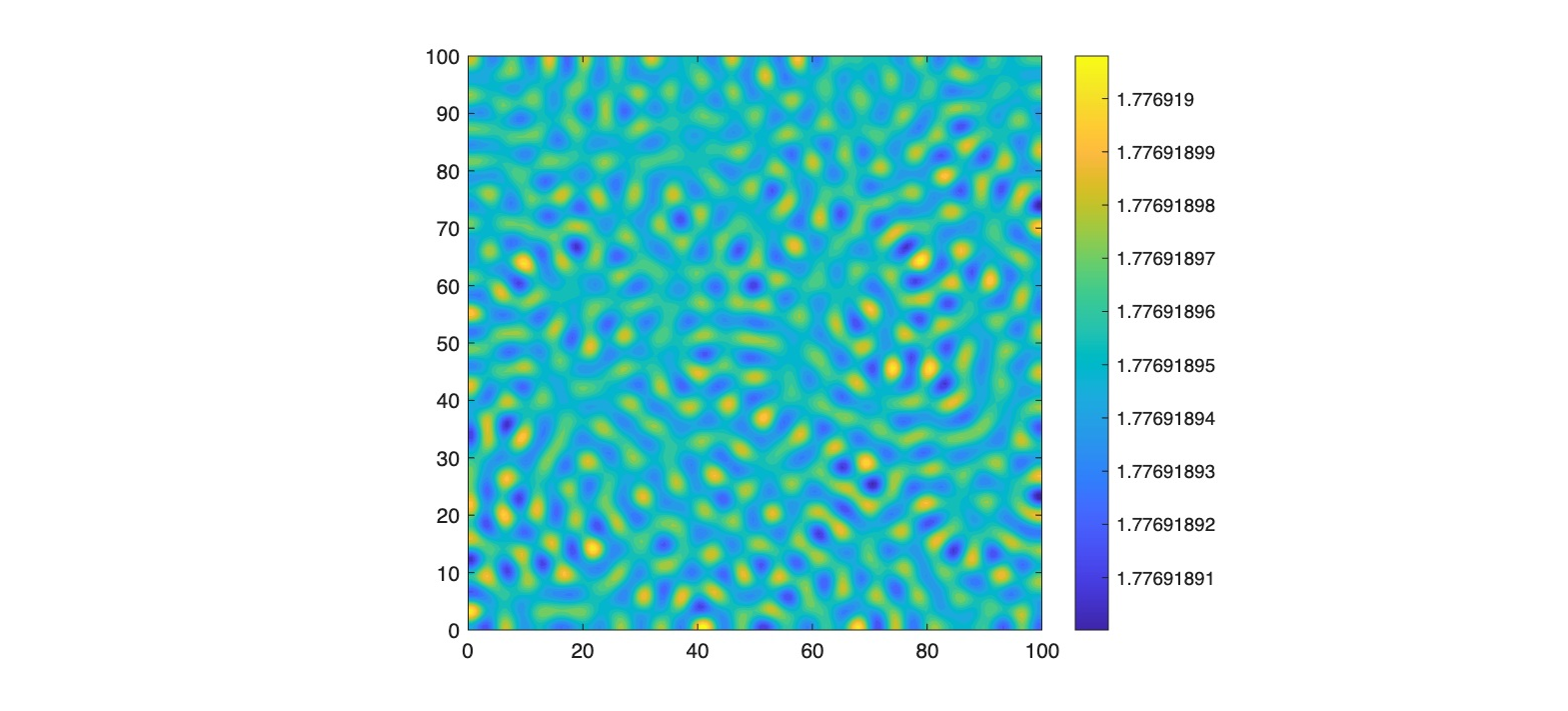}
			\caption{}
		\end{subfigure}
		\hfill
		\begin{subfigure}[t]{0.32\textwidth}
			\centering
			\includegraphics[width=\linewidth,
			trim=7cm 0cm 6cm 0cm,clip]{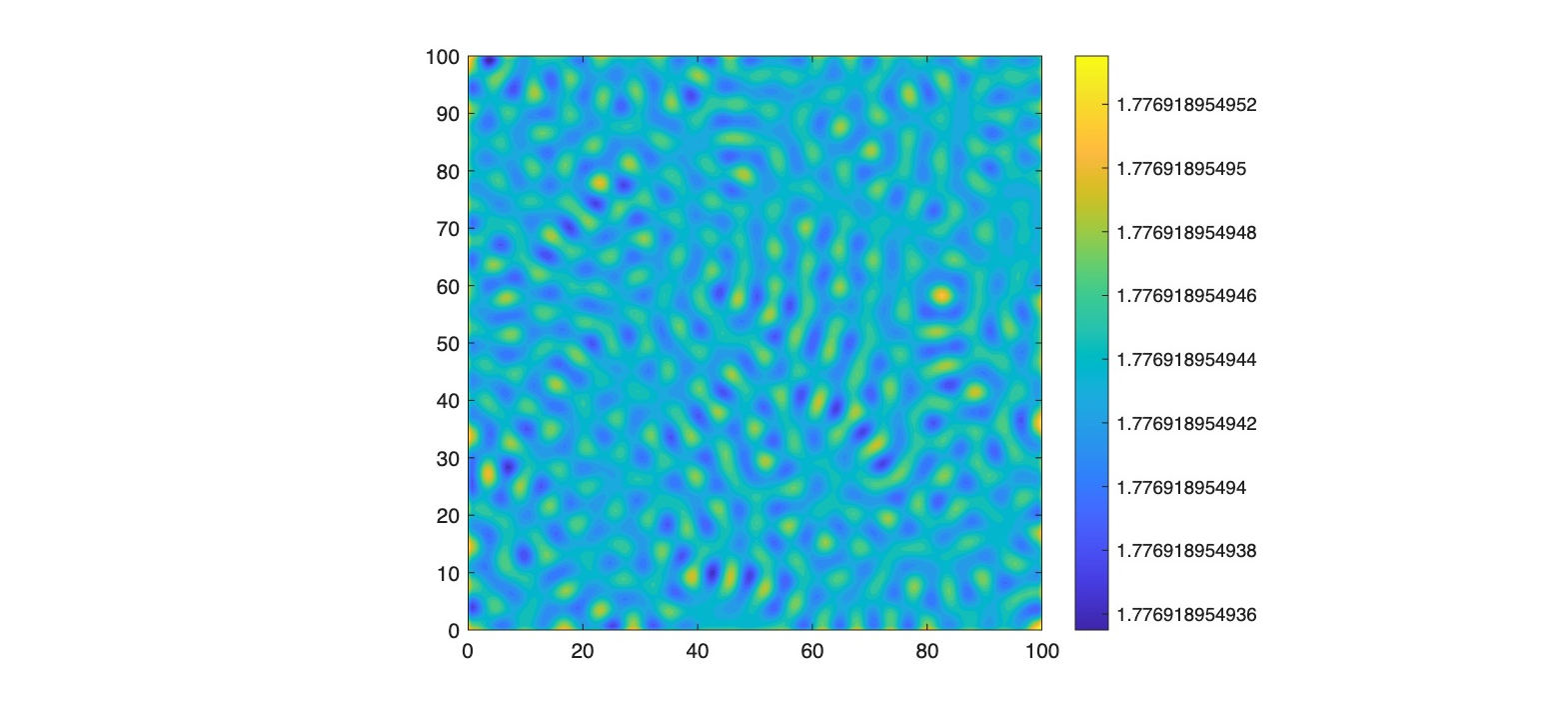}
			\caption{}
		\end{subfigure}
		\hfill
		\begin{subfigure}[t]{0.32\textwidth}
			\centering
			\includegraphics[width=\linewidth,
			trim=7cm 0cm 6cm 0cm,clip]{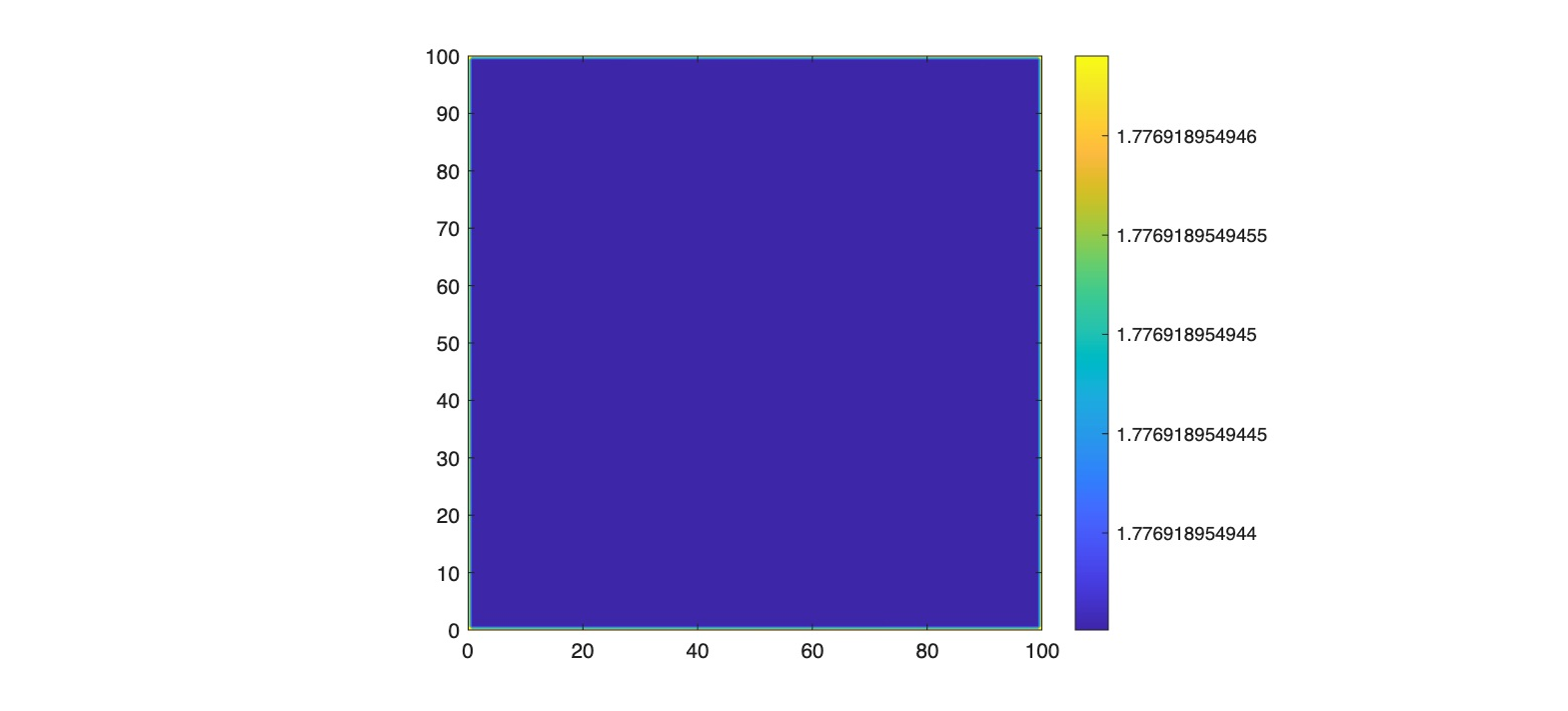}
			\caption{}
		\end{subfigure}
		\caption{Spatial distribution of the predator population at time t = 80,000 corresponding to different parametric values of prey-tactic sensitivity (a) $\chi= 0.1,$ (b) $\chi=0.4, $ (c) $\chi= 0.8,$ (d) $\chi= 1.2,$ (e) $ \chi= 1.6,$ and (f) $\beta=1.8 $.}
		\label{fig8}
	\end{figure}

	As the parameter $\beta$ is incrementally increased from $6.75$ to $7.15$ (Figs.~\ref{fig7a}(b)--(e)), the spot patterns undergo structural reorganization: the density amplitude increases while the spatial spots become progressively sparser. Eventually, upon further elevating the parameter to $\beta = 7.25$ (Fig.~\ref{fig7a}(f)), the active interaction regime collapses. The predator population decays monotonically across the domain, and its numerical values reach the order of $10^{-12}$, indicating total predator extinction. Consequently, the spatially heterogeneous patterns completely disappear, and the system homogeneously converges toward the stable predator-free equilibrium state $(1, 0)$. This transition underlines the destabilizing role of increased prey group defense/predator interference parameter $\beta$, ultimately driving the predator population to extinction and wiping out spatiotemporal pattern formation.
	In Fig. \ref{fig8a}, if we choose all parametric values as  $
	\alpha=0.5,\beta=6.75,\gamma=1.5, \mu=0.2,
	v_m=5, d_1=0.01, d_2=2, \chi=0.1,
	$ we are getting spatial pattern. If we increase the parametric value of , the minimum of determinant of the dispersion matrix $A$ of the spatial system \ref{2.3} is increasing as in (a)$\Delta_k=-0.3970$ (b) $\Delta_k=-0.1635$ (c)$\Delta_k=-0.002$ (d)$\Delta_k=0.1594$ (e)$\Delta_k=0.2583$ (f) $\Delta_k=0.2727$, hence the positive equilibrium point $(0.3856,1.7769)$ is getting stability. 
	
	We choose the parameter values $
	d_1=0.02,\quad d_2=1.0,\quad \chi=0.05,\quad
	\alpha=0.5,\quad \beta=3,\quad \gamma=1.1,\quad
	\mu=0.3,\quad v_m=5.0.
	$
	For these values, we obtain
	$
	\mu(1+\beta)=1.2>\gamma=1.1,
	$
	and $
	\frac{2\mu\left(\sqrt{\alpha^2+\beta(1-\alpha)^2}-\alpha\right)}
	{(1-\alpha)^2}
	=1.2>\gamma=1.1.
	$
	Thus, using Lemma \ref{lemma4.2}, constant positive equilibrium point does not exist. Consequently, by Theorem \ref{theorem5.7}, system \ref{2.3} admits at least one non-constant positive steady-state solution. This theoretical result is illustrated in Fig. \ref{fig9}, where a spatially heterogeneous stationary distribution is observed. We choose the parametric values $
	d_1=0.1,\quad d_2=0.1,\quad \chi=0.8,\quad
	\alpha=0.2,\quad \beta=0.5,\quad \gamma=0.5,\quad
	\mu=0.1,\quad v_m=5.
	$
	For these values, the positive equilibrium point is obtained as
	$(u^*,v^*)=(0.2426,0.9188).$
	Moreover, $
	\gamma=0.5>2\mu\beta\max{u^*,1-u^*}=0.0757,
	$
	and
	$B=-0.0609<0,\qquad B^2-4d_1d_2C=0.0008>0.$
	Hence, two positive roots of the equation \ref{5.3} exist, namely
	$\mu_k^- =1.6027,\qquad \mu_k^+=4.4965.
	$
	Furthermore,
$
	\sum_{k=2}^{4}m_k=3,$
	which is odd. Therefore, by Theorem \ref{theorem5.8}, system \ref{2.3} admits at least one non-constant positive steady-state solution. The corresponding non-constant steady-state distribution is shown in Fig.~\ref{figlast}.
	
	\begin{figure}[h]
		\centering
		\begin{subfigure}{0.48\textwidth}
			\centering
			\includegraphics[width=\linewidth]{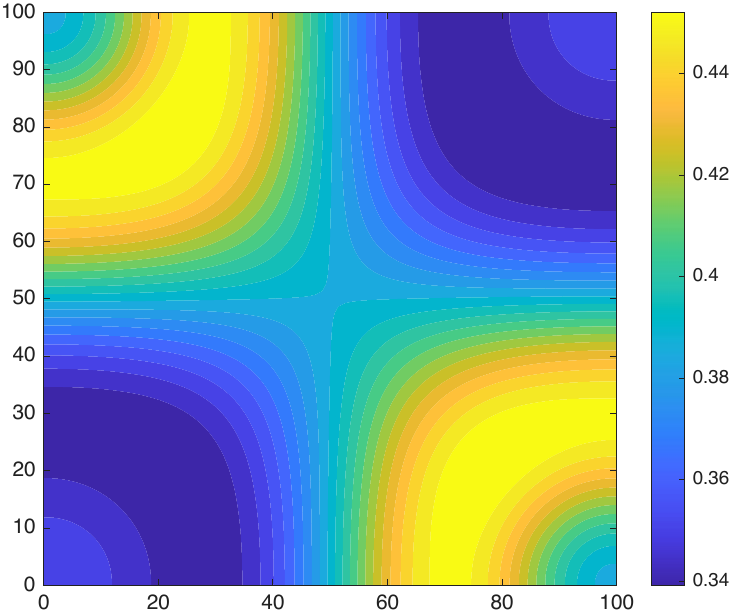}
			\caption{}
			\label{}
		\end{subfigure}
		\hfill
		\begin{subfigure}{0.48\textwidth}
			\centering
			\includegraphics[width=\linewidth]{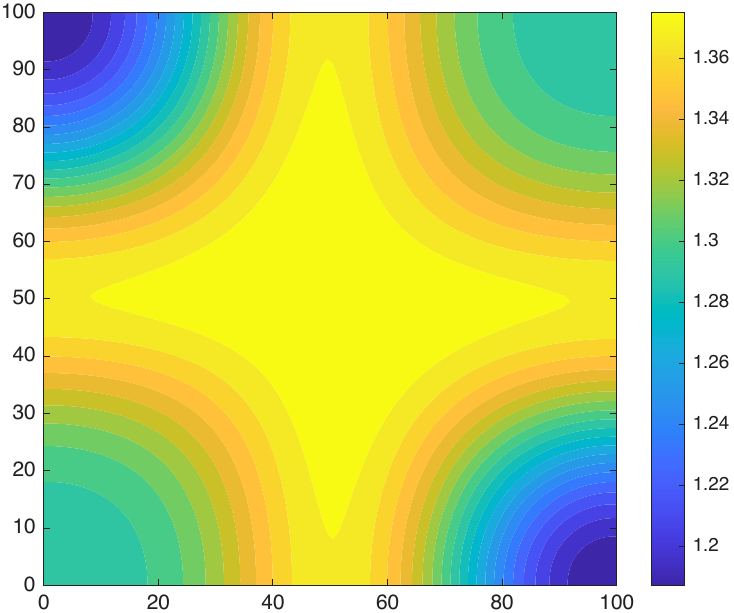}
			\caption{}
			\label{fig9}
		\end{subfigure}
		\caption{Non-constant steady-state solution of the spatial system \ref{2.3} corresponding to the parameter values $
			d_1=0.02,\quad d_2=1.0,\quad \chi=0.05,\quad
			\alpha=0.5,\quad \beta=3,\quad \gamma=1.1,\quad
			\mu=0.3,\quad v_m=5.0.$
			Here, (a) represents the prey population distribution and (b) represents the predator population distribution.}
		\label{fig9}
	\end{figure}
		\begin{figure}[h]
		\centering
		\begin{subfigure}{0.48\textwidth}
			\centering
			\includegraphics[width=\linewidth]{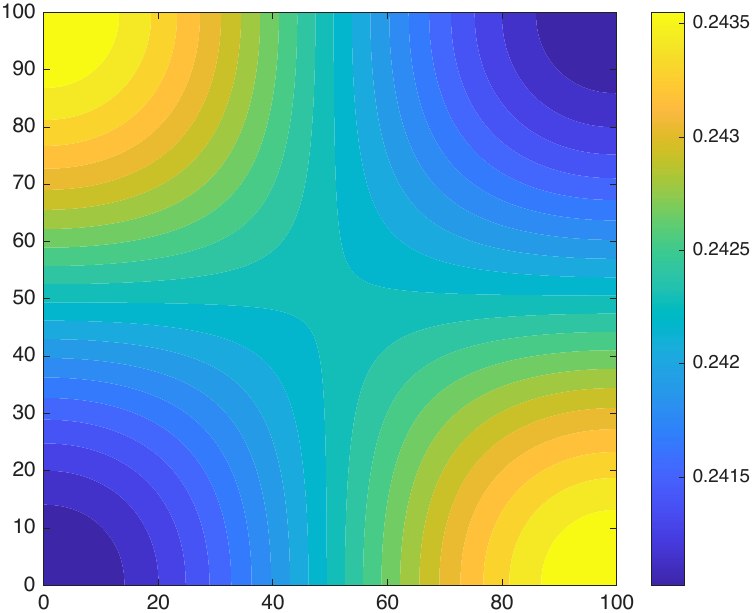}
			\caption{}
			\label{fig:transcritical}
		\end{subfigure}
		\hfill
		\begin{subfigure}{0.48\textwidth}
			\centering
			\includegraphics[width=\linewidth]{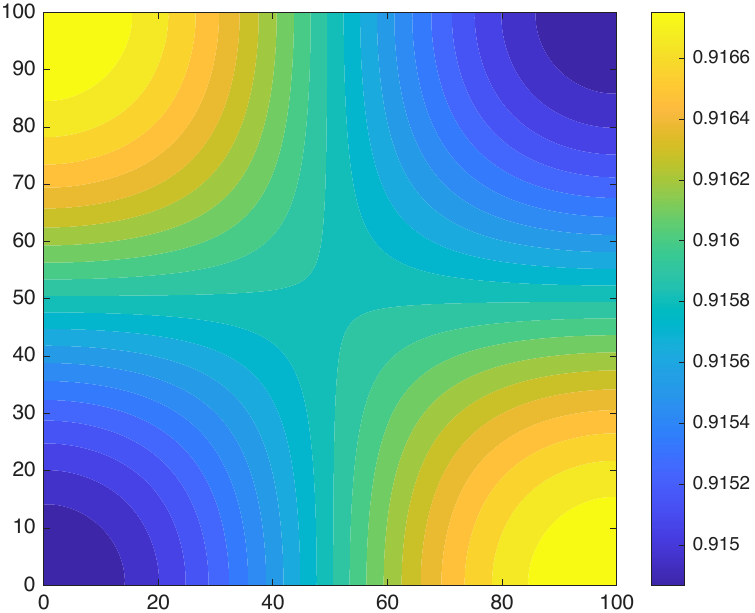}
			\caption{}
			\label{fig:saddlenode}
		\end{subfigure}
		\caption{Non-constant steady-state solution of the spatial system \eqref{2.3}
			corresponding to the parametric values
			$d_1=0.1,\ d_2=0.1,\ \chi=0.8,\ \alpha=0.2,\ \beta=0.5,\ 
			\gamma=0.5,\ \mu=0.1,\ v_m=5$.}
		\label{figlast}
	\end{figure}
	\section{Discussion}Among ecological interactions, predator--prey relationships play a central role in regulating population densities, supporting species coexistence, and maintaining ecological balance. Understanding the mechanisms that influence these interactions is therefore important for explaining the persistence and spatial distribution of species in natural ecosystems. In the present study, particular attention is given to group defense, predator interference, and prey-taxis, since these mechanisms can strongly modify predation efficiency, predator survival, and the long-term behavior of both populations.
	
	First, the global existence and boundedness of classical solutions were established, guaranteeing the mathematical well-posedness of the model. The dynamics of the corresponding spatially homogeneous system were examined to determine the existence and stability of equilibrium points. Conditions ensuring the local stability of the positive equilibrium were derived through linear stability analysis. Furthermore, the occurrence of saddle-node, transcritical, and Hopf bifurcations were investigated, revealing various dynamical transitions in the system. In particular, these bifurcations characterize changes in the number and stability of equilibria as well as the emergence of oscillatory population dynamics. The obtained results provide valuable insight into how ecological parameters influence species persistence, coexistence, and the long-term behavior of prey and predator populations. 
	
	Subsequently, the stability of the positive equilibrium in the reaction–diffusion system was investigated. The analysis revealed that diffusion can destabilize an otherwise stable homogeneous equilibrium and induce Turing instability, thereby generating spatial heterogeneity in the population distributions. In contrast, prey-taxis was found to exert a stabilizing influence on the system, enlarging the stability region of the homogeneous equilibrium and suppressing diffusion-driven instability. These findings highlight the competing roles of diffusion and directed movement in shaping the spatiotemporal dynamics of the predator–prey system and determining the emergence of spatial patterns. Furthermore, by constructing appropriate Lyapunov functionals, sufficient conditions were established for the global asymptotic stability of both the predator-free equilibrium and the positive coexistence equilibrium. These results show that, under suitable parameter regimes, solutions converge to the corresponding steady states regardless of the initial population distributions, thereby providing a rigorous characterization of the long-term behavior of the system. In addition, the existence of nonconstant steady-state solutions was established by employing fixed point index theory. This result provides a theoretical foundation for the emergence of spatially heterogeneous population distributions and demonstrates that the model admits nonuniform stationary patterns. The existence of such solutions complements the Turing instability analysis and confirms that diffusion-driven spatial structures can persist in the system under appropriate parameter regimes.
	
	 Numerical simulations illustrate the significant influence of the group defense parameter on the equilibrium structure of the system. As this parameter varies, the number of positive coexistence equilibria changes, confirming the bifurcation behavior predicted by the theoretical analysis. For the spatially homogeneous system, numerical simulations were performed using appropriate parameter values to validate the analytical bifurcation results. The numerical outcomes confirm the occurrence of saddle-node, transcritical, and Hopf bifurcations predicted by the theoretical analysis. Numerical simulations confirm the analytical predictions of Turing instability and the existence of nonconstant steady-state solutions through the emergence of stable spatial patterns. As the group defense parameter increases, the size and intensity of the spot patterns gradually decrease until the spatial heterogeneity disappears. On the other hand, increasing the prey-taxis sensitivity disturbs the regular spatial structures and eventually drives the system toward a spatially homogeneous steady state, indicating the stabilization of the positive coexistence equilibrium.
	
	The existence of a non-constant positive steady-state solution indicates that the prey and predator populations do not remain evenly distributed throughout the habitat. Therefore, this result mathematically confirms that the movement of species can lead to a spatial distribution that remains unchanged once it is attained. Such a distribution reflects the combined influence of local population interactions, diffusion, and prey-taxis. Ecologically, it suggests that the habitat may support persistent regions of relatively high and low population densities (refer Figs.~\ref{fig9} and~\ref{figlast}).
%
%
%
	\bibliographystyle{unsrt}
	\bibliography{newbib}
\end{document}